\documentclass[11pt,letterpaper]{article}
\usepackage[T1]{fontenc}
\usepackage{lmodern,microtype}
\IfFileExists{dsfont.sty}{\usepackage{dsfont}}{}
\usepackage{xcolor}
\newcommand{\paperfigure}[1]{%
  \IfFileExists{#1.tex}{\input{#1.tex}}{%
    \par\noindent\fbox{\parbox{.90\linewidth}{\centering\color{blue}
    Figure source not supplied: \texttt{\detokenize{#1.tex}}.\\
    The original figure will appear when this file is restored.}}\par}}
\makeatletter
\DeclareRobustCommand{\missingcite}[2][]{%
  \begingroup\color{blue}[\def\missing@sep{}%
  \@for\missing@key:=#2\do{\missing@sep\texttt{\missing@key}%
    \def\missing@sep{,\allowbreak\space}}%
  \if\relax\detokenize{#1}\relax\else, #1\fi]\endgroup}
\makeatother
\IfFileExists{bibliography.bib}{}{\let\cite\missingcite}

\usepackage[margin=1in]{geometry}
\usepackage{amsmath,amssymb,amsthm,mathtools,booktabs}
\usepackage{amsmath,pgfplots}
\pgfplotsset{compat=1.18}
\usepackage{makecell}
\usepackage{enumerate}
\usepackage[colorlinks=true,linkcolor=red,citecolor=red,urlcolor=blue]{hyperref}
\usepackage[capitalise,nameinlink]{cleveref}
\usepackage{caption}
\usepackage{tikz}
\usetikzlibrary{arrows.meta,decorations.pathreplacing}
\usepgfplotslibrary{fillbetween}
\usepgfplotslibrary{groupplots}

\definecolor{ConsensusBlue}{HTML}{12638C}
\definecolor{ConsensusBand}{HTML}{C6E0EE}
\definecolor{ConsensusWindow}{HTML}{F7EDD4}
\definecolor{ConsensusWindowEdge}{HTML}{CDB275}
\definecolor{ConsensusMuted}{HTML}{566374}
\definecolor{ConsensusGrid}{HTML}{E1E7EB}

\usepackage{booktabs,tabularx,array,xltabular}
\crefname{enumi}{}{}
\crefname{equation}{}{}
\crefname{claim}{Claim}{Claims}

\newcommand{\proofsection}[1]{%
  \par\medskip\noindent\textit{\underline{#1}}\enspace\ignorespaces
}

\usepackage[textsize=tiny,disable]{todonotes}

\newtheorem{theorem}{Theorem}[section]
\newtheorem{lemma}[theorem]{Lemma}

\crefname{keylemma}{Key Lemma}{Key Lemmas}
\Crefname{keylemma}{Key Lemma}{Key Lemmas}

\newtheorem{remark}[theorem]{Remark}
\theoremstyle{definition}
\newtheorem{definition}[theorem]{Definition}
\theoremstyle{plain}

\newcommand{\Bin}{\operatorname{Bin}}

\newcommand{\E}{\mathbb E}

\newcommand{\HH}{\mathcal H}
\newcommand{\EE}{\mathcal E}
\newcommand{\XX}{\mathbf{\Omega}}
\newcommand{\RR}{\mathcal R}
\newcommand{\LL}{\mathcal L}

\renewcommand{\SS}{\mathcal S}

\renewcommand{\tilde}{\widetilde}
\usepackage{xspace}
\newcommand{\minority}
{\textup{\textsc{$k$-Minority}}\xspace}

\numberwithin{equation}{section}
\numberwithin{figure}{section}
\numberwithin{table}{section}
\title{Minority Dynamics with Small Samples}

\date{}

\author{%
George Giakkoupis\\
Inria\\ Rennes, France
\and
Dimitrios Los\\
Google\\
London, UK
\and
Thomas Sauerwald\\ 
U.~Cambridge \\
Cambridge, UK
\and
Isabella Ziccardi\\
CNRS, Irif \\
Paris, France
}

\begin{document}

\maketitle

\begin{abstract}
We study the $k$-Minority dynamics for binary agreement among $n$ agents, introduced by Becchetti, Clementi, Pasquale, Trevisan, Vacus, and Ziccardi (SODA'24).
In each synchronous round, every non-source agent independently samples $k$ agents uniformly at random and adopts the less frequent opinion present in its sample.
Despite favoring minority opinions and exhibiting highly non-monotone behavior, the protocol can reach consensus rapidly:
Becchetti et al.\ proved an $O(\ln^2 n)$ high-probability bound on the consensus time for $k=\Omega(\sqrt{n\ln n})$, both without and with an indistinguishable source that never changes its opinion.
In contrast, D'Archivio and Vacus (DISC'24) showed that every memoryless protocol using $k=O(1)$ samples requires polynomial time in the presence of a source.

We prove that $k$-Minority reaches consensus from every source-free initial configuration in $O(\ln^2 n/\ln k)$ rounds with high probability, for all $k\ge(\ln n)^{2.1}$ and $k=n^{o(1)}$, subject to a logarithmic residue condition on $n$ and $k$.
The same bound holds with at most $\sqrt{k}/(\ln n)^{2.1}$ sources sharing one opinion, whenever this threshold is at least one.
For any fixed $\phi \ge2.1$, the residue condition holds for a constant fraction of the sample sizes $k\in [(\ln n)^\phi,2(\ln n)^\phi]$.
We complement our upper bound with a nearly-matching lower bound of $\Omega(\ln^2 n/\allowbreak(\ln k\,\ln\ln n))$ without sources.
We also identify slow-convergence regimes: under a different residue condition, a source can force a consensus time of $\exp(\Omega(k))$ with high probability; without sources, we prove a lower bound of $\exp(n^{\Omega(1)})$ for sample sizes below a logarithmic threshold.
Our analysis combines a contraction argument based on a positive sub-eigenvector with stochastic tracking of deterministic trajectories.
\end{abstract}

\thispagestyle{empty}
\clearpage
\thispagestyle{empty}
{\small\tableofcontents}
\thispagestyle{empty}
\setcounter{page}{0}

\clearpage

\section{Introduction}\label{sec:introduction}

Understanding how simple local interactions give rise to global
consensus is a central question in distributed computing and
in the study of biological and social systems~\cite{BecchettiCN20,Chazelle12}. 
Analyzing simple interaction rules helps reveal what a population
can achieve even when each agent has very limited computational power.
We study binary agreement in a population of $n$ agents on a complete communication network.
In each synchronous round, every agent independently samples $k$ agents uniformly with replacement, and chooses its next opinion
from the observed opinions.
The samples reveal only the opinion bits, and agents cannot identify the sampled individuals. 

Without a source agent,
the goal is to reach consensus on either opinion.
A classic example is the voter model, where each agent samples one uniformly random agent
and adopts its opinion.
Its worst-case expected convergence time
is $\Theta(n)$~\cite{HassinP01}.
Simple majority-based rules can converge much faster:
with a constant number of samples per agent, they achieve
consensus within $O(\ln n)$ rounds with high
probability~\cite{DoerrGMSS11,GhaffariL18,ShimizuS25}. 

We also consider agreement in the presence of an indistinguishable source:
an agent that permanently holds an opinion, which all other agents
must eventually adopt.
More generally, we allow several sources sharing the same opinion.
This makes the task fundamentally different from simply amplifying
the current majority, since the source's opinion may initially be
held by a single agent.
A majority rule can therefore reinforce the opposite opinion, leading to exponential consensus times. 
The voter model avoids this problem, but it is still slow, requiring linear expected time.

This source version of agreement, known as \textit{bit-dissemination}, was studied in~\cite{BoczkowskiKN19,BastideGS21} in the context of self-stabilizing information dissemination, and in~\cite{KormanV24} under the restriction that an agent may communicate only its current opinion. 
The bit-dissemination problem is motivated by information sharing in biological groups, where a small number of informed individuals can influence collective behavior~\cite{VICSEK201271}. Examples include the selection of a new nest site by ants and honeybees \cite{Franks2002InformationFlow}, and the recruitment of nestmates to forage by desert ants 
\cite{Razin2013}. 
Related questions arise in social networks, where individuals form opinions through local interactions and some agents remain committed to a fixed opinion~\cite{Yildiz13}.
Requiring convergence from arbitrary initial configurations captures the challenge of overcoming initially misleading information, as well as recovery from transient faults in distributed systems.

\paragraph{The Minority protocol.}
Becchetti, Clementi, Pasquale, Trevisan, Vacus, and
Ziccardi~\cite{BecchettiCPTVZ24} introduced \minority as a solution
to both consensus and bit-dissemination.
In each round, every non-source agent adopts the less frequent
opinion \textit{present} in its sample.
In particular, a unanimous sample causes adoption of its common
opinion.
The protocol uses no memory beyond the opinion bit
and applies the same rule in every round.

At first sight, favoring a minority seems incompatible with
agreement.
Indeed, Becchetti et al.~\cite{BecchettiCPTVZ24} proved that, in the sequential setting,
where a single randomly chosen agent updates at each step,
the worst-case expected convergence time is exponential.
Synchronous updates, however, have a different effect: many agents can
simultaneously adopt the same minority opinion, turning it into
an overwhelming majority and, from suitable configurations,
reaching consensus in a single round. 
The resulting process exhibits highly non-monotone, oscillatory
behavior, making its convergence difficult to analyze.

Nevertheless, Becchetti et al.~\cite{BecchettiCPTVZ24} proved that, for any
$k$ with $k=\Omega(\sqrt{n\ln n})$ and $k\le n/2$, \minority solves both
consensus and bit-dissemination in $O(\ln n)$ rounds in expectation
and $O(\ln^2 n)$ rounds with high probability.
Their experiments further suggested that polylogarithmic sample sizes might suffice for polylogarithmic convergence.
They posed this question as their first open problem, asking for either a proof of such a convergence upper bound, or a lower bound ruling it out.\enlargethispage{\baselineskip}

On the lower-bound side, 
D'Archivio and Vacus~\cite{DArchivioV24} proved that, with a source,
every memoryless synchronous protocol using a constant number of samples has
worst-case convergence time at least $n^{1-\varepsilon}$ with high probability, for any fixed $\varepsilon>0$.
Thus fast bit-dissemination requires a growing sample size.
There is, however, a substantial gap to the polynomial number of samples used in the upper bound of Becchetti et al.~\cite{BecchettiCPTVZ24}.


\subsection{Our Contribution}\label{sec:intro:contribution}

We make progress in several directions, establishing new upper and lower bounds for the minority dynamics. 
Our main result is the following upper bound, showing that polylogarithmic samples indeed suffice for \minority to reach consensus rapidly from any initial configuration, both without and with sources.

For convenience,
all our results assume $n$ and $k$ are odd integers, so ties neither occur in the population nor in any sample. All of our statements hold for sufficiently large $n$. An event holds \textit{with high probability (w.h.p.)} if its probability is at least
$1-n^{-c}$ for some constant $c>0$.

\begin{theorem}[Upper bound]\label{thm:intro:upper-bound}
Suppose that
\begin{equation}\label{eq:ub_fractional}
k \ge(\ln n)^{21/10}, \qquad k=n^{o(1)}, \qquad 2\ln n\le k^d/n \le \frac15(\ln n)^{21/20},\ \text{ for some $d \in \mathbb{N}$.}
\end{equation}
From every source-free initial configuration, \minority reaches consensus
within $O(\ln^2 n/\ln k)$ rounds w.h.p.
The same is true for every initial configuration with $\varrho$ sources sharing the same opinion, provided that
\begin{equation}\label{eq:only_source_cond}
 1\le\varrho\le\frac{\ln k}{144}
                   \sqrt{\frac{k}{(\ln n)^{81/20}}}.
\end{equation}
\end{theorem}

For $k=\Theta(\ln^\phi n)$ with fixed $\phi\ge21/10$
satisfying \cref{eq:ub_fractional}, the source-free consensus
time is $O(\ln^2 n/\ln\ln n)$.
For a single source, $\phi\geq 81/20$ suffices to achieve the same asymptotic bound.
%
Besides restricting the scale of $k$, condition \cref{eq:ub_fractional}
relates a power of $k$ to $n$; equivalently, it restricts the residue of $\ln n/\ln k$.\footnote{Indeed, the condition can be stated equivalently as $\frac{\ln(2\ln n)}{\ln k}\leq  \lceil\frac{\ln n}{\ln k}\rceil - \frac{\ln n}{\ln k}  \leq \frac{\ln(\frac{1}{5}(\ln n)^{21/20})}{\ln k}$.} 
This condition is not very restrictive in the sense that,
for each fixed $\phi\ge21/10$, a constant fraction of odd values $k\in [(\ln n)^\phi,2(\ln n)^\phi]$ satisfies the condition
(see \cref{lem:fractional-condition}).
We also show below that \textit{some} residue condition of this form is necessary for fast convergence \textit{in the presence of a source}.

This is the first proof of fast convergence for \minority with
subpolynomial sample sizes, and it answers the first open problem of
Becchetti et al.~\cite{BecchettiCPTVZ24} affirmatively for a constant
fraction of polylogarithmic sample sizes.
Despite using substantially fewer samples, our high-probability
bound on the consensus time also improves by a factor of $\ln k$
upon the $O(\ln^2 n)$ bound of \cite{BecchettiCPTVZ24} for
$k=\Omega(\sqrt{n\ln n})$ and $k\le n/2$.

Our next result is a lower bound proving that the dependence of the consensus time on $\ln n$ and $\ln k$ in our upper bound  is almost tight.

\begin{theorem}[Lower bound]\label{pro:intro:lower-bound-ns}
For any $k\ge8\ln n$ and $k=n^{o(1)}$, there exists a source-free initial
configuration from which the consensus time of \minority is 
$
 \Omega\big({\ln^2n}/{(\ln k\,\ln \ln n)}\big)
$~w.h.p.
\end{theorem}

In the regime of \cref{thm:intro:upper-bound}, the upper and lower bounds differ by a factor of only $\ln\ln n$.
This lower bound demonstrates that for polylogarithmic sample sizes, \minority cannot achieve the logarithmic convergence time that is typical for many distributed consensus dynamics. 

Our last result identifies two obstacles to fast convergence: the 
residue of $\ln n/\ln k$
when a source is present, and
insufficiently large samples even without a source.

\begin{theorem}[Slow convergence regimes]
\label{prop:intro:negative-results}\
\begin{enumerate}
\item[(a)] Suppose that 
\begin{equation}\label{eq:lb_condition}
k\ge8\ln n, \qquad k=e^{o(\sqrt {\ln n})}, \qquad \ln5\le k^d/n\le \ln7, \ \text{ for some $d\in \mathbb{N}$}.
\end{equation}
Starting with a single source as the sole holder of its opinion,
the consensus time of \minority is at least $e^{\Omega(k)}$ w.h.p.

\item[(b)] 
Let
$
 17\le k\le\frac{1-\varepsilon}{\ln(5/4)}\ln n
$
for a fixed $\varepsilon\in(0,1)$.
There exists a source-free initial configuration for which the
consensus time of \minority is at least
$e^{\Omega(n^\varepsilon/k)}$ w.h.p.
\end{enumerate}
\end{theorem}

Sample sizes satisfying the residue condition in part~(a) occur
at all admissible scales: for every $\kappa\ge8\ln n$ with
$\ln\kappa=o(\sqrt{\ln n})$, there exists an odd
$k\in[\kappa,2\kappa]$ satisfying the condition
(see \cref{lem:some-k}).
In particular, for every fixed $\phi\ge81/20$, the interval
$[(\ln n)^\phi,2(\ln n)^\phi]$ contains sample sizes that
guarantee polylogarithmic convergence with a single source,
as well as sample sizes for which convergence is
superpolynomial from some initial configuration.
Thus, the scale of $k$ alone does not determine whether
convergence is fast.
Some restriction on its logarithmic residue is needed for
a uniform polylogarithmic upper bound, although we expect
the condition in \cref{thm:intro:upper-bound} to be stronger
than necessary.
Whether such a restriction is needed without sources
remains open.


Part~(b) establishes a complementary limitation without sources:
for sample sizes below a logarithmic threshold,
there are initial configurations from which consensus requires
$\exp(n^{\Omega(1)})$ rounds w.h.p.
D'Archivio and Vacus~\cite{DArchivioV24} showed that constant
sample sizes cannot guarantee fast bit dissemination for any
memoryless protocol.
For \minority, our result identifies a logarithmic sample-size
barrier already for source-free consensus.
It remains open whether  suitable logarithmic sample sizes
suffice for polylogarithmic convergence.


\subsection{Overview of Analysis and Techniques}
\label{sec:intro:techniques}

We first describe the source-free analysis, and  then explain briefly the changes
needed in the presence of sources.

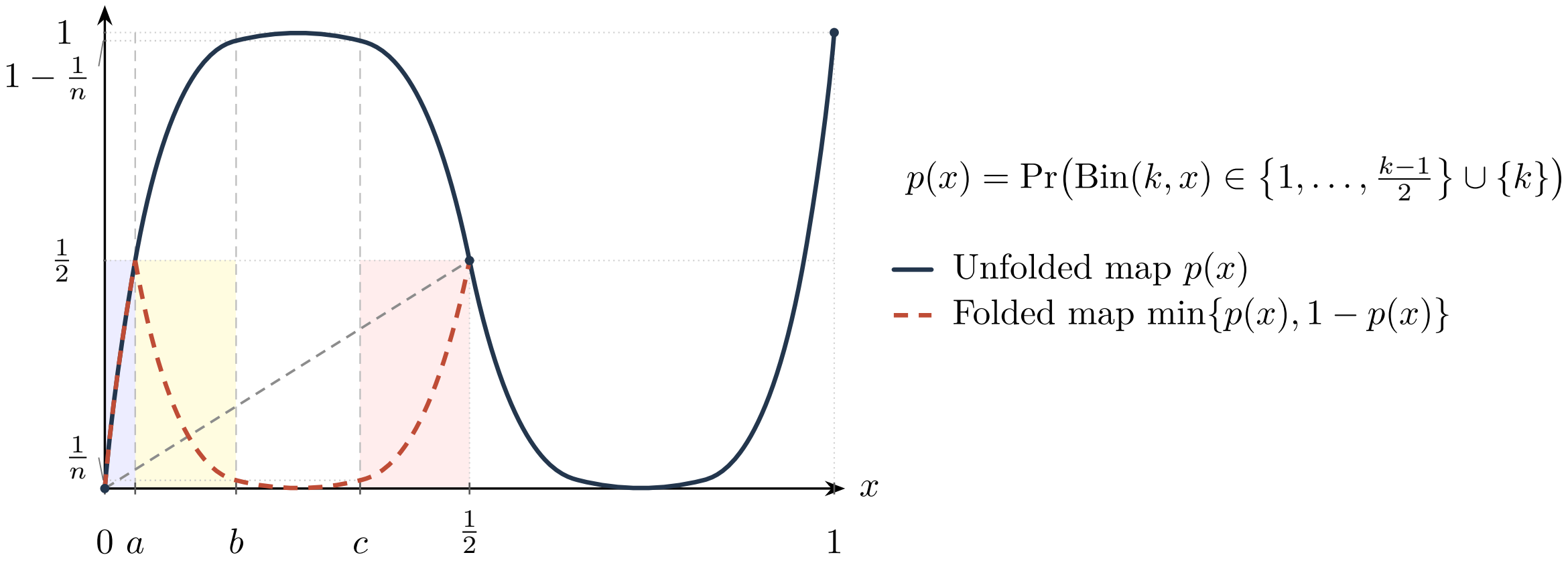
\begin{figure}[ht]
\begin{center}
\colorlet{lowercolor}{blue}
\colorlet{middlecolor}{yellow}
\colorlet{centralcolor}{white}
\colorlet{uppercolor}{red}
\definecolor{mapcolor}{HTML}{23364D}
\definecolor{foldcolor}{HTML}{BF4C36}
\begin{tikzpicture}[
  x=0.24cm,y=0.9cm,font=\small,
  axis/.style={-{Stealth[length=2mm]},line width=.65pt},
  boundary/.style={gray!50,densely dashed,line width=.45pt},
  unfolded/.style={mapcolor,line width=1.25pt,line cap=round},
  folded/.style={foldcolor,line width=1.25pt,dash pattern=on 4pt off 3pt},
  branchlabel/.style={font=\small\bfseries,align=center}
]
\def\xa{1.25}
\def\xb{5.4}
\def\xc{10.5}
\def\xend{15}
\pgfmathsetmacro{\xone}{2*\xend}
\def\yhalf{2.5}
\def\yone{5.0}
\def\ysmall{.09}
\def\ynearone{4.91}

\def\ycrest{4.995}
\def\aslope{1.5}
\def\halfslope{-1.3}
\def\bhandle{.6}
\def\chandle{.8}
\pgfmathsetmacro{\archslope}{4*(\ycrest-\ynearone)/(\xc-\xb)}
\pgfmathsetmacro{\archcurvature}{-8*(\ycrest-\ynearone)/(\xc-\xb)^2}
\pgfmathsetmacro{\archcontrolheight}{(4*\ycrest-\ynearone)/3}
\pgfmathsetmacro{\ahandle}{(\ynearone-\yhalf-\archslope*(\xb-\xa)
  +1.35*\archcurvature*\bhandle^2)/(\aslope-\archslope)}
\pgfmathsetmacro{\halfhandle}{(1.5*\archcurvature*\chandle^2
  +\ynearone-\yhalf-\archslope*(\xend-\xc))/(-\archslope-\halfslope)}

\fill[lowercolor!7] (0,0) rectangle (\xa,\yhalf);
\fill[middlecolor!15] (\xa,0) rectangle (\xb,\yhalf);
\fill[centralcolor!8] (\xb,0) rectangle (\xc,\yhalf);
\fill[uppercolor!7] (\xc,0) rectangle (\xend,\yhalf);
\draw[gray!38,densely dotted] (0,\yhalf) -- (\xone,\yhalf);
\draw[gray!38,densely dotted] (0,\yone) -- (\xone,\yone);
\draw[gray!45,densely dotted] (0,\ysmall) -- (\xc,\ysmall);
\draw[gray!45,densely dotted] (0,\ynearone) -- (\xc,\ynearone);
\foreach \xx in {\xa,\xb,\xc}{
  \draw[boundary] (\xx,0) -- (\xx,\yone);
}
\draw[gray!35,densely dotted] (\xend,0) -- (\xend,\yhalf);
\draw[gray!35,densely dotted] (\xone,0) -- (\xone,\yone);

\draw[axis] (0,0) -- ({\xone+.45},0) node[right] {$x$};
\draw[axis] (0,0) -- (0,5.30);
\foreach \xx/\label in {0/0,\xa/a,\xb/b,\xc/c,\xend/{\tfrac12},\xone/1}{
  \draw[black!65,line width=.5pt] (\xx,.065) -- (\xx,-.065);
  \node[below=22pt,anchor=south] at (\xx,0) {$\label$};
}
\foreach \yy/\label in {\yhalf/{\tfrac12},\yone/1}{
  \draw[black!65,line width=.5pt] (.065,\yy) -- (-.065,\yy);
  \node[left=5pt] at (0,\yy) {$\label$};
}
\foreach \yy in {\ysmall,\ynearone}{
  \draw[black!65,line width=.5pt] (.065,\yy) -- (-.065,\yy);
}
\draw[black!55,line width=.35pt] (-.065,\ysmall) -- (-.25,.34);
\node[anchor=east,inner sep=2pt] at (-.25,.34) {$\tfrac1n$};
\draw[black!55,line width=.35pt] (-.065,\ynearone) -- (-.25,4.63);
\node[anchor=east,inner sep=2pt] at (-.25,4.5) {$1-\tfrac1n$};

\draw[black!45,densely dashed,line width=.7pt]
  (0,0) -- (\xend,\yhalf);

\newcommand{\lowersegment}{%
  (0,0)
  .. controls (.30,.98)
          and ({\xa-.30},{\yhalf-.30*\aslope})
     .. (\xa,\yhalf)}
\newcommand{\remainingsegments}{%
  .. controls ({\xa+\ahandle},{\yhalf+\aslope*\ahandle})
          and ({\xb-\bhandle},{\ynearone-\archslope*\bhandle})
     .. (\xb,\ynearone)
  .. controls ({\xb+(\xc-\xb)/3},\archcontrolheight)
          and ({\xc-(\xc-\xb)/3},\archcontrolheight)
     .. (\xc,\ynearone)
  .. controls ({\xc+\chandle},{\ynearone-\archslope*\chandle})
          and ({\xend-\halfhandle},{\yhalf-\halfslope*\halfhandle})
     .. (\xend,\yhalf)}
\draw[unfolded] \lowersegment \remainingsegments;

\begin{scope}[shift={(\xone,\yone)},xscale=-1,yscale=-1]
  \draw[unfolded] \lowersegment \remainingsegments;
\end{scope}

\draw[folded] \lowersegment;
\begin{scope}[shift={(0,\yone)},yscale=-1]
  \draw[folded] (\xa,\yhalf) \remainingsegments;
\end{scope}
\fill[mapcolor] (0,0) circle[radius=1.3pt];
\fill[mapcolor] (\xend,\yhalf) circle[radius=1.3pt];
\fill[mapcolor] (\xone,\yone) circle[radius=1.3pt];




\begin{scope}[shift={(32.8,2.4)}]
  \draw[unfolded] (-0.35,0) -- (1.2,0);
  \node[anchor=west] at (1.5,0)
    {Unfolded map $p(x)$};

  \draw[folded] (-0.35,-.50) -- (1.2,-.50);
  \node[anchor=west] at (1.5,-.50)
    {Folded map $\min\{p(x),1-p(x)\}$};
\node[anchor=west] at (-0.4,1)
  {$p(x)=\Pr\!\left(
    \mathrm{Bin}(k,x)\in
    \left\{1,\dots,\tfrac{k-1}{2}\right\}\cup\{k\}
  \right)$};
    
\end{scope}


  \end{tikzpicture}
\end{center}
\captionsetup{skip=-3pt}
\caption{The unfolded map $p(x)$ (solid) and its folded counterpart
(dashed), with the three branches of the folded map shaded.
} \label{fig:map}
\end{figure}

\paragraph{The minority chain and the deterministic map.}
As in previous work~\cite{BecchettiCPTVZ24}, we study the Markov chain
$X_t$ recording the fraction of agents holding the minority opinion, without keeping track of which
opinion is currently the minority. Conditional on $X_t=x$,
the next minority fraction is
\[
 X_{t+1}=\frac{\min\{Z,n-Z\}}n,
 \qquad 
 Z\sim\Bin(n,p(x)),
\]
where $p(x)$ is the probability that an agent adopts the current minority
opinion, and $\Bin(n,p)$ is the binomial distribution. 
Ignoring sampling fluctuations and the spacing between states gives for $X_t$ the deterministic and continuous
approximation%
\footnote{The formal analysis uses an
auxiliary chain with a slightly modified map. We suppress this distinction
in the overview.}
\[
    f\colon[0,1/2] \to [0,1/2],\quad 
    x\mapsto \min\{p(x),1-p(x)\}
 .
\]
The map $f$ is illustrated in \cref{fig:map}, and has three distinct branches, with a central interval separating the middle and upper branches.

On the \textit{lower branch}, where $0<x<a\approx \ln2 /k$, the current
minority almost never forms a majority of a sample. An agent therefore
adopts it essentially whenever it appears, giving
$f(x)=p(x)\approx1-(1-x)^k$. When $kx\ll1$, this is approximately $kx$:
a small minority typically grows by a factor of about $k$.

On the \textit{middle branch}, where $a<x<b\approx \ln n/k$, the same
approximation for $p(x)$ applies, but now $p(x)>1/2$. The current minority
is adopted by most agents and becomes the new majority. Thus
$f(x)=1-p(x)\approx(1-x)^k\approx e^{-kx}$, which decreases with $x$.

On the \textit{upper branch}, where $c<x<1/2$ and $c=1/2-o(1)$,
configurations are nearly balanced. The current minority can now form
a majority in a sample, causing the sampling agent
to adopt the 
current majority of the configuration.
The probability of this event increases with $x$,
producing the third, increasing branch.

Between the middle and upper branches there is a central interval
$I_\ast=[b,c]$. Throughout this interval, each agent adopts the current
minority with probability $1-O(1/n)$, so the next round reaches consensus
with at least constant probability. Reaching this interval is the main difficulty, as trajectories can move repeatedly between distant parts of the state space avoiding $I_\ast$.
The minority fraction itself therefore does not provide a general monotone measure of progress.
Nevertheless, as we discuss later, it does provide a monotone measure for \textit{some} initial configurations, and we exploit that in the analysis. 

Next we give a detailed overview of the proof of our upper bound.
The proof separates two tasks: reaching a set $\HH$ consisting of
the central states and the small states $x\le K/n$, and then reaching
consensus from set $\HH$.
We specify the cutoff
$K/n$ below.

\paragraph{Contraction through a positive left sub-eigenvector.}
We bound the hitting time \(\tau_\HH\) of \(\HH\) using a weighted contraction argument.
We kill the minority chain upon entering $\HH$ and write $\SS$ for the
remaining states.
Let $Q$ be its substochastic transition matrix on $\SS$, with
transitions into $\HH$ omitted.
The key step is to identify strictly positive weights $w(x)$
and some $\gamma\in(0,1)$ such that
\begin{equation}\label{eq:idea}
 wQ\le(1-\gamma) w.
\end{equation}
Thus, the total weighted mass arriving at each state 
is at most $(1-\gamma)$ times its assigned weight.%
\footnote{By the Collatz--Wielandt characterization~\cite{wielandt1950},
\cref{eq:idea} certifies that $\rho(Q)\le1-\gamma$.
If equality held in \cref{eq:idea}, the normalized vector
$w/\sum_{x\in\SS}w(x)$ would be a left eigenvector of $Q$
with eigenvalue $1-\gamma$, and hence a quasi-stationary
distribution with one-step survival probability $1-\gamma$.
Our argument requires only the inequality, allowing us to avoid
estimating this distribution.}
Since $Q$ has nonnegative entries, iterating \cref{eq:idea} gives
$wQ^t\le(1-\gamma)^t w$.
Moreover, $w(x)Q^t(x,y)\le(wQ^t)(y)$ for every $x,y\in\SS$.
Therefore,
\begin{equation}\label{eq:hitting_time_method}
 \Pr_x(\tau_\HH>t)
 =\sum_{y\in\SS}Q^t(x,y)
 \le (1-\gamma)^t
      \frac{\sum_{y\in\SS}w(y)}{w(x)},
\end{equation}
where $\Pr_x$ denotes the probability measure for the chain started at $x$.
Thus, controlling the total weight relative to the smallest weight
turns the one-step contraction into a uniform hitting-time bound.
Our construction gives
\[
 \frac{\sum_{y\in\SS}w(y)}{\min_{x\in\SS}w(x)}
 =O(n\ln n),
 \qquad
 \gamma=\Omega\!\left(\frac{\ln k}{\ln n}\right).
\]
Substituting these estimates into \cref{eq:hitting_time_method}
yields an $O(\ln^2 n/\ln k)$ hitting-time bound with high probability.
We next describe how to construct the weights $w$.


\begin{figure}[t]
\begin{center}
\begingroup

\definecolor{mapfold}{HTML}{BF4C36}
\definecolor{maplower}{HTML}{087F7A}
\definecolor{mapmiddle}{HTML}{AF7000}
\colorlet{mapcentral}{black!75}
\colorlet{mapupper}{mapfold}
\definecolor{mapwindow}{HTML}{81529E}

\begin{tikzpicture}[
  x=20cm,y=12.5cm,
  >={Stealth[length=2.1mm]},
  every node/.style={font=\small},
  branch/.style={line width=1.35pt,line cap=round},
  projection/.style={densely dashed,line width=.5pt},
  endpoint/.style={circle,fill,inner sep=1.7pt},
  interval/.style={line width=3.0pt,line cap=butt},
  intervalcap/.style={line width=.7pt},
  tick/.style={line width=.55pt},
  every path/.style={line join=round}
]

\def\aval{0.10}
\def\bval{0.30}
\def\cval{0.37}
\def\yval{0.14}
\def\windowdelta{0.15}
\def\lowerpower{0.65}

\pgfmathsetmacro{\yminus}{(1-\windowdelta)*\yval}
\pgfmathsetmacro{\yplus}{(1+\windowdelta)*\yval}

\pgfmathsetmacro{\elly}{\aval*(2*\yval)^(1/\lowerpower)}
\pgfmathsetmacro{\ellleft}{\aval*(2*\yminus)^(1/\lowerpower)}
\pgfmathsetmacro{\ellright}{\aval*(2*\yplus)^(1/\lowerpower)}

\pgfmathsetmacro{\hy}{\bval-(\bval-\aval)*sqrt(2*\yval)}

\pgfmathsetmacro{\hleft}{\bval-(\bval-\aval)*sqrt(2*\yplus)}
\pgfmathsetmacro{\hright}{\bval-(\bval-\aval)*sqrt(2*\yminus)}

\pgfmathsetmacro{\uy}{\cval+(.5-\cval)*sqrt(2*\yval)}
\pgfmathsetmacro{\uleft}{\cval+(.5-\cval)*sqrt(2*\yminus)}
\pgfmathsetmacro{\uright}{\cval+(.5-\cval)*sqrt(2*\yplus)}

\fill[blue!4] (0,0) rectangle (\aval,.5);
\fill[yellow!14] (\aval,0) rectangle (\bval,.5);
\fill[red!4] (\cval,0) rectangle (.5,.5);

\fill[mapwindow,opacity=.065]
 (0,\yminus) rectangle (.5,\yplus);

\fill[mapwindow,opacity=.075]
 (\yminus,0)--(\yplus,0)--(\yplus,\yplus)--(\yminus,\yminus)--cycle;

\fill[maplower,opacity=.12]
 (\ellleft,0) rectangle (\ellright,\yplus);
\fill[mapmiddle,opacity=.16]
 (\hleft,0) rectangle (\hright,\yplus);
\fill[mapupper,opacity=.12]
 (\uleft,0) rectangle (\uright,\yplus);

\draw[mapwindow!60,thin,densely dotted]
 (0,\yminus)--(.5,\yminus);
\draw[mapwindow!60,thin,densely dotted]
 (0,\yplus)--(.5,\yplus);
\draw[mapwindow!55,projection]
 (0,\yval)--(.5,\yval);

\draw[black!18,thin] (0,.5)--(.5,.5)--(.5,0);
\draw[black!24,densely dotted] (\aval,0)--(\aval,.5);

\draw[black!65,dashed,line width=.95pt]
 (0,0)--(.5,.5)
 node[
  pos=.67,
  above=3pt,
  sloped,
  fill=white,
  inner sep=1.5pt,
  text=black!80
 ] {$x\mapsto x$};

\foreach \xx/\yy/\cc in {
 \ellleft/\yminus/maplower,
 \ellright/\yplus/maplower,
 \hleft/\yplus/mapmiddle,
 \hright/\yminus/mapmiddle,
 \uleft/\yminus/mapupper,
 \uright/\yplus/mapupper}{
 \draw[
  \cc!85,
  line width=.65pt,
  ->,
  >={Stealth[length=1.5mm,width=1.1mm]}
 ] (\xx,\yy)--(\xx,0);
}

\draw[->,line width=.75pt]
 (0,0)--(.5,0) node[right=5pt] {$x$};
\draw[->,line width=.75pt]
 (0,0)--(0,.5) node[above=5pt] {$f(x)$};

\node[below left=3pt] at (0,0) {$0$};
\node[left=4pt] at (0,.5) {$\tfrac12$};
\draw[tick] (-.002,.5)--(.002,.5);
\node[below=5pt] at (.5,0) {$\tfrac12$};
\draw[tick] (.5,-.004)--(.5,.004);

\draw[branch,mapfold]
 plot[domain=0:\aval,samples=100]
 (\x,{.5*(\x/\aval)^\lowerpower});

\draw[branch,mapfold]
 plot[domain=\aval:\bval,samples=100]
 (\x,{.5*((\bval-\x)/(\bval-\aval))^2});

\draw[branch,mapfold] (\bval,0)--(\cval,0);

\draw[branch,mapfold]
 plot[domain=\cval:.5,samples=100]
 (\x,{.5*((\x-\cval)/(.5-\cval))^2});


\foreach \vv in {\yminus,\yplus}{
 \draw[
  mapwindow,
  line width=.7pt,
  densely dashed,
  ->,
  shorten >=2pt
 ] (\vv,0)--(\vv,\vv);
}

\foreach \vv/\ll/\hh/\uu in {
 \yminus/\ellleft/\hright/\uleft,
 \yplus/\ellright/\hleft/\uright}{

 \draw[
  mapwindow,
  line width=.65pt,
  densely dashed,
  ->,
  shorten >=2pt
 ] (\vv,\vv)--(\ll,\vv);

 \draw[
  mapwindow,
  line width=.65pt,
  densely dashed,
  ->,
  shorten >=2pt
 ] (\vv,\vv)--(\uu,\vv);

 \draw[
  mapwindow,
  line width=.65pt,
  ->,
  shorten >=2pt
 ] ({\hh-.018},\vv)--(\hh,\vv);

 \foreach \xx/\cc in {
  \ll/maplower,
  \hh/mapmiddle,
  \uu/mapupper}{
  \node[
   circle,
   draw=\cc,
   fill=white,
   line width=.7pt,
   inner sep=1.1pt
  ] at (\xx,\vv) {};
 }
}

\draw[mapwindow,line width=2.6pt,line cap=round]
 (\yminus,\yminus)--(\yplus,\yplus);

\foreach \vv in {\yminus,\yplus}{
 \node[
  circle,
  draw=mapwindow,
  fill=white,
  line width=.9pt,
  inner sep=1.6pt
 ] at (\vv,\vv) {};
}

\draw[mapwindow!65,projection,->,shorten >=3pt]
 (\yval,\yval)--(\elly,\yval);
\draw[mapwindow!65,projection,->,shorten >=3pt]
 (\yval,\yval)--(\uy,\yval);
\draw[mapwindow!65,line width=.6pt,->,shorten >=3pt]
 ({\hy-.018},\yval)--(\hy,\yval);

\foreach \xx/\cc/\lab in {
 \elly/maplower/{x_\ell},
 \hy/mapmiddle/{x_m},
 \uy/mapupper/{x_u}}{
 \draw[\cc!65,projection,->,shorten <=3pt]
  (\xx,\yval)--(\xx,0);
 \node[endpoint,\cc] at (\xx,\yval) {};
 \draw[\cc,tick] (\xx,-.004)--(\xx,.004);
 \node[\cc,below=5pt] at (\xx,0) {$\lab$};
}

\foreach \xx/\lab in {\aval/a,\bval/b,\cval/c}{
 \draw[tick] (\xx,-.004)--(\xx,.004);
 \node[below=5pt] at (\xx,0) {$\lab$};
}

\draw[mapwindow,tick] (\yval,-.004)--(\yval,.004);
\node[
 mapwindow,
 below=4pt,
 font=\large,
 inner sep=2pt
] at (\yval,0) {$\boldsymbol{y}$};

%

\draw[mapwindow,tick] (-.002,\yval)--(.002,\yval);
\node[mapwindow,left=4pt,font=\large]
 at (0,\yval) {$\boldsymbol{y}$};

\draw[black!60,tick] (-.002,\aval)--(.002,\aval);
\node[black!60,left=4pt] at (0,\aval) {$a$};

\draw[mapwindow,line width=1.0pt,->,shorten >=3pt]
 (\yval,0)--(\yval,\yval);

\node[endpoint,mapwindow] at (\yval,\yval) {};

\begin{scope}[xshift=-3mm]
 \draw[mapwindow,interval]
  (-.022,\yminus)--(-.022,\yplus);
 \draw[mapwindow,intervalcap]
  (-.025,\yminus)--(-.019,\yminus);
 \draw[mapwindow,intervalcap]
  (-.025,\yplus)--(-.019,\yplus);
 \node[mapwindow,left=4pt]
  at (-.025,\yval) {$W_y$};
\end{scope}

\begin{scope}[yshift=-3mm]
 \foreach \ll/\rr/\cc/\lab in {
  \ellleft/\ellright/maplower/{},
  \yminus/\yplus/mapwindow/{W_y},
  \hleft/\hright/mapmiddle/{},
  \uleft/\uright/mapupper/{}}{
  \draw[\cc,interval]
   (\ll,-.050)--(\rr,-.050);
  \draw[\cc,intervalcap]
   (\ll,-.056)--(\ll,-.044);
  \draw[\cc,intervalcap]
   (\rr,-.056)--(\rr,-.044);
  \ifx\lab\empty\else
   \node[\cc,below=5pt]
    at ({(\ll+\rr)/2},-.050) {$\lab$};
  \fi
 }
\end{scope}

\foreach \xx/\cc/\lab in {
 .05/maplower/{Lower\\Branch},
 .20/mapmiddle/{Middle\\Branch},
 .335/mapcentral/{Central\\Interval},
 .435/mapupper/{Upper\\Branch}}{
 \node[\cc,align=center,font=\small,anchor=south]
  at (\xx,.530) {\lab};
}

\node[maplower,align=center,font=\scriptsize,anchor=north]
 at (.05,0.5)
 {$1-(1-x)^k$};
\node[mapmiddle,align=center,font=\scriptsize,anchor=north]
 at (.20,0.5)
 {$(1-x)^k$};
\node[mapcentral,align=center,font=\scriptsize,anchor=north,
 text width=1.9cm]
 at (.335,0.495)
 {$I_{\ast}$};
\node[mapupper,align=center,font=\scriptsize,anchor=north]
 at (.435,0.5)
 {$q(x)$};

\end{tikzpicture}
\endgroup
\end{center}
\captionsetup{skip=-5pt}
\caption{Illustration of the three inverse images of a point $y \in (a,b)$, and the inverse images of a window $W_y$ around $y$.
}\label{fig:three-inverses}
\end{figure}
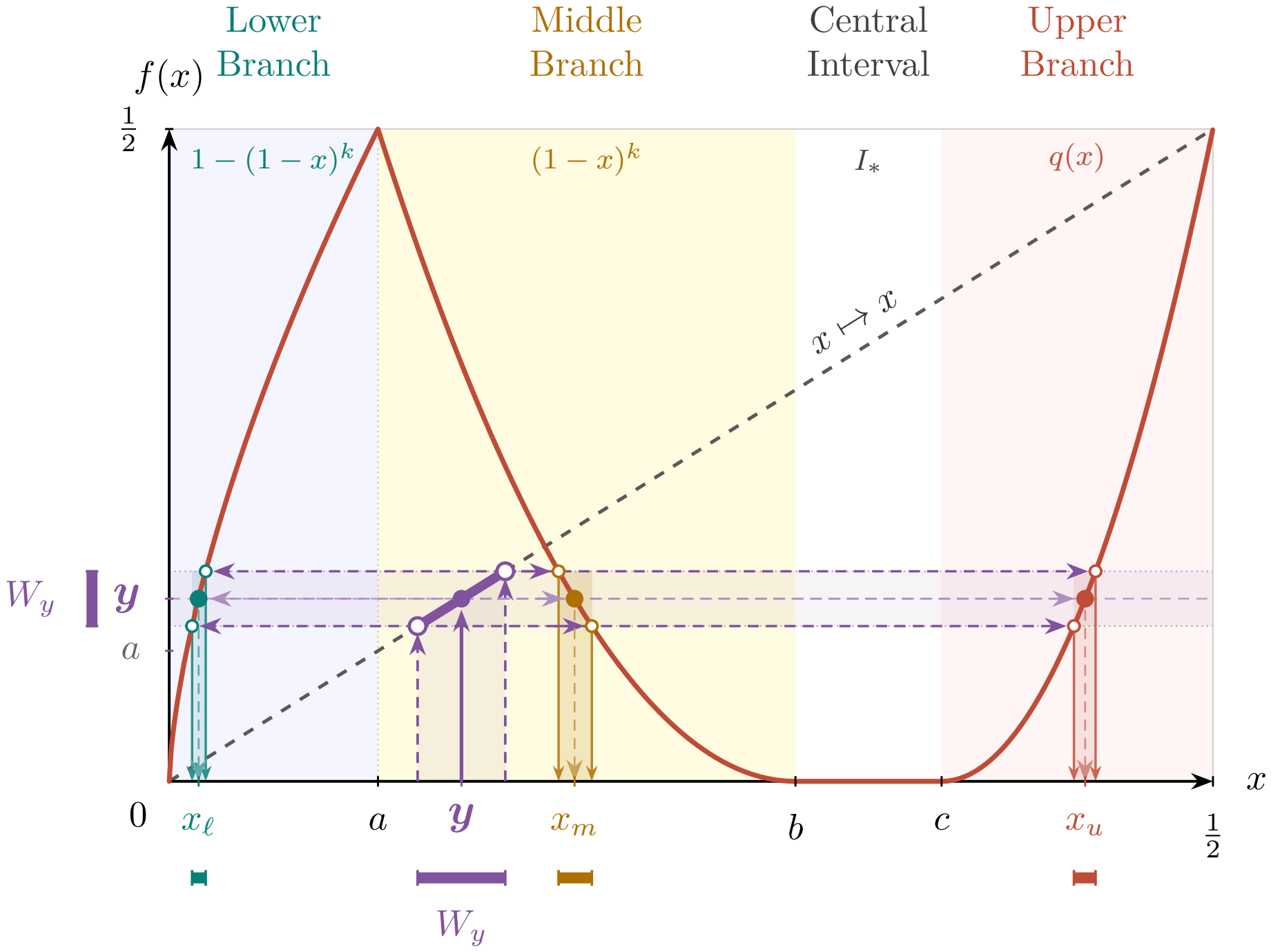

\paragraph{Choosing the weights and controlling the lattice error.}

We begin with \textit{reference} weights of the form
\[
 \pi(x)=
 \begin{cases}
  \frac{C\alpha(x)}{nx},&x<b,\\
  \frac1n,&x>c,
 \end{cases}
\]
where $C>0$ is a constant, and coefficient $\alpha$  is bounded
away from zero, upper bounded by 1,
and non-decreasing. 
To get an intuition for this choice,
and for the shape of coefficients $\alpha$,
temporarily ignore binomial fluctuations in the chain updates and the
spacing between states. 

A state $y \in \SS$ has three preimages $x_\ell, x_m, x_u$ under map $f$, one on each of the lower, middle and upper branches (see \cref{fig:three-inverses}).
A short interval around $y$ corresponds to an
interval about $1/|f'(x)|$ times as long around each preimage $x\in\{x_\ell, x_m, x_u\}$.
The weighted contribution of $x$ to $y$ is therefore approximately $\pi(x)/|f'(x)|$.
For $y<b$, the lower and middle preimages satisfy
\[
 x_\ell\approx y/k,\qquad f'(x_\ell)\approx k,
 \qquad
 x_m\approx\frac{\ln(1/y)}k,\qquad |f'(x_m)|\approx ky.
\]
For the upper preimage $x_u$, we show
$f'(x_u)=\Omega(y\sqrt{k})$.
Consequently, the three contributions to $y<b$, after normalization by $\pi(y)$, sum up to
\[
 \frac{1}{\pi(y)}
 \left(
 \frac{\pi(x_\ell)}{f'(x_\ell)}
 +
 \frac{\pi(x_m)}{|f'(x_m)|}
 +
 \frac{\pi(x_u)}{f'(x_u)}
 \right)
 \approx
 \frac{\alpha(y/k)}{\alpha(y)}
 +\frac{\alpha(x_m)}{\alpha(y)\ln(1/y)}
 +O(k^{-1/2}).
\]
The first two terms justify our choice of the factor $1/x$ in the definition of $\pi$: 
replacing it by $1/x^{1+\varepsilon}$ for fixed $\varepsilon>0$ would make it impossible to balance the contribution from $x_\ell$, while replacing it by $1/x^{1-\varepsilon}$ would make it impossible to balance the contribution from $x_m$.

Recall that we want the total normalized contribution to be upper bounded by $1-\gamma$.
Recall also that $\alpha\le1$. Since $k = \omega(\ln^2 n)$, the upper-branch term is
negligible compared with $\gamma$. 
The continuous calculation therefore
suggests choosing $\alpha$ so that $ \frac{\alpha(y/k)}{\alpha(y)}
 +\frac{1}{\alpha(y)\ln(1/y)}+o(\gamma)
\le 1-\gamma$, or 
\begin{equation}\label{eq:to-ver}
 \alpha(y)-\alpha(y/k)
 \ge \frac1{\ln(1/y)}+2\gamma.
\end{equation}
The first term on the right pays for the middle branch; the second leaves a margin
for contraction and approximation errors.
To satisfy the above inequality we define the coefficients as
\[
 \alpha(y)
 =1-c_1\frac{\ln\ln(1/y)}{\ln k}
      -c_2\frac{\ln(1/y)}{\ln n}
      .
\]
Indeed,
\[
 \alpha(y)-\alpha(y/k)
 =
 \frac{c_1}{\ln k}
   \ln\!\left(1+\frac{\ln k}{\ln(1/y)}\right)
   +c_2\frac{\ln k}{\ln n}
 \geq 
   \frac{c_1c_3}{\ln(1/y)}
   +c_2\frac{\ln k}{\ln n}
   ,
\]
where in the last inequality we used that 
$\ln(1/y)\ge\ln(1/b)=\Omega(\ln k)$.
Then, for suitable
constants $c_1,c_2,c_3>0$, inequality \cref{eq:to-ver} is satisfied, and the formal analysis shows that
$\alpha$ is bounded away from zero as desired. 
Thus far, we have assumed $y\in (0,b)$.
The case of $y\in (c,1/2)$ is simpler and is handled by choosing the constant factor $C$ appropriately.

The above continuous calculation provides a close approximation, as concentration restricts the set of states with non-negligible contribution to $y$ to just a small window around each preimage of $y$. However, spacing is still an issue near zero, where a single
state can contribute substantially more than the continuous approximation predicts (see~\cref{fig:lattice-kernels} for an illustration).
In the formal analysis, we bound the normalized contributed error by
$O(k/\sqrt{ny})$, which is significant for small $y$.

We address this issue in two steps.
First, we add to the hitting set $\HH$ all states with
minority count at most $K=k/(\ln n)^{21/20}$; thus $\HH$
consists of all states in $I_\ast\cup[0,K/n]$.
Second, we replace the reference weights $\pi(x)$ by the
\textit{final} weights
\[
 w(x)=\frac{\pi(x)}{1+\sqrt{k/(nx)}}.
\]
This correction smoothly reduces the weights near zero.\footnote{%
This modification is consistent with numerical estimates of the
quasi-stationary distribution, which suggest a modest depletion
of mass near $1/n$ after normalization by $1/x$.}
For a state $y<b$, the lower-branch preimage $x_\ell$ is
approximately $y/k$.
The correction factor in $w(x_\ell)$ is therefore approximately
$(1+k/\sqrt{ny})^{-1}$, compensating for the
$O(k/\sqrt{ny})$ error contributed by $x_\ell$.
To see why reducing the weights also preserves contraction,
we distinguish two regimes.
For small states $K/n<y< kK/(4n)$, the lower branch contributes
negligibly, while the reduced weight $w(y)$ still exceeds the
combined contributions from the other two branches.
For larger states $kK/(4n)\le y<b$, the reduction in $w(y)$ is
small enough to retain a positive contraction margin.

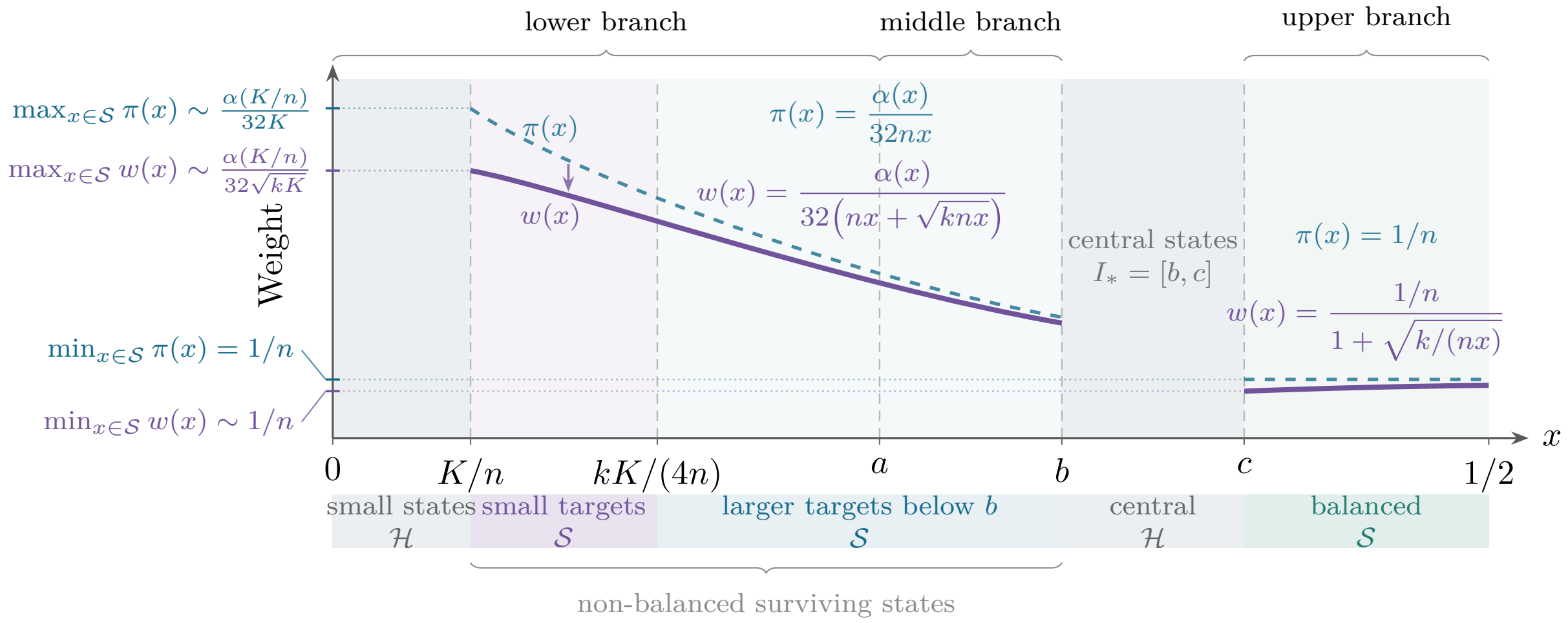
\begin{figure}
\begingroup
\centering
\begin{tikzpicture}[
  x=0.91cm,y=0.75cm,font=\small,
  axis/.style={draw=black!65,line width=0.6pt,-{Stealth[length=1.8mm]}},
  divider/.style={draw=black!28,densely dashed,line width=0.45pt},
  bandtext/.style={font=\scriptsize,align=center},
  branch/.style={decorate,decoration={brace,amplitude=3pt},draw=black!45},
]
\definecolor{WeightBlue}{HTML}{176B8C}
\definecolor{WeightPurple}{HTML}{71539B}
\definecolor{WeightTeal}{HTML}{237C70}
\definecolor{WeightStopped}{HTML}{ECEFF2}

\fill[WeightStopped] (0,0) rectangle (1.55,4.9);
\fill[WeightPurple!7] (1.55,0) rectangle (3.65,4.9);
\fill[WeightBlue!4] (3.65,0) rectangle (8.2,4.9);
\fill[WeightStopped] (8.2,0) rectangle (10.25,4.9);
\fill[WeightTeal!6] (10.25,0) rectangle (13,4.9);
\foreach \x in {1.55,3.65,6.15,8.2,10.25}
  \draw[divider] (\x,0) -- (\x,4.9);
\draw[axis] (0,0) -- (13.45,0) node[right] {$x$};
\draw[axis] (0,0) -- (0,5.1);
\node[rotate=90,anchor=south] at (-0.35,2.5) {Weight};

\foreach \yy/\cc/\lab in {
  4.5/WeightBlue/{\max_{x\in\mathcal S}\pi(x)\sim\frac{\alpha(K/n)}{32K}},
  3.65/WeightPurple/{\max_{x\in\mathcal S}w(x)\sim\frac{\alpha(K/n)}{32\sqrt{kK}}}}{
  \draw[\cc!55,densely dotted,line width=.5pt]
    (0,\yy)--(1.55,\yy);
  \draw[\cc,line width=.65pt] (-.08,\yy)--(.08,\yy);
  \node[text=\cc,anchor=east,font=\scriptsize,inner sep=2pt]
    at (-.14,\yy) {$\lab$};
}
\draw[WeightBlue!45,densely dotted,line width=.5pt]
  (0,.8)--(10.25,.8);
\draw[WeightPurple!45,densely dotted,line width=.5pt]
  (0,.64)--(10.25,.64);
\draw[WeightBlue,line width=.65pt] (-.08,.8)--(.08,.8);
\draw[WeightPurple,line width=.65pt] (-.08,.64)--(.08,.64);
\draw[WeightBlue!70,line width=.45pt] (-.08,.8)--(-.35,1.20);
\node[text=WeightBlue,anchor=east,font=\scriptsize,inner sep=2pt]
  at (-.35,1.20) {$\min_{x\in\mathcal S}\pi(x)=1/n$};
\draw[WeightPurple!70,line width=.45pt] (-.08,.64)--(-.35,.22);
\node[text=WeightPurple,anchor=east,font=\scriptsize,inner sep=2pt]
  at (-.35,.22) {$\min_{x\in\mathcal S}w(x)\sim1/n$};

\draw[branch] (0,5.15) -- (6.15,5.15)
  node[midway,above=5pt,font=\scriptsize] {lower branch};
\draw[branch] (6.15,5.15) -- (8.2,5.15)
  node[midway,above=5pt,font=\scriptsize] {middle branch};
\draw[branch] (10.25,5.15) -- (13,5.15)
  node[midway,above=5pt,font=\scriptsize] {upper branch};
\node[align=center,text=black!55,font=\scriptsize] at (9.225,2.45)
  {central states\\$I_\ast=[b,c]$};

\draw[WeightBlue!80,dashed,line width=1.0pt]
  (1.55,4.5) .. controls (2.5,3.7) and (5.7,2.2) .. (8.2,1.65);
\draw[WeightPurple,line width=1.5pt]
  (1.55,3.65) .. controls (2.5,3.45) and (5.7,2.10) .. (8.2,1.57);
\node[text=WeightBlue!90,font=\scriptsize] at (2.45,4.22) {$\pi(x)$};
\node[text=WeightPurple,font=\scriptsize] at (2.45,3.02) {$w(x)$};
\draw[-{Stealth[length=1.6mm]},WeightPurple!80,line width=.7pt]
  (2.65,3.74) -- (2.65,3.36);

\node[text=WeightBlue!90,font=\scriptsize] at (5.85,4.45)
  {$\displaystyle \pi(x)=\frac{\alpha(x)}{32nx}$};
\node[text=WeightPurple,font=\scriptsize] at (5.85,3.25)
  {$\displaystyle w(x)=\frac{\alpha(x)}{32\bigl(nx+\sqrt{knx}\bigr)}$};

\draw[WeightBlue!80,dashed,line width=1.0pt]
  (10.25,.8) -- (13,.8);
\draw[WeightPurple,line width=1.5pt]
  (10.25,.64) .. controls (11.1,.68) and (12.1,.71) .. (13,.72);
\node[text=WeightBlue!90,font=\scriptsize,above=5pt] at (11.625,2.15)
  {$\pi(x)=1/n$};
\node[text=WeightPurple,font=\scriptsize] at (11.625,1.6)
  {$\displaystyle w(x)=\frac{1/n}{1+\sqrt{k/(nx)}}$};

\foreach \x/\lab in {
  0/0,1.55/{K/n},3.65/{kK/(4n)},6.15/a,8.2/b,10.25/c,13/{1/2}}{
  \draw[black!60] (\x,0) -- (\x,-.09);
  \node[below=2pt] at (\x,0) {$\lab$};
}

\fill[WeightStopped] (0,-.77) rectangle (1.55,-1.50);
\fill[WeightPurple!16] (1.55,-.77) rectangle (3.65,-1.50);
\fill[WeightBlue!10] (3.65,-.77) rectangle (8.2,-1.50);
\fill[WeightStopped] (8.2,-.77) rectangle (10.25,-1.50);
\fill[WeightTeal!13] (10.25,-.77) rectangle (13,-1.50);
\node[bandtext,text=black!60] at (.775,-1.135)
  {small states\\$\mathcal H$};
\node[bandtext,text=WeightPurple] at (2.6,-1.135)
  {small targets\\$\mathcal S$};
\node[bandtext,text=WeightBlue] at (5.925,-1.135)
  {larger targets below $b$\\$\mathcal S$};
\node[bandtext,text=black!60] at (9.225,-1.135)
  {central\\$\mathcal H$};
\node[bandtext,text=WeightTeal] at (11.625,-1.135)
  {balanced\\$\mathcal S$};
\draw[decorate,decoration={brace,mirror,amplitude=3pt},black!45]
  (1.55,-1.70) -- (8.2,-1.70)
  node[midway,below=5pt,font=\scriptsize] {non-balanced surviving states};

\end{tikzpicture}
\endgroup
\captionsetup{skip=0pt}
\caption{Reference weights $\pi$ (dashed) and final weights
$w(x)=\pi(x)/(1+\sqrt{k/(nx)})$ (solid).
The correction reduces weights smoothly throughout set
$\mathcal S$, with stronger reduction near $K/n$.
The boundary $kK/(4n)$ separates the small- and larger-target cases
in the contraction proof. 
}
\label{fig:final-weight-vector}
\end{figure}

\paragraph{From $\HH$ to consensus.}
It remains to bound the consensus time starting from a state in $\HH$.
We consider the intervals $\ell^i(I_\ast)$, where $\ell$ is the inverse of the lower branch and $\ell^i$ denotes its $i$-fold composition.
Every point in $\ell^i(I_\ast)$ reaches $I_\ast$ after $i$ applications of the deterministic map $f$, all along the lower branch.
Our aim is to place the entire small-state interval $[1/n,K/n]$ inside one such inverse image, with enough slack at both endpoints to accommodate sampling fluctuations (see \cref{fig:placement}(a) for an illustration).

The residue condition in \cref{thm:intro:upper-bound} ensures precisely this containment, with
$i=d-1=\ln n/\ln k+O(1)$.
Using concentration bounds, we show that the probabilistic chain closely tracks the deterministic trajectory from every state $x\in[1/n,K/n]$.
The slack in the containment guarantees that the chain reaches an \textit{inner} central interval $I_\ast^{\mathrm{in}}$ with high probability.
From there, the next round reaches consensus with high probability.
An initial state in $I_\ast\setminus I_\ast^{\mathrm{in}}$ does not in general give such a strong one-step guarantee.
It does, however, lead to a minority of at most $K/n$ with high probability.
From there, the small-state argument above applies.

We remark that the cutoff $K$ balances two requirements.
Increasing $K$ helps the contraction argument, as it reduces the maximum lattice error of $O(\sqrt{k/K})$.
However, the consensus argument requires
\[
    2\ln n\le {k^d}/{n}\le {k}/{(5K)}.
\]
(For $K = k/(\ln n)^{21/20}$ this is precisely the residue condition in \cref{thm:intro:upper-bound}.)
Thus increasing $K$ narrows the admissible window for $k^d/n$. 
Our parameter choice allows for sample sizes as small as
$(\ln n)^{21/10}$, while still ensuring that a constant fraction of the odd
integers in $[(\ln n)^\phi,2(\ln n)^\phi]$ are admissible, for every fixed $\phi\ge21/10$.

\paragraph{Dealing with sources.}
When there are sources, we must also keep track of whether their common opinion is currently the minority.
Both previous arguments, the hitting-time bound and the consensus time from $\HH$, carry over to this setting.  
For the hitting-time bound we compare the transition probabilities with their source-free counterparts.
Apart from exceptionally rare outcomes, each transition probability
within $\SS$ is at most
$1+O(\varrho\sqrt{\ln n/K})$ times the corresponding source-free probability.
The bound on $\varrho$ from \cref{thm:intro:upper-bound}, that is, $\varrho = O(\gamma \sqrt{K/\ln n})$, ensures that this increase can be absorbed into the
contraction margin $\gamma$, preserving the asymptotic hitting-time bound.

The second argument also carries over: fixing the opinions of
$\varrho$ agents introduces an additive perturbation of at most
$\varrho$ in the minority count at each update, which is sufficiently
small under our assumptions.
Thus, starting from any minority count between $1$ and $K$, the chain
reaches $I_\ast^{\mathrm{in}}$ with high probability, with the minority
opinion remaining unchanged throughout.
The final update from the central interval requires some care. 
From $I_\ast^{\mathrm{in}}$, all non-source agents adopt the current minority
opinion with high probability.
If the sources hold this opinion, there is consensus.
Otherwise, the sources become the minority, and the minority count is $\varrho\le K$.
The small-state argument then applies again: the sources' opinion grows, remaining the minority until the chain reaches
$I_\ast^{\mathrm{in}}$.
The next step then reaches consensus on the sources' opinion.

\paragraph{Lower bounds.}
We show the nearly matching lower bound by constructing a cycle of the deterministic map that avoids zero and the central interval.
Starting from a minority fraction $z=n^{-1/2+o(1)}$, the trajectory takes
$\Theta(\ln n/\ln k)$ steps on the lower branch, followed by a single step on the middle branch that returns it to $z$.
Although the cycle is unstable, in the sense that small perturbations
are amplified over each full traversal, this amplification is mild enough
for the probabilistic chain to follow it for many repetitions.

To establish this, we track the chain's relative deviations from the cycle, similar to our analysis of the consensus time from $\HH$. If $x$ is the current chain state and $y$ is the corresponding cycle point, we measure the relative deviation by 
$|\ln(x/y)|$.
In the lower branch, applying $f$ to both points does not increase this
deviation. 
In the middle branch, the deviation increases
by at most a factor of $O(\ln n)$.
Thus an entire cycle amplifies existing deviations by only a factor $O(\ln n)$.
We bound additional errors introduced at each step by sampling, using concentration bounds.
Since every point on the cycle has minority count at least $nz=n^{1/2+o(1)}$, concentration makes the relative sampling errors
polynomially small.
Starting from $z$, we can therefore track 
$\Theta(\ln n/\ln\ln n)$ repetitions with high probability.
Multiplying by the cycle length gives the lower bound
of $\Omega(\ln^2 n/(\ln k\,\ln\ln n))$.

For the exponential-in-$k$ lower bound with one source, we show that the chain returns repeatedly to the starting configuration, where the source is the sole holder of its opinion.
Under the residue  condition  in
\cref{prop:intro:negative-results}(a), the initial minority count of one grows along the lower branch.
Then, a step in the middle branch brings the chain well inside $I_\ast$,
but switches the minority to the opposite opinion.
In the next round, all non-source agents adopt that opposite opinion, leaving the source alone again.
This entire sequence occurs with probability $1-e^{-\Omega(k)}$.
Repeated returns therefore prevent consensus for $e^{\Omega(k)}$ rounds with high probability.
Here, the residue condition determines which opinion is the minority when the chain reaches the central interval (see \cref{fig:placement}).

Finally, for the small sample sizes in
\cref{prop:intro:negative-results}(b), we identify a set of configurations that the chain very rarely leaves.
We choose a threshold $m=\Theta(n(4/5)^k/k)$ such that, whenever both
opinions have a count of at least $m$ each, their expected counts after one step are at least $4m$.
By Chernoff bounds the probability of either count falling below $m$ is exponentially small in $m$.
The bound on $k$ gives $m=\Omega(n^\varepsilon/k)$,
and a union bound thus shows that the chain avoids consensus for
$e^{\Omega(n^\varepsilon/k)}$ rounds with high probability.

\subsection{Other Related Work}

Boczkowski, Korman and Natale~\cite{BoczkowskiKN19} introduced self-stabilizing
synchronous bit dissemination and gave a polylogarithmic-round
protocol using three-bit messages.
The clock-synchronization and simulation techniques of
Bastide, Giakkoupis and Saribekyan~\cite{BastideGS21} allow the message size to be
reduced to one bit.
In these protocols, however, an agent's message need not be the same as its current opinion.
Korman and Vacus~\cite{KormanV24} studied the more restrictive
passive-communication model, in which agents observe only the
opinions of sampled agents.
Their trend-following protocol compares opinion frequencies in
consecutive samples and converges in $O(\log^{5/2} n)$ rounds with
high probability, using $\Theta(\log n)$ samples per round and
$O(\log\log n)$ bits of memory per agent.
For an overview of bit dissemination under passive communication,
see~\cite{Vacus24}.

As discussed above, Becchetti et al.~\cite{BecchettiCPTVZ24}
showed that fast synchronous bit dissemination is possible without
memory: for $k=\Omega(\sqrt{n\log n})$ and $k\le n/2$,
the \minority dynamics solves both consensus and bit dissemination
in $O(\log n)$ expected rounds and $O(\log^2 n)$ rounds with high
probability.
Under sequential random updates, the same dynamics has
worst-case expected convergence time $e^{\Omega(kn)}$,
even without sources.
More generally, Becchetti, Clementi, Korman, Pasquale, Trevisan and Vacus~\cite{BecchettiCKPTV23} proved
that every memoryless bit-dissemination protocol under passive
communication requires $\Omega(n^2)$ individual updates in
expectation in the sequential random-update model, even if the
updating agent observes the entire population.
For synchronous passive communication, D'Archivio and
Vacus~\cite{DArchivioV24} proved an almost-linear worst-case
lower bound with high probability for every memoryless
bit-dissemination protocol with constant sample size.

In the population-protocol model, Dudek and
Kosowski~\cite{DudekK18} developed a constant-state,
self-stabilizing broadcasting protocol based on self-organizing
oscillations.
It converges within $O(n\log^2 n)$ random pairwise interactions
with high probability.
Its interaction rules use states beyond the output opinion
and distinguish source states.
Agents with fixed input states, analogous to our sources,
also appear in the comparison dynamics of
Alistarh, Töpfer and Uznański~\cite{Alistarh0U21}, which compare the
concentrations of two input types, and in the catalytic-input
model of Amir, Aspnes and Lazarsfeld~\cite{AmirAL20}, where worker agents
solve approximate majority over the fixed inputs.
These protocols expose auxiliary states and distinguish sources
or input agents from the rest of the population, so they fall
outside the passive-communication model.

Consensus without sources has been studied extensively; see
the survey~\cite{BecchettiCN20}.
Representative protocols include the voter
model~\cite{BEJSP04,HassinP01},
2-Choices~\cite{DoerrGMSS11},
3-Majority~\cite{BecchettiCNPST17}, and
Undecided-State dynamics~\cite{AngluinAE08}.
Recent work gives convergence bounds for 2-Choices and
3-Majority~\cite{ShimizuS25}, and for Undecided-State
dynamics~\cite{CooperMRSS26}, with arbitrarily many initial opinions.
Becker and Panagiotou~\cite{BP26} gave a 
distributional analysis of binary majority protocols,
revealing periodic effects in the centered runtime distribution.
These effects, however, do not change the asymptotic order
of the consensus time. Majority-based rules typically amplify an initial imbalance,
whereas bit dissemination requires convergence to the source's
opinion even when it is initially held by a single agent.

A related line of work studies time--space trade-offs for
exact majority in population
protocols~\cite{AlistarhAG18,BerenbrinkEFKKR21,DotyEGSSU21}.
In particular, Doty, Eftekhari, Gąsieniec, Severson, Stachowiak and Uznański~\cite{DotyEGSSU21} gave a stable
protocol using $O(\log n)$ states per agent and
$O(n\log n)$ pairwise interactions in expectation.
These protocols use auxiliary states to identify the initial
majority, even when its advantage is only one agent.

For discrete Lotka--Volterra population protocols,
Czyzowicz, Gąsieniec, Kosowski, Kranakis, Spirakis and Uznański~\cite{CzyzowiczGKKSU22} proved polynomial-time
absorption on the complete graph, including for
rock--paper--scissors dynamics.
F\"ugger, Nowak and Rybicki~\cite{FuggerNR24} studied majority-consensus
thresholds in competitive Lotka--Volterra populations,
where the population size can change.

The source assumption also connects bit dissemination to opinion
dynamics with stubborn agents, or zealots, whose opinions remain
fixed.
Such agents have been studied in the voter
model~\cite{MobiliaPR07,Yildiz13} and in majority
dynamics~\cite{MukhopadhyayMR20}.
With conflicting stubborn opinions, consensus is impossible,
and these works study the resulting stationary behavior and
opinion fluctuations.
Bit dissemination instead seeks rapid agreement on the opinion
shared by all sources.
Berenbrink, Biermeier and Hahn~\cite{BerenbrinkBH24} studied a different
form of stubbornness in Undecided-State dynamics: agents holding
a preferred opinion resist changing it with a specified
probability, rather than belonging to a fixed set of sources.

In independent parallel work \cite{petraSTOC2027}, Berenbrink, Giriyan, G{\"o}tte, and Richa have shown that \minority converges in $O(\ln^2n/\ln\ln n)$ rounds in expectation, and in $O(\ln^2n)$ rounds w.h.p., from every source-free initial configuration if the sample size $k$ is odd and $k=\Theta(\log^2n)$.

\subsection{Open Problems}
\label{sec:conclusion}


Several questions remain open. A central challenge is to relax the residue condition on $k$ in \cref{eq:ub_fractional}, either for the original dynamics or through suitable modifications of the update rule. In particular, it would be interesting to determine whether this condition can be weakened in the absence of sources. Experiments suggest that probabilistic variants, which reduce the probability of adopting a very small sampled minority, may allow fast convergence for a larger set of values of $k$.

Another natural direction is to reduce the exponent in the polylogarithmic sample size and, more generally, to determine the minimum sampling requirements for fast minority-based consensus. Further questions concern robustness against adversarial behavior and extensions to multiple opinions.

\paragraph{Organization of the Paper.}
After the preliminaries in \cref{sec:preliminaries}, in
\Cref{sec:upper-bound-sf} we state two key lemmas and derive the source-free
upper bound from them.
\Cref{sec:setup} proves the hitting-time bound using a weighted contraction
argument, whose transition estimates are established in
\cref{sec:transition-estimates}.
\Cref{sec:tracking} develops the stochastic tracking tools used in
\crefrange{sec:HtoCOnsensus}{sec:lowerBounds}.
\Cref{sec:HtoCOnsensus} proves fast convergence from $\HH$ to consensus,
completing the source-free analysis.
\Cref{sec:sources} adapts the analysis, including the tracking tools, to
sources, and \cref{sec:lowerBounds} proves the lower bounds.
The appendices contain a glossary, probabilistic tools, and additional figures.

\section{Preliminaries}\label{sec:preliminaries}

\subsection{Description of the Dynamics and the Minority Chain}

Here we consider just the source-free case, and postpone defining the variant with sources to \cref{sec:sources}. 
There are $n$ agents, each holding one of two opinions. In each synchronous
round, every agent independently samples $k$ agents uniformly with replacement,
including itself among the possible samples. It adopts the less frequent
opinion \textit{present} in its sample. Thus a unanimous sample causes adoption
of its single opinion. 
We assume that both $n$ and $k$ are odd.

We write $X_t$ for the minority fraction after round $t$. Then, $(X_t)_{t\geq 0}$ is a Markov chain with
state space 
\[
 \XX=\left\{0,\frac{1}{n},\ldots,\frac{n-1}{2n}\right\}.
\]
The state $0$ is consensus and is absorbing. 
Given $X_t=x$, the probability that an agent adopts the current minority opinion is
\begin{equation}\label{eq:px}
    p(x) = \Pr \left(\mathrm{Bin}(k,x)\in\left\{1,\dots, \tfrac{k-1}{2}\right\}\cup\{k\} \right)
    .
\end{equation}
Indeed, the sample must contain between $1$ and $\frac{k-1}{2}$ copies, or $k$
copies of that opinion. 
Given $X_t=x$, let $Z$ count the agents holding the current minority
opinion after the next update.
Then,
\[
 Z \sim\Bin(n,p(x)),\qquad X_{t+1}=\frac{\min\{ Z,n- Z\}}n.
\]
The minimum computes the minority count even when the two opinions exchange
roles. 
We call the map $z\mapsto\min\{z,1-z\}$ \textit{folding}. 
Consequently, the transition probability to state $y=s/n \in\XX$ is $\Pr(Z=s)+\Pr(Z=n-s)$.

\cref{fig:map} illustrates the two maps $x\mapsto p(x)$ and $x\mapsto \min\{p(x),1-p(x)\}$.
The latter approximates the chain ignoring sampling fluctuations.
\cref{tab:branch-behaviour} summarizes the behavior of the chain in the three branches and the central interval, as described in the introduction. 
The auxiliary chain we introduce next makes the three branches explicit and allows us to analyze the sampling fluctuations
around them.

\begin{table}[t]
\centering
\small
\renewcommand{\arraystretch}{1.2}
\begin{tabular*}
{\textwidth}{@{\extracolsep{\fill}}l l l l@{}}
\toprule
Position of $x$ & \makecell{Expected next\\minority fraction}  & \makecell{Typical next\\minority opinion} & \makecell{Typical minority\\sample count} \\
\midrule
\textbf{Lower} $(0,a)$
& $\approx 1-(1-x)^k \approx kx$
& preserved
& usually $0$ or $1$ \\

\textbf{Middle} $[a,b)$
& $\approx (1-x)^k \approx e^{-kx}$
& switched
& usually $\geq 1$ and $\ll k/2$\\

\textbf{Central} $[b,c]$
& $\in [0,2/n]$ 
& switched / consensus
& between $1$ and $(k-1)/2$ \\

\textbf{Upper} $(c,1/2)$
& $ \approx q(x)<x$
& switched, unless $x\approx 1/2$
& near $kx$  \\
\bottomrule
\end{tabular*}
\caption{Qualitative behavior of the minority chain $(X_t)_{t\geq 0}$ in the three branches and the central interval.
The approximations $1-(1-x)^k\approx kx$ and
$(1-x)^k\approx e^{-kx}$ require, respectively, $kx=o(1)$ and $kx^2=o(1)$.}
\label{tab:branch-behaviour}
\end{table}

\subsection{Auxiliary Chain and the Deterministic Map}\label{sec:branches}
We describe an auxiliary chain $(X'_t)_{t\geq 0}$ that approximates the original minority chain.
It is obtained by simplifying the expression for the probability of an agent to adopt the minority opinion. 
Define
\begin{equation}
    \label{eq:qx}
    q(x)=\Pr\left(\Bin(k,x)\ge\frac{k+1}{2}\right),
    \quad
    x \in [0,1/2].
\end{equation}
Let $L=\ln n$ and set
\begin{equation*}
 a=1-2^{-1/k},\qquad b=1-e^{-L/k},\qquad q(c)=1/n,
 \qquad I_\ast=[b,c].
\end{equation*}
Note that $a$ is the solution of the equation $1-(1-a)^k = (1-a)^k = 1/2$, and $b$ the solution of $(1-b)^k = 1/n$.
Function $q$ is strictly increasing on $[0,1/2]$, with endpoint values $0$ and $1/2$, so $c$ is well-defined. 
We have 
\begin{equation}\label{eq:estimates_a_b_c}
    a 
    =
    \frac{\ln2}{k} \left(1+O\left(\frac1{k}\right)\right)
    ,\quad
    b 
    =
    \frac{L}{k} \left(1 + O\left(\frac{L}{k}\right)\right)
    ,\quad
    c \geq \frac12 - \sqrt\frac{L}{2k}
    ,
\end{equation}
where the first two estimates follow from Taylor expansions, and the third follows from a Chernoff bound (\cref{lem:binomial-chernoff}), which gives $1/n = q(c) \leq e^{-2k(1/2-c)^2}$.

\begin{remark}\label{rem:b_less_than_c}
For $k \geq 8L$, we have $b = 1 - e^{-L/k} < L/k \le 1/8$, and  $c \geq 1/2 - \sqrt{\frac{L}{2k} } \geq 1/4 $. \end{remark}

In the following we assume $k \geq 8L$.
Therefore, $0 < a < b < c < 1/2$.
We use the following map $f\colon [0,1/2]\to[0,1/2]$ to approximate the expected minority fraction in one step, 
where
\begin{equation}
\label{def:f}
 f(x)=\begin{cases}
  1-(1-x)^k,&0\le x<a,\\
  (1-x)^k,&a\le x<b,\\
  0, & b \le x  \le c, \\
  q(x),&c<x\le1/2.
 \end{cases}
\end{equation}
As before, 
we refer to the three non-zero branches as the \textit{lower}, \textit{middle}, and \textit{upper}, and we write them
as $f_\ell,f_m,f_u$. 
Each takes values at most $1/2$.
We refer to the states in $(0,a)$, $[a,b)$, and $(c,1/2)$ as \textit{lower}, \textit{middle}, and \textit{upper} states. 
We alternatively refer to upper states as \textit{balanced}, and to lower and middle states as \textit{non-balanced}.
The states in $I_\ast$ are called \textit{central} states. 
For the lower and middle branches, we use the inverse formulas
\[
 \ell(y)=1-(1-y)^{1/k},\qquad m(y)=1-y^{1/k},
 \qquad y\in[0,1/2].
\]
For the upper branch, let $u\colon[0,1/2]\to[0,1/2]$ denote the inverse
of $q$. These definitions extend the inverse maps beyond the ranges
of the corresponding branches of $f$.

We can now define the auxiliary chain $(X'_t)_{t\ge0}$.
Given $X'_t=x$, sample
\[
 R_{t+1} \sim\Bin(n,f(x)),
 \qquad
 X'_{t+1}=\frac{\min\{ R_{t+1},n-R_{t+1}\}}{n}.
\]
On the lower branch, $f_\ell$ approximates adoption of the
current minority opinion; on the middle and upper branches,
$f_m$ and $f_u$ approximate adoption of the opposite opinion.
Thus, $R_{t+1}$ counts agents holding the opinion expected to be
in the minority after the update. Therefore, the minimum count is typically $R_{t+1}$, unless $f(x)$ is very close to $1/2$.

The next lemma shows that $X'_t$ closely approximates $X_t$ outside $I_\ast$.
For $x\in I_\ast$, we switch to the actual chain, and use a direct argument to show that most, if not all, agents adopt the current minority opinion (see \cref{lem:central-small}). Hence, it suffices to analyze the auxiliary chain on the non-zero branches.





\begin{lemma}[One-step comparison]\label{lem:comparison}
Suppose that $k \geq 8L$.
For all $x\in\XX\setminus I_\ast$, 
given $X_t=X'_t=x$, the total variation distance
between the laws of $X_{t+1}$ and $X'_{t+1}$ is at most
$
 n(3/4)^k 
 \leq
 1/n
 .
$
\end{lemma}
\begin{proof}
Recall the definitions of $p(x)$ and $q(x)$ from \cref{eq:px,eq:qx}, and note
\[
 p(x)=1-q(x)-(1-x)^k+x^k.
\]
For $x<b$, as $b \le 1/8$ by \cref{rem:b_less_than_c}, 
the binomial Chernoff bound (\cref{lem:binomial-chernoff}) gives
$0\le q(x)-x^k\le q(x)\le 
(4x(1-x))^{k/2} \le
2^{-k/2}$.
We have
\[
 f_\ell(x)-p(x)=q(x)-x^k\quad(x<a),\qquad
 1-p(x)-f_m(x)=q(x)-x^k\quad(a\le x<b).
\]
For $x>c$, since $c \geq 1/4$ by \cref{rem:b_less_than_c}, 
\[
 0\le1-p(x)-q(x)=(1-x)^k-x^k\le(3/4)^k.
\]
Binomial laws with the same number of trials $n$ and with parameters $v,w$ can be coupled such that their disagreement probability is at most $n|v-w|$, by using the same independent uniform random
variables for the Bernoulli trials.
On the lower branch we couple $\Bin(n,p(x))$ with $\Bin(n,f(x))$. 
On the middle and upper branches, we couple $\Bin(n,1-p(x))$ with $\Bin(n,f(x))$, and use that $\Bin(n,p(x))$ and $\Bin(n,1-p(x))$ are identical under folding.
Folding cannot increase total variation distance, so the
comparison error is at most
\[
 n\max\{2^{-k/2},(3/4)^k\}=n(3/4)^k.
 \qedhere
\]
\end{proof}

\section{Consensus without Sources}
\label{sec:upper-bound-sf}

We prove our main result, the upper bound for \minority stated
in \cref{thm:intro:upper-bound}.
The proof relies on two key lemmas, stated below and proved in
\cref{sec:setup,sec:transition-estimates,sec:tracking,sec:HtoCOnsensus}.
We focus on the source-free case; the case with sources is treated
in \cref{sec:sources}.
%
%
Throughout the proof 
we assume\footnote{More precisely, these assumptions apply throughout
\crefrange{sec:upper-bound-sf}{sec:transition-estimates} and
\cref{sec:HtoCOnsensus}, while lemmas in
\cref{sec:tracking} state their own weaker assumptions. 
}
\begin{equation}\label{eq:regime}
 k\ge L^{21/10},\qquad k=n^{o(1)}.
\end{equation}
Set
\[
     K=\frac{k}{L^{21/20}}
     ,\qquad D=\frac L{\ln k}
     ,\qquad
     \HH = \XX\cap\bigl([0,K/n]\cup I_\ast\bigr)
     ,\qquad
    \SS=\XX\setminus \HH
     .
\]
Thus $\HH$ consists of the small-state region
$[0,K/n]$ and the central interval $I_\ast$, restricted to $\XX$, while $\SS$ contains the remaining states.
Parameter $K$ is a count threshold and it need not be an integer.
Under \cref{eq:regime},
\[
 K\ge L^{21/20},\qquad
 \frac{K}{L\ln L}\ge\frac{L^{1/20}}{\ln L} = \omega(1),
 \qquad kK=n^{o(1)}.
\]
Define also the hitting times
\[
    \tau_\HH=\inf\{t\ge0:X_t\in\HH\}
    ,\qquad
    \tau_0=\inf\{t\ge0:X_t=0\}
    .
\]

The proof first bounds the time to reach set $\HH$, 
in \cref{thm:hitting},
and then bounds the time until consensus is reached from $\HH$, in \cref{thm:consensus}. 

\begin{lemma}[Hitting $\HH$]\label{thm:hitting}
Under \cref{eq:regime}, 
there is a constant $C>0$ such that, for any initial configuration $x\in \SS$, 
\[
\Pr_x \left( \tau_\HH>C D L \right)\le n^{-1}
 .
\]
\end{lemma}

\begin{lemma}[Consensus from $\HH$]\label{thm:consensus}
Under \cref{eq:ub_fractional},
for any initial configuration $x\in \HH$,
\[
 \Pr_x \left(\tau_0>  D + 2 \right)\le 4n^{-1/2}.
\]
\end{lemma}

\begin{proof}[Proof of \cref{thm:intro:upper-bound} (without sources)]
Combining \cref{thm:hitting,thm:consensus}, a union bound, and the strong Markov property, we obtain for any 
$x\in\XX$, 
\[
    \Pr_x \left(\tau_0> CDL+D + 2 \right)\le n^{-1} +4n^{-1/2} \leq 5n^{-1/2}
    .\qedhere
\]
\end{proof}

As explained in \cref{sec:intro:techniques},
we bound the hitting time of $\HH$ using a weighted contraction argument.
In \cref{sec:setup}, we construct the weight vector and prove
\cref{thm:hitting}, using the weighted transition estimates established
in \cref{sec:transition-estimates}.
To bound the time to reach consensus from $\HH$, we combine
stochastic tracking estimates with the residue condition.
We develop these estimates in \cref{sec:tracking} and use them
in \cref{sec:HtoCOnsensus} to prove \cref{thm:consensus}.

\section{Bounding the Hitting Time of \texorpdfstring{$\HH$}{H}}
\label{sec:setup}


In this section, we prove \cref{thm:hitting}, which bounds the time
until the chain reaches $\HH$.
We first define the stopped auxiliary chain, then introduce
reference weights and modify them to obtain the final weight vector.
Next, we state the weighted transition estimates, whose proofs
are deferred to \cref{sec:transition-estimates}.
These estimates establish contraction at each step, from which we derive the hitting-time bound.

\subsection{The Stopped Auxiliary Chain}

We consider the auxiliary chain $(X'_t)_{t\ge0}$ stopped upon
first entering $\HH$.
We call the states in $\SS=\XX\setminus\HH$ \textit{surviving states}.
For $s\in\{0,\ldots,n\}$ and $p\in[0,1]$, write
\[
 P_s(p)=\Pr\left(\Bin(n,p)=s\right)
       =\binom ns p^s(1-p)^{n-s}.
\]
Let $Q$ be the matrix indexed by $\SS$, with entries
\begin{equation}\label{eq:kernel}
 Q(x,y)=P_{ny}(f(x))+P_{n-ny}(f(x)),
 \qquad x,y\in\SS.
\end{equation}
The two terms account for the folding operation in the auxiliary chain 
update.
The matrix $Q$ records only transitions between surviving states;
transitions into $\HH$ are omitted.
Thus, for every $x\in\SS$,
\[
 \sum_{y\in\SS}Q(x,y)
 =\Pr_x(X'_1\in\SS)\le1,
\]
and the missing mass is the probability of entering $\HH$ in
the next round.
Let $\tau'_\HH=\inf\{t\ge0:X'_t\in\HH\}$.
Since matrix multiplication sums only over surviving states,
$Q^t(x,y)$ is the probability of reaching $y$ after $t$ rounds
without having entered $\HH$.
Summing over $y\in\SS$ gives, for every $x\in\SS$ and $t\ge0$,
\begin{equation}\label{eq:survival}
 \Pr_x(\tau'_\HH>t)=\sum_{y\in\SS}Q^t(x,y).
\end{equation}

\subsection{Reference Weights and the Continuous Calculation}

We construct the weight vector in two steps. First, we choose
\textit{reference weights} $\pi$ by considering a continuous approximation
to the chain. We then reduce the weights of the smallest surviving
states to control the \textit{lattice} error, caused by the discrete state space.

The reference weights are
\[
 \pi(x)=
 \begin{cases}  \alpha(x)/(32nx),&x\in \SS\cap(K/n,b),\\
  1/n,&x\in \SS\cap(c,1/2),
 \end{cases}
\]
where the coefficient $\alpha$, defined below in \cref{eq:talpha,eq:coefficient}, is increasing and satisfies $0<\alpha(x)\le1$. Thus $\pi$ assigns positive weight to every surviving state. 

In \cref{sec:intro:techniques}, we provided intuition for choosing coefficients $\alpha$.
Below we revisit this intuition and align it more closely with the formal proof.
As before we ignore sampling fluctuations and lattice spacing; thus we assume the state space is continuous. 
The weights above then correspond
to a \textit{density}
\[
 \rho(x)=
 \begin{cases}
  \alpha(x)/(32x),&K/n<x<b,\\
  1,&c<x<1/2. \\
 \end{cases}
\]
We set $\rho(x)=0$ outside $(K/n,b)\cup(c,1/2)$,
so preimages outside the surviving region contribute no incoming mass.
The discrete reference weight is $\pi(x)=\rho(x)/n$.
We seek a density for which the total incoming density at each
surviving state is smaller than the density assigned to that state.

Fix a surviving state $y\in \SS\cap(K/n,b)$.
The incoming density
at $y$, from a deterministic branch with inverse $r\in\{\ell,m,u\}$,  is $\rho(r(y))|r'(y)|$, 
where the derivative accounts for the length of the interval around $r(y)$ mapped into a small neighborhood of $y$ (cf.~\cref{fig:three-inverses}).
Then the normalized incoming density contribution from branch $r$ is
\[
    \frac{\rho(r(y))|r'(y)|}{\rho(y)}.
\]
For the lower branch, $\ell(y)\approx y/k$ and $\ell'(y)\approx1/k$, thus the contribution is
\[
 \frac{\rho(\ell(y))\ell'(y)}{\rho(y)}
 =
 \frac{\alpha(\ell(y))}{\alpha(y)}
 \frac{y\ell'(y)}{\ell(y)}
 \approx
 \frac{\alpha(y/k)}{\alpha(y)}.
\]
For the middle branch, 
$|m'(y)|\le\frac{m(y)}{y\ln(1/y)}$
from
\cref{lem:inverse}, and using $\alpha(m(y))\leq 1$,  we get
\[
 \frac{\rho(m(y))|m'(y)|}{\rho(y)}
 =
 \frac{\alpha(m(y))}{\alpha(y)}
 \frac{y|m'(y)|}{m(y)}
 \le
 \frac{1}{\alpha(y)\ln(1/y)}.
\]
Finally, the contribution of the upper branch is negligible,
\[
 \frac{\rho(u(y))u'(y)}{\rho(y)}
 =
 \frac{32yu'(y)}{\alpha(y)}
 =
 \frac{O(k^{-1/2})}{\alpha(y)},
\]
since  $\rho(u(y))=1$ and $u'(y)= O\left(\frac{1}{y\sqrt k}\right)$ by \cref{lem:inverse}.
Ignoring approximation errors, these
estimates suggest controlling the expression
\begin{equation}
    \label{eq:contributions}
    \frac{\alpha(y/k)}{\alpha(y)}
    +
    \frac{1}{\alpha(y)\ln(1/y)}
    +
    \frac{O(k^{-1/2})}{\alpha(y)}
    .
\end{equation}
We want this sum to be at most $1- \gamma$.

Write
\begin{equation}
    \label{eq:talpha}
 t=\ln(1/y),
 \qquad
 \alpha(y)=A(\ln(1/y))=A(t)
 ,
\end{equation}
and define
\begin{equation}\label{eq:coefficient}
 A(t)=1-\frac{9\ln t}{5 \ln k}-\frac{t}{8L},
 \qquad 1\le t\le L+\ln k+2.
\end{equation}

%
Below we verify some basic properties of the weight coefficients and the reference weights. 

\begin{lemma}[Bounds on the coefficients]\label{lem:coefficient}
The function $A$ is decreasing, and $\alpha$ is increasing.
For $1\le t\le L$, 
\[
 1/56\le A(t)\le1.
\]
On the extended domain $[1,L+\ln k+2]$, we have
$A(t)\ge1/112$ and $\sup|A'(t)|=o(1)$.
\end{lemma}
\begin{proof}
Since $\ln k\ge(21/10)\ln L$ and $1\le t\le L$,
\[
 A(t)\ge1-\frac{9\ln L}{5\ln k}-\frac18
 \ge1-\frac67-\frac18=\frac1{56}.
\]
Moreover,
\[
 A'(t)=-\frac9{5t\ln k}-\frac1{8L}<0,
 \qquad\sup_{t\ge1}|A'(t)|=o(1).
\]
On the extension beyond $L$, the additional decrease is
\[
 \frac9{5\ln k}\ln\left(1+\frac{\ln k+2}{L}\right)
 +\frac{\ln k+2}{8L}=o(1).
\]
Hence $A\ge1/112$ throughout the extended domain. Finally,
$\alpha(x)=A(\ln(1/x))$ is increasing as a composition of decreasing
functions.
\end{proof}

We next verify a contraction margin $\gamma =\Omega(1/D)$, for the normalized contribution \cref{eq:contributions} suggested by the continuous calculation.
Since the third term is $o(1/D)$, it suffices to consider just the first two terms.

\begin{lemma}[The continuous contraction margin]\label{lem:margin}
For every state $y\in \SS\cap(K/n,b)$,
\begin{equation}\label{eq:ideal-margin}
 \frac{\alpha(y/k)}{\alpha(y)}
 +\frac1{\alpha(y)\ln(1/y)}
 \le1-\frac1{8D}.
\end{equation}
\end{lemma}

\begin{proof}
Put $h=\ln k$ and $t=\ln(1/y)$.
Since $y<b\le L/k$ and $h\ge(21/10)\ln L$,
\[
 t\ge h-\ln L\ge\frac{11}{21}h,
 \qquad 0<\frac ht\le\frac{21}{11}.
\]
The function $g(v)=\ln(1+v)/v$ is decreasing for $v>0$, since
\[
 g'(v)=\frac{v/(1+v)-\ln(1+v)}{v^2}<0.
\]
Hence
\[
 g(h/t)\ge g(21/11)
 =\frac{11}{21}\ln\frac{32}{11}.
\]
Using $D=L/h$, we obtain
\begin{align*}
 A(t)-A(t+h)
 &=\frac9{5h}\ln\left(1+\frac ht\right)+\frac h{8L}\\
 &=\frac9{5t}g(h/t)+\frac1{8D}\\
 &\ge\frac{\mu}{t}+\frac1{8D},
 \qquad
 \mu:=\frac{33}{35}\ln\frac{32}{11}>1.
\end{align*}
Therefore,
\[
 A(t)-A(t+h)-\frac1t
 \ge\frac{\mu-1}{t}+\frac1{8D}
 \ge\frac1{8D}.
\]
Since $0<A(t)\le1$, it follows that
\begin{align*}
 \frac{\alpha(y/k)}{\alpha(y)}
 +\frac1{\alpha(y)\ln(1/y)}
 &=1-\frac{A(t)-A(t+h)-1/t}{A(t)}
 \le1-\frac1{8D A(t)}
  \le1-\frac1{8D}.
  \qedhere
\end{align*}
\end{proof}
Finally, we show some bounds on the  reference weights that allow us to turn contraction into the desired  uniform hitting-time bound.

\begin{lemma}[Size of the reference weights]\label{lem:weights}
For every $x\in\SS\cap(K/n,b)$,
\[
 \frac{1}{1792nx}\le\pi(x)\le\frac{1}{32nx}.
\]
Furthermore,
$
 \sum_{x\in\SS}\pi(x)\le L$ and $\min_{x\in\SS}\pi(x)\ge\frac1n.
$
\end{lemma}

\begin{proof}
The pointwise bounds follow from \cref{lem:coefficient}, since
$\pi(x)=\alpha(x)/(32nx)$ and $(1/56)/32=1/1792$.
Writing $x=s/n$, summing $1/(32s)$ over the states in $(K/n,b)$
and $1/n$ over the states in $(c,1/2)$ gives at most
\[
 \frac{1+L}{32}+\frac12\le L.
\]
Finally, since $b=o(1)$, states in $(K/n,b)$ have weight at least
$
 \frac{1}{1792nb}=\omega(1/n),
$
while states in $(c,1/2)$ have weight $1/n$.
Thus $\min_{x\in\SS}\pi(x)\ge1/n$ for sufficiently large $n$.
\end{proof}

\subsection{Adjusting the Weights Near Zero and the Final Weight Vector}

The continuous calculation explains the reference weights, but it does
not by itself prove contraction for the discrete chain. The remaining
difficulty comes from the spacing between  states near zero.
We first explain this difficulty and then define the final weight vector.

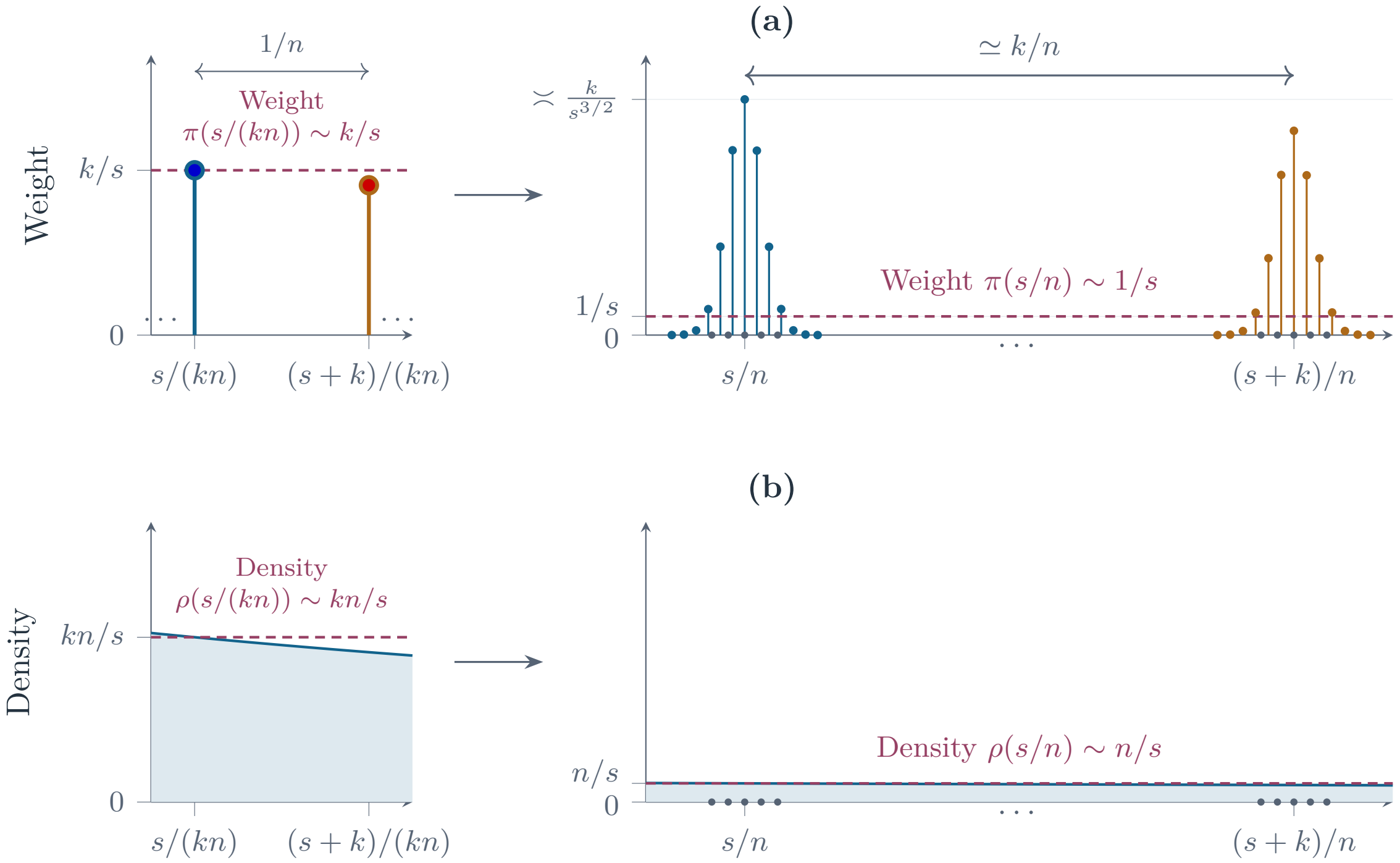
\begin{figure}[t]
%

\centering
\begingroup
\definecolor{KernelBlue}{HTML}{12638C}
\definecolor{KernelGold}{HTML}{AD6919}
\definecolor{KernelInk}{HTML}{253340}
\definecolor{KernelMuted}{HTML}{566374}
\definecolor{KernelGrid}{HTML}{E1E7EB}
\definecolor{KernelCapacity}{HTML}{963F63}

\begin{tikzpicture}[
  font=\small,
  text=KernelInk,
  kernel arrow/.style={
    -{Stealth[length=2mm]},KernelMuted,semithick
  },
  kernel panel/.style={
    anchor=center,font=\bfseries\small
  },
]

\pgfplotsset{
  kernel axes/.style={
    scale only axis,
    height=3cm,
    axis lines=left,
    axis line style={KernelMuted,thin},
    tick align=outside,
    tick style={KernelMuted},
    tick label style={font=\footnotesize,text=KernelMuted},
    label style={font=\small},
    scaled ticks=false,
    clip=false,
  },
  kernel input/.style={
    kernel axes,
    width=2.8cm,
    xmin=-0.25,
    xmax=1.25,
    xtick={0,1},
    xticklabels={$s/(kn)$,$(s+k)/(kn)$},
  },
  kernel output/.style={
    kernel axes,
    width=8cm,
    xmin=-0.18,
    xmax=1.18,
    ymin=0,
    ymax=15,
    xtick={0,1},
    xticklabels={$s/n$,$(s+k)/n$},
    ytick={0,1,12.6172292},
    yticklabels={
      \raisebox{-2ex}{$0$},
      \raisebox{2ex}{$1/s$},
      $\asymp\frac{k}{s^{3/2}}$
    },
    ymajorgrids,
    grid style={KernelGrid,very thin},
  },
}

\newcommand{\KernelLatticeMarks}{%
  \addplot[
    only marks,mark=*,mark size=0.9pt,
    KernelMuted,forget plot
  ]
    coordinates {
      (-0.0600003,0) (-0.0300001,0) (0.0000000,0)
      (0.0300002,0) (0.0600003,0)
      (0.9400047,0) (0.9700049,0) (1.0000050,0)
      (1.0300052,0) (1.0600053,0)
    };
  \node[
    anchor=north,
    inner xsep=2pt,
    inner ysep=1pt,
    text=KernelMuted
  ] at (axis cs:0.5,0) {$\cdots$};
}

\newcommand{\KernelSourceCapacity}[1]{%
  \addplot[
    KernelCapacity,thick,densely dashed,
    mark=none,forget plot
  ]
    coordinates {(-0.25,1) (1.25,1)};
  \node[
    anchor=south,
    align=center,
    font=\scriptsize,
    text=KernelCapacity,
    fill=white,
    inner sep=1pt
  ] at (axis cs:0.50,1.12) {#1};
}


\node[kernel panel] at (6.65,8.35) {(a)};

\begin{axis}[
  kernel input,
  at={(0,5cm)},
  anchor=south west,
  ymin=0,
  ymax=1.7,
  ytick={0,1},
  yticklabels={$0$,$k/s$},
  ylabel={Weight},
  name=kernelDiscreteInput
]
  \KernelSourceCapacity{Weight\\$\pi(s/(kn))\sim k/s$}

  \addplot+[
    ycomb,mark=*,mark size=2.5pt,
    very thick,KernelBlue
  ] coordinates {(0,1)};

  \addplot+[
    ycomb,mark=*,mark size=2.5pt,
    very thick,KernelGold
  ] coordinates {(1,0.9090909091)};

  \node[font=\footnotesize,text=KernelMuted]
    at (axis cs:-0.18,0.09) {$\cdots$};
  \node[font=\footnotesize,text=KernelMuted]
    at (axis cs:1.18,0.09) {$\cdots$};

  \draw[<->,KernelMuted,thin]
    (axis cs:0,1.6)--
    node[above,font=\scriptsize] {$1/n$}
    (axis cs:1,1.6);
\end{axis}

\begin{axis}[
  kernel output,
  at={(5.3cm,5cm)},
  anchor=south west,
  name=kernelDiscreteOutput
]
  \addplot+[
    ycomb,mark=*,mark size=1pt,
    semithick,color=KernelBlue,
    mark options={solid,fill=KernelBlue,draw=KernelBlue}
  ]
    coordinates {
      (-0.1328006,0.00180733634)
      (-0.1107005,0.027061244)
      (-0.0885004,0.2494708)
      (-0.0664003,1.38945388)
      (-0.0443002,4.7329004)
      (-0.0221001,9.8924592)
      (0.0000000,12.6172292)
      (0.0221001,9.8741614)
      (0.0443003,4.7256428)
      (0.0664004,1.39378758)
      (0.0885005,0.25305084)
      (0.1107006,0.028001068)
      (0.1328007,0.00192828462)
    };

  \addplot+[
    ycomb,mark=*,mark size=1pt,
    semithick,color=KernelGold,
    mark options={solid,fill=KernelGold,draw=KernelGold}
  ]
    coordinates {
      (0.8607043,0.001566136291)
      (0.8839045,0.02349340182)
      (0.9071046,0.2149208364)
      (0.9303047,1.200284527)
      (0.9536048,4.113897818)
      (0.9768049,8.571344364)
      (1.0000050,10.93649473)
      (1.0232052,8.554412727)
      (1.0464053,4.106126364)
      (1.0696054,1.210736964)
      (1.0929055,0.2176874)
      (1.1161056,0.02424502545)
      (1.1393057,0.001663849709)
    };

  \draw[<->,KernelMuted,semithick]
    (axis cs:0,13.9)--
    node[above,font=\footnotesize] {$\simeq k/n$}
    (axis cs:1,13.9);

  \addplot[
    KernelCapacity,thick,densely dashed,
    mark=none,forget plot
  ]
    coordinates {(-0.18,1) (1.18,1)};

  \node[
    anchor=south,
    font=\footnotesize,
    text=KernelCapacity,
    fill=white,
    inner sep=2pt
  ] at (axis cs:0.50,1.64) {Weight $\pi(s/n)\sim 1/s$};

  \KernelLatticeMarks
\end{axis}

\draw[kernel arrow] (3.25,6.5)--(4.20,6.5);


\node[kernel panel] at (6.65,3.35) {(b)};

\begin{axis}[
  kernel input,
  at={(0,0)},
  anchor=south west,
  ymin=0,
  ymax=1.7,
  ytick={0,1},
  yticklabels={$0$,$kn/s$},
  ylabel={Density},
  name=kernelContinuousInput
]
  \addplot[draw=none,fill=KernelBlue!14,mark=none]
    coordinates {
      (-0.250000,0)
      (-0.250000,1.025641026)
      (-0.212500,1.021711367)
      (-0.175000,1.017811705)
      (-0.137500,1.013941698)
      (-0.100000,1.01010101)
      (-0.062500,1.006289308)
      (-0.025000,1.002506266)
      (0.012500,0.9987515605)
      (0.050000,0.9950248756)
      (0.087500,0.9913258984)
      (0.125000,0.987654321)
      (0.162500,0.9840098401)
      (0.200000,0.9803921569)
      (0.237500,0.9768009768)
      (0.275000,0.9732360097)
      (0.312500,0.9696969697)
      (0.350000,0.9661835749)
      (0.387500,0.9626955475)
      (0.425000,0.9592326139)
      (0.462500,0.9557945042)
      (0.500000,0.9523809524)
      (0.537500,0.9489916963)
      (0.575000,0.9456264775)
      (0.612500,0.9422850412)
      (0.650000,0.9389671362)
      (0.687500,0.9356725146)
      (0.725000,0.9324009324)
      (0.762500,0.9291521487)
      (0.800000,0.9259259259)
      (0.837500,0.92272203)
      (0.875000,0.9195402299)
      (0.912500,0.9163802978)
      (0.950000,0.9132420091)
      (0.987500,0.9101251422)
      (1.025000,0.9070294785)
      (1.062500,0.9039548023)
      (1.100000,0.9009009009)
      (1.137500,0.8978675645)
      (1.175000,0.8948545861)
      (1.212500,0.8918617614)
      (1.250000,0.8888888889)
      (1.250000,0)
    } \closedcycle;

  \addplot[
    KernelBlue,thick,mark=none,
    domain=-0.25:1.25,samples=81
  ] {1/(1+0.1*x)};

  \KernelSourceCapacity{Density\\$\rho(s/(kn))\sim kn/s$}
\end{axis}

\begin{axis}[
  kernel output,
  at={(5.3cm,0)},
  anchor=south west,
  name=kernelContinuousOutput,
  ytick={0,1},
  yticklabels={
    \raisebox{-2ex}{$0$},
    \raisebox{2ex}{$n/s$}
  }
]
  \addplot[draw=none,fill=KernelBlue!14,mark=none]
    coordinates {
      (-0.180000,0)
      (-0.180000,1.018329939)
      (-0.146000,1.014816318)
      (-0.112000,1.011326861)
      (-0.078000,1.007861318)
      (-0.044000,1.004419446)
      (-0.010000,1.001001001)
      (0.024000,0.9976057462)
      (0.058000,0.994233446)
      (0.092000,0.9908838684)
      (0.126000,0.9875567845)
      (0.160000,0.9842519685)
      (0.194000,0.9809691976)
      (0.228000,0.9777082519)
      (0.262000,0.9744689144)
      (0.296000,0.9712509713)
      (0.330000,0.968054211)
      (0.364000,0.9648784253)
      (0.398000,0.9617234083)
      (0.432000,0.9585889571)
      (0.466000,0.955474871)
      (0.500000,0.9523809524)
      (0.534000,0.9493070059)
      (0.568000,0.9462528388)
      (0.602000,0.9432182607)
      (0.636000,0.9402030839)
      (0.670000,0.9372071228)
      (0.704000,0.9342301943)
      (0.738000,0.9312721177)
      (0.772000,0.9283327144)
      (0.806000,0.9254118083)
      (0.840000,0.9225092251)
      (0.874000,0.9196247931)
      (0.908000,0.9167583425)
      (0.942000,0.9139097057)
      (0.976000,0.9110787172)
      (1.010000,0.9082652134)
      (1.044000,0.905469033)
      (1.078000,0.9026900162)
      (1.112000,0.8999280058)
      (1.146000,0.8971828459)
      (1.180000,0.8944543828)
      (1.180000,0)
    } \closedcycle;

  \addplot[
    KernelBlue,thick,mark=none,
    domain=-0.18:1.18,samples=81
  ] {1/(1+0.1*x)};

  \addplot[
    KernelCapacity,thick,densely dashed,
    mark=none,forget plot
  ]
    coordinates {(-0.18,1) (1.18,1)};

  \node[
    anchor=south,
    font=\footnotesize,
    text=KernelCapacity,
    fill=white,
    inner sep=2pt
  ] at (axis cs:0.50,1.64) {Density $\rho(s/n)\sim n/s$};

  \KernelLatticeMarks
\end{axis}

\draw[kernel arrow] (3.25,1.5)--(4.20,1.5);

\end{tikzpicture}
\endgroup
\caption{Discrete and continuous lower-branch contribution near $y=s/n$,
assuming $f_\ell(x)=kx$ and $\pi(x)\sim1/(nx)$.
(a) If the preimage $\ell(y)=y/k$ is a state, it has weight $\sim k/s$ and produces a
binomial peak of order $k/s^{3/2}$, or $k/\sqrt{s}$ relative
to $\pi(y)$. Neighboring lattice states produce peaks spaced $k/n$ apart.
(b) The continuous density $\rho(x)=n\pi(x)\sim1/x$ transforms
into $\rho(y/k)/k\sim1/y=n/s$, so each lattice cell receives
mass $\sim1/s$, matching $\pi(y)$.}
\label{fig:lattice-kernels}
\end{figure}

For a state close to zero, the contribution of smaller states in the lower branch can diverge significantly from the one predicted by the continuous approximation.
More precisely, for a state $s/n$, the bound on the normalized contribution in \cref{sec:lower-estimate} contains
a lattice-error term of approximately
\[
 \frac{k}{2\sqrt{s}},
\]
see \cref{eq:lower-binomial-sum}.
The factor $k$ is due to the expansion of the lower branch, and $1/\sqrt s$ is the height of the peak of binomial probability.
For small $s$, this error can exceed the amount that the continuous contraction margin can absorb (see \cref{fig:lattice-kernels}).

The cutoff $x>K/n$ on the surviving states limits how large this error can be. 
Only lower states $x$ with $f_\ell(x)$ close to $s/n$ can have a large contribution to $s/n$. 
If such a surviving state $x$ exists, then
\[
 s
 \ge(1-o(1))nf_\ell(x)
 \ge(1-o(1))nf_\ell(K/n)
   =(1-o(1))kK.
\]
Consequently, 
the cutoff limits the error to
\[
 \frac{k}{2\sqrt{s}}
 \le\left(\frac12+o(1)\right)\sqrt{\frac{k}{K}}.
\]
To compensate for this error, we define the final weights by
\[
 w(x)=\frac{\pi(x)}{1+\sqrt{k/(nx)}}.
\]
For a target $y=s/n$, the lower-branch preimage of the localization
window around $y$ consists of states $x$ near $\ell(y)\approx y/k$,
satisfying $nx=(1+o(1))s/k$.
Their weights are therefore multiplied by approximately
$(1+k/\sqrt{s})^{-1}$, matching the scale of the lattice error.

The correction factor lies in $(0,1]$ at every surviving state.
It tends to one when $nx\gg k$ and is asymptotic to
$\sqrt{nx/k}$ when $nx\ll k$, so the reduction is strongest
near zero.
For surviving states below $b$, the final weights take the form
\[
 w(s/n)=\frac{\alpha(s/n)}{32(s+\sqrt{ks})}.
\]


We collect the weight definitions below. 

\begin{definition}[Weights]
    \label{def:weights}
    We define the \textit{weight coefficients} as
    \[
        \alpha(x) = A(\ln(1/x)),
        \qquad
        A(t) = 1 - \frac{9\ln t}{5\ln k} - \frac{t}{8L},
        \quad
        1\leq t \leq L + \ln k +2
        ,
    \]
    the \textit{reference weights} as
    \[
        \pi(x)=
        \begin{cases}
        \alpha(x)/(32nx),&x\in \SS\cap(K/n,b),\\
        1/n,&x\in \SS\cap(c,1/2),
        \end{cases}
    \]
    and the \textit{final weights} as
    \begin{equation}\label{eq:smooth-weight}
     w(x):=\frac{\pi(x)}{1+\sqrt{k/(nx)}},\qquad x\in\SS.
    \end{equation}
\end{definition}


In \cref{subsec:contraction-verify}, we verify that these weights give contraction
for every surviving state.

\subsection{Weighted Transition Estimates}
\label{sec:transition-estimates-statement}


The continuous calculation in \cref{eq:ideal-margin} suggests that
the reference weights should contract. To establish this for the
discrete chain, we must account for both the spacing between states
and the binomial fluctuations in each update.

For each surviving state $y\in\SS$, the quantity
$
 (\pi Q)(y)=\sum_{x\in\SS}\pi(x)Q(x,y)
$
is the total weight assigned to $y$ after one transition. We compare it with the reference weight $\pi(y)$.
We separate the normalized contribution of the lower branch from those of the
middle and upper branches:
\[
 \begin{split}
 \LL(y)
 &=
 \frac1{\pi(y)}
 \sum_{x\in\SS\cap(0,a)}\pi(x)Q(x,y),\\
 \RR(y)
 &=
 \frac1{\pi(y)}
 \sum_{x\in\SS\cap([a,b)\cup(c,1/2))}
       \pi(x)Q(x,y).
 \end{split}
\]
Thus
\[
 \frac{(\pi Q)(y)}{\pi(y)}=\LL(y)+\RR(y).
\]

For each target $y=s/n\in\SS\cap(K/n,b)$, define
\begin{equation}\label{eq:flow-window}
 \delta_s=\sqrt{\frac{L\ln L}{s}},\qquad
 W_y=[(1-\delta_s)y,(1+\delta_s)y].
\end{equation}
Since $s>K\ge L^{21/20}$,
\[
 \delta_s\le\sqrt{\frac{\ln L}{L^{1/20}}}=o(1),
 \qquad\delta_s^2s=L\ln L.
\]
Thus the window shrinks uniformly, while the contribution from
states whose images lie outside it is $n^{-\omega(1)}$ after
normalization; see \cref{lem:local}. 
The following key technical lemma gives transition estimates for the reference weights
$\pi$. For surviving states below $b$, it compares the discrete weighted
contributions with the two expressions from the continuous calculation
in \cref{eq:ideal-margin}; it also bounds the contribution to upper states.
These estimates will then be used to establish contraction for the final
weights $w$.

\begin{lemma}[Weighted transition estimates]\label{lem:flow}
For every $y=s/n\in\SS\cap(K/n,b)$, put $t=\ln(1/y)$ and define
$\delta_s$ by \cref{eq:flow-window}. Then
\begin{align}
 \LL(y)
 &\le\frac{\alpha(y/k)}{\alpha(y)}+O(\delta_s+b)
 +\left(\frac12+o(1)\right)
   \min\left\{\frac{k}{\sqrt s},\sqrt{\frac{k}{K}}\right\},
 \label{eq:flowL}\\
 \RR(y)
 &\le\frac1{\alpha(y)t}
 +O\left(\frac{\delta_s}{t^2}+k^{-1/2}+\frac{k\sqrt s}{n}\right).
 \label{eq:flowR}
\end{align}
For every $y\in\SS\cap(c,1/2)$,
\begin{equation}\label{eq:upper-flow}
 \frac{(\pi Q)(y)}{\pi(y)}
 \le\frac78+O\left(k^{-1/2}+\frac{k}{\sqrt n}\right).
\end{equation}
All error estimates are uniform over the indicated targets.
\end{lemma}
The first terms in \cref{eq:flowL,eq:flowR} are those from the continuous
margin \cref{eq:ideal-margin}. For $s\ge kK/4$, all remaining terms
except the lower-branch lattice error are $o(1/D)$; the smooth weight
correction absorbs that error. For smaller targets, we use
$\delta_s=o(1)$, $t=(1-o(1))L$, and the negligible lower-branch
contribution.
In particular, retaining $\delta_s/t^2$ in the middle-branch error is
essential: $\delta_s$ itself need not be $o(1/L)$ near the cutoff.
The proof of \cref{lem:flow} is deferred to \cref{sec:transition-estimates}. 
Next we show how its estimates yield the contraction and hitting-time bounds.

\subsection{Contraction and the Hitting-Time Bound}\label{subsec:contraction-verify}

We apply \cref{lem:flow} to the final weight vector $w$ to prove contraction.

\begin{lemma}[Contraction in one step]\label{prop:contraction}
For every state $y\in \SS$,
\begin{equation}\label{eq:contraction}
 (wQ)(y)\le\left(1-\frac1{9D}\right)w(y)
 .
\end{equation}
Moreover,
$
 \sum_{x\in\SS}w(x)\le L
$
and 
$\min_{x\in\SS}w(x)\ge\frac1{2n}$.

\end{lemma}

\begin{proof}
Fix $y=s/n\in\SS$. We distinguish three cases.

\proofsection{Small targets: $K<s<kK/4$.}
Every surviving lower-branch state $x$ satisfies
\[
 f_\ell(x)\ge\frac{kx}{2}>\frac{kK}{2n}>2y.
\]
Hence \cref{lem:local} gives $\LL(y)=n^{-\omega(1)}$.
Also $t=\ln(n/s)=(1-o(1))L$, because $kK=n^{o(1)}$.
Using $\alpha(y)\ge1/56$ in \cref{eq:flowR}, we obtain
\begin{equation}\label{eq:small-other}
 \RR(y)\le\frac{56+o(1)}{L}.
\end{equation}
Indeed, $\delta_s/t^2=o(1/L)$, $k^{-1/2}=o(1/L)$, and
$k\sqrt{s}/n\le k\sqrt{kK}/(2n)=o(1/L)$.
Since $w\le\pi$, it follows that
\[
 \frac{(wQ)(y)}{w(y)}
 \le\left(1+\sqrt{\frac{k}{s}}\right)(\LL(y)+\RR(y))
 \le O\!\left(\frac{1+\sqrt{k/K}}L\right)+n^{-\omega(1)}
 =o(1),
\]
where $\sqrt{k/K}/L=L^{-19/40}\to0$.

\proofsection{Larger targets below $b$: $kK/4\le s<nb$.}
Put
\[
 e_s=\frac{k}{\sqrt{s}},\qquad
 r_y=\frac{\alpha(y/k)}{\alpha(y)},\qquad
 v_y=\frac1{\alpha(y)\ln(1/y)}.
\]
We first record the bounds
\[
 e_s\le2\sqrt{\frac{k}{K}},\qquad
 \delta_s\le2\sqrt{\frac{L\ln L}{kK}},\qquad
 \frac{k\sqrt{s}}n\le\sqrt{\frac{kL}{n}}.
\]
All error terms other than the lattice error are $o(1/D)$. Indeed,
$k\ge L^{21/10}$ and $K=k/L^{21/20}$ give
\begin{align*}
 D\delta_s
 &\le\frac{2L^{81/40}\sqrt{\ln L}}{k\ln k}
 \le\frac{2L^{-3/40}\sqrt{\ln L}}{\ln k}=o(1),\\
 Db&\le\frac{L^2}{k\ln k}
 \le\frac{L^{-1/10}}{\ln k}=o(1),\\
 Dk^{-1/2}&=\frac{L}{\sqrt{k}\ln k}
 \le\frac{L^{-1/20}}{\ln k}=o(1),\\
 D\sqrt{\frac{kL}{n}}&=n^{-1/2+o(1)}.
\end{align*}
Thus \cref{lem:flow} gives
\begin{equation}\label{eq:large-reference-flow}
 \LL(y)\le r_y+\left(\frac12+o(1)\right)e_s+o(1/D),
 \qquad \RR(y)\le v_y+o(1/D).
\end{equation}
Moreover, $r_y=1-o(1)$ uniformly. To see this, write
$t=\ln(1/y)\ge(11/21)\ln k$ and use \cref{lem:coefficient}:
\begin{equation}\label{eq:coefficient-ratio-near-one}
 0\le1-r_y
 =\frac{\frac9{5\ln k}\ln(1+\ln k/t)+\frac1{8D}}{A(t)}
 =O\!\left(\frac1{\ln k}+\frac1D\right)=o(1).
\end{equation}

For a lower state $x$, with $p=f_\ell(x)\in W_y$,
\cref{lem:inverse} gives
\[
 nx=n\ell(p)\le\frac{np}{k(1-p)}
 \le\frac{(1+\delta_s)s}{k(1-(1+\delta_s)y)}
 =(1+o(1))\frac{s}{k}.
\]
Consequently,
\begin{equation}\label{eq:smooth-predecessor}
 \frac{w(x)}{\pi(x)}
 =\frac1{1+\sqrt{k/(nx)}}
 \le\frac1{1+(1-o(1))e_s}.
\end{equation}
Since $w \le \pi$, the terms outside $W_y$ and from reflection are negligible by \cref{lem:local}, and non-negativity allows bounding the localized lower-branch sum by $\mathcal{L}(y)/(1 + (1 - o(1))e_s)$. Combining \cref{eq:large-reference-flow,eq:smooth-predecessor} yields
\begin{equation}\label{eq:corrected-incoming}
 \frac{(wQ)(y)}{w(y)}
 \le\left(1+\frac{e_s}{\sqrt{k}}\right)
 \left[
 \frac{r_y+(1/2+o(1))e_s}{1+(1-o(1))e_s}
 +v_y+o(1/D)
 \right].
\end{equation}
Since $r_y=1-o(1)$, the fraction in brackets is at most
\[
 r_y-\left(\frac12-o(1)\right)\frac{e_s}{1+e_s}.
\]
The target's own correction is smaller than this additional margin:
\[
 \frac{e_s/\sqrt{k}}{e_s/(1+e_s)}
 =\frac{1+e_s}{\sqrt{k}}
 \le\frac1{\sqrt{k}}+\frac2{\sqrt K}=o(1).
\]
Since $r_y+v_y\le1$, the preceding estimate shows that the extra
contribution from factor $1+\frac{e_s}{\sqrt{k}}$ is absorbed by the negative term.
Also, $e_s/\sqrt{k}=o(1)$, so the remainder remains $o(1/D)$.
Using \cref{lem:margin} in \cref{eq:corrected-incoming}, we conclude that
\begin{align*}
 \frac{(wQ)(y)}{w(y)}
 &\le r_y+v_y-\left(\frac12-o(1)\right)\frac{e_s}{1+e_s}
       +o(1/D)\\
 &\le1-\frac1{8D}+o(1/D)
 \le1-\frac1{9D}.
\end{align*}

\proofsection{Balanced targets: $y>c$.}
Here $s>n/4$, since $y > c \geq 1/4$ by \cref{rem:b_less_than_c}, so $\pi(y)/w(y)=1+O(\sqrt{k/n})=1+o(1)$.
Since $w\le\pi$, \cref{eq:upper-flow} gives
\[
 \frac{(wQ)(y)}{w(y)}
 \le\left(1+\sqrt{\frac{k}{s}}\right)
       \frac{(\pi Q)(y)}{\pi(y)}
 \le\frac78+o(1).
\]
Together with $D=\omega(1)$, the three cases prove \cref{eq:contraction}.

Finally, $\sum_xw(x)\le\sum_x\pi(x)\le L$.
For a state $x=s/n<b$, \cref{lem:weights} gives
\[
 w(x)\ge\frac1{1792(s+\sqrt{ks})}
 \ge\frac1{1792(nb+\sqrt{knb})}=\omega(1/n),
\]
because $b=o(1)$ and $knb\le nL$.
For $x>c$, we instead have $w(x)=(1-o(1))/n\ge1/(2n)$.
This proves the size bounds.
\end{proof}

We are now ready to prove the main result of this section. 


\begin{proof}[Proof of \cref{thm:hitting}]
Fix $x\in\SS$, and put $\gamma=1/(9D)$.
Since the entries of $Q$ are non-negative, \cref{prop:contraction} gives, for every $y\in \SS$,
\[
 (wQ^t)(y)\le(1-\gamma)^t w(y)
 .
\]
It follows that 
\[
    w(x)Q^t(x,y) 
    \le
    \sum_{z\in\SS}w(z)Q^t(z,y)
    =
    (wQ^t)(y)\le(1-\gamma)^t w(y)
    .
\]
Then, from \cref{eq:survival},
\begin{equation}\label{eq:tail}
 \Pr_x(\tau'_{\HH}>t)
 =\sum_{y\in\SS}Q^t(x,y)
 \le
 (1-\gamma)^t\frac{\sum_{y\in\SS}w(y)}{w(x)}
 \le 2nL\,e^{-\frac{t}{9D}},
\end{equation}
where the last inequality uses the size bounds from \cref{prop:contraction}.
To transfer the estimate in \cref{eq:tail} to the original chain, we use
\cref{lem:comparison} to couple the two chains until they hit
$\HH$. Their probability of separating during the first $t$ steps
before hitting $\HH$ is at most $tn(3/4)^k = tn^{-\omega(1)}$.
Therefore the original chain's probability of avoiding $\HH$
for $t$ steps is at most
\[
 2nL\,e^{-\frac{t}{9D}}+tn^{-\omega(1)}.
\]
At $t=\lceil37DL\rceil$, this is at most
\[
 2Ln^{-2}+tn^{-\omega(1)}\le n^{-1}
\]
for sufficiently large $n$.
\end{proof}

\section{Proof of the Weighted Transition Estimates}
\label{sec:transition-estimates}

In this section, we prove \cref{lem:flow}, which was used in \cref{sec:setup}
to establish contraction and the hitting-time bound.
We first collect some analytic and probabilistic tools, and then estimate
the contribution of each branch.


\subsection{Analytic and Probabilistic Tools}
\label{sec:calculus}

We establish bounds on $\ell,f_\ell$ and on the derivatives of the inverse maps. 

\begin{lemma}[Branch estimates]\label{lem:inverse}
For $0<p\le1/2$,
\[
 \frac pk\le\ell(p)\le\frac{p}{k(1-p)},\qquad
 \frac{\ell'(p)}{\ell(p)}\le\frac1{p(1-p)},\qquad
 \frac{|m'(p)|}{m(p)}\le\frac1{p\ln(1/p)}.
\]
There is an absolute constant $C_u$ such that
\begin{equation}\label{eq:g-bound}
 u'(p)\le\frac{C_u}{p\sqrt k},
 \qquad 0< p\le1/2.
\end{equation}
On the lower branch,
\begin{equation}\label{eq:growth}
 \frac{kx}{2}
 \le kx\left(1-\frac{kx}{2}\right)
 \le f_\ell(x)\le kx,
 \qquad 0\le x\le a.
\end{equation}
\end{lemma}

\begin{proof}
Direct differentiation gives
\[
 \ell'(p)=\frac1k(1-p)^{1/k-1},
 \qquad
 |m'(p)|=\frac1k p^{1/k-1}.
\]
Since $\ell'(p)\ge1/k$ and $\ell(0)=0$, we have $\ell(p) = \int_0^{p}\ell'(t)dt \ge p/k$.
For the upper bound, put $\phi=-\ln(1-p) = \ln\left(1+\frac{p}{1-p}\right)\leq \frac{p}{1-p}$. Then
\[
 \ell(p)=1-e^{-\phi/k}
 \le\frac{\phi}k
 \le\frac{p}{k(1-p)}.
\]
Combining $\ell(p)\ge p/k$ with
$\ell'(p)\le1/(k(1-p))$ proves the bound on $\ell'/\ell$.
For $m$, put $\phi=\ln(1/p)/k$, so $e^\phi=p^{-1/k}$. Then
\[
 \frac{|m'(p)|}{m(p)}
 =\frac1{kp(e^\phi-1)}
 \le\frac1{kp\phi}
 =\frac1{p\ln(1/p)}.
\]

To prove \cref{eq:g-bound}, write $k=2r+1$.
Differentiating the binomial tail in \cref{eq:qx} and
cancelling adjacent terms gives
\[
 q'(x)=k\binom{2r}{r}(x(1-x))^r,
 \qquad
 q'(1/2)=\Theta(\sqrt k),
\]
where the second estimate follows from Stirling's formula.
Since $q(0)=0$, we have
\[
 q(x) = \int_{0}^x q'(t) d t.
\]
Dividing by $q'(x)$, the common factor $k \binom{2r}{r}$ cancels,
\[
  \frac{q(x)}{q'(x)}
 =\int_{0}^x \left( \frac{t(1-t)}{x(1-x)} \right)^r dt =x\int_0^1
   \left(\frac{v(1-xv)}{1-x}\right)^r\,dv,
\]
where in the last step we substituted $t=xv$.
For each fixed $v\in[0,1]$, the function integrated is non-decreasing in $x$.
The factor $x$ in front of the integral is also increasing, so the ratio $\frac{q(x)}{q'(x)}$ is maximized at $x=1/2$:
\[
 \frac{q(x)}{q'(x)}
 \le\frac{q(1/2)}{q'(1/2)}
 =\frac1{2q'(1/2)}
 =O(k^{-1/2}).
\]
The estimate for $u'$ follows by differentiating
$q(u(p)) = p$, giving $q'(u(p))u'(p) = 1$, thus
\[
    u'(p) = \frac{1}{q'(u(p))}
    =
    \frac{O(k^{-1/2})}{p}
    .
\]

Finally,
\[
 f_\ell'(x)=k(1-x)^{k-1},
 \qquad
 f_\ell''(x)\ge-k^2.
\]
Taylor's inequality therefore gives
$f_\ell(x)\ge kx-k^2x^2/2$.
Since $kx\le ka\le\ln2<1$, this is at least $kx/2$.
The upper bound $f_\ell(x)\le kx$ follows from $(1-x)^k\geq 1-kx$.
\end{proof}


The next lemma bounds a lattice sum by its continuous counterpart
plus the contribution of one peak value.

\begin{lemma}[An integral bound for a lattice sum]
\label{lem:lattice}
Let $J$ be a bounded real interval, and let $v,r$ be nonnegative bounded
functions on $J$.
Suppose $v$ is non-increasing 
and $r$ is unimodal. Then
\[
 \sum_{x\in J\cap n^{-1}\mathbb Z}v(x)r(x)
 \le n\int_Jv(x)r(x)\,dx
      +(\sup_Jv)(\sup_Jr).
\]
\end{lemma}

\begin{proof}
Let $x_1<\cdots<x_l$ be the lattice points in $J$, and write $v_i=v(x_i)$,
$r_i=r(x_i)$.
The claim is immediate if $l\le1$, so suppose $l\ge2$.
Choose an index $j$ such that $r_j = \max_{i \in [l]}r_i$.
By unimodality,
\[
 r_1\le\cdots\le r_j
 \quad\text{and}\quad
 r_j\ge\cdots\ge r_l.
\]
For $x\in[x_i,x_{i+1}]$, unimodality gives
$r(x)\ge\min\{r_i,r_{i+1}\}$, while monotonicity gives
$v(x)\ge v_{i+1}$.
Since consecutive lattice points are $1/n$ apart,
\[
 n\int_{x_i}^{x_{i+1}}v(x)r(x)\,dx
 \ge v_{i+1}\min\{r_i,r_{i+1}\}.
\]
Summing these inequalities on both sides of $j$ yields
\[
 n\int_Jvr
 \ge
 \sum_{i=1}^{j-1}v_{i+1}r_i
 +\sum_{i=j+1}^{l}v_i r_i.
\]
Subtracting from the lattice sum,
\[
 \begin{split}
 \sum_{i=1}^{l}v_i r_i-n\int_Jvr
 &\le v_j r_j
      +\sum_{i=1}^{j-1}(v_i-v_{i+1})r_i\\
 &\le (\sup_J r)\left(v_j+\sum_{i=1}^{j-1}(v_i-v_{i+1})\right)
 =(\sup_J r)\cdot  v_1
 \le(\sup_Jr)(\sup_Jv).
 \end{split}
\]
Here the second inequality uses $v_i-v_{i+1}\ge0$.
This proves the claim.
\end{proof}

We apply this lemma to binomial probabilities.
The following identities bound the resulting integrals and peaks.
Recall $ P_s(p)=\binom ns p^s(1-p)^{n-s}$.


\begin{lemma}[Binomial integrals and peaks]\label{lem:binomial}
For $1\le s\le n$,
\begin{equation}\label{eq:integral}
 \int_0^1\frac{P_s(p)}p\,dp=\frac1s.
\end{equation}
For $1\le s<n$,
\begin{equation}\label{eq:peak}
 \sup_{0\le p\le1}P_s(p)
 \le
 \frac{e^{1/12}}{\sqrt{2\pi s(1-s/n)}}
 .
\end{equation}
Consequently, 
for sufficiently large $n$, for $K<s<nb$, the peak is at most $\frac1{2\sqrt s}$.
For $n/4<s<n/2$, the peak is $O(n^{-1/2})$.
\end{lemma}

\begin{proof}
For the integral identity, from the relation between Beta and Gamma functions,
\[\int_{0}^1 \frac{P_s(p)}{p}dp 
= \binom{n}{s}B(s,n-s+1)
= \binom{n}{s} \frac{\Gamma(s)\Gamma(n-s+1)}{\Gamma(n+1)}
= 
\frac{n!}{s!(n-s)!}\frac{(s-1)!(n-s)!}{n!} = \frac{1}{s}
.
\]
%
%
For the peak estimate, suppose $1\le s<n$.
For $0<p<1$, the logarithmic derivative is
\[
 \frac{d}{dp}\ln P_s(p)
 =\frac{s}{p}-\frac{n-s}{1-p}
 =\frac{s-np}{p(1-p)}.
\]
Thus $P_s$ increases up to $p=s/n$ and decreases thereafter.
Its maximum is consequently
\[
 P_s(s/n)
 =\frac{n!}{s!(n-s)!}
   \left(\frac{s}{n}\right)^s
   \left(\frac{n-s}{n}\right)^{n-s}.
\]
Apply the factorial bounds
\[
 m!=\sqrt{2\pi m}\left(\frac me\right)^m e^{\delta_m},
 \qquad 0<\delta_m<\frac1{12m}.
\]
Substituting above leaves
\[
 P_s(s/n)
 =
 \frac{\exp(\delta_n-\delta_s-\delta_{n-s})}
      {\sqrt{2\pi s(1-s/n)}}
 \le     
 \frac{\exp(1/12)}
      {\sqrt{2\pi s(1-s/n)}}
 ,
\]
which proves \cref{eq:peak}.
\end{proof}





For non-balanced states $y$, concentration allows us to restrict the sum to states $x$ whose images $f(x)$ lie inside a window $W_y$ centered at $y$.
It also makes the effect of folding negligible.
For balanced states, we handle folding by adding a factor of $2$.

\begin{lemma}[Localization and folding]\label{lem:local}
Let $y=s/n\in\SS\cap(K/n,b)$, and let
\[
 \delta_s=\sqrt{\frac{L\ln L}{s}},\qquad
 W_y=[(1-\delta_s)y,(1+\delta_s)y].
\]
Then 
\[
 \frac1{\pi(y)}
 \sum_{\substack{x\in\SS\\f(x)\notin W_y}}
       \pi(x)P_s(f(x))=n^{-\omega(1)},\qquad
 \frac1{\pi(y)}\sum_{x\in\SS}\pi(x)P_{n-s}(f(x))=n^{-\omega(1)}.
\]
For every $x,y\in\SS$, with $y=s/n$,
\begin{equation}\label{eq:folding}
 P_s(f(x))\le Q(x,y)\le2P_s(f(x)).
\end{equation}
\end{lemma}
\begin{proof}
For $p\notin W_y$, monotonicity of binomial tail probabilities and
the upper- and lower-tail Chernoff bounds
(\cref{lem:multiplicative-chernoff}), applied at the respective
endpoints of $W_y$, give
\[
 P_s(p)\le\exp(-\delta_s^2s/4),
\]
since $\delta_s=o(1)$ uniformly.
By \cref{lem:weights}, $\sum_{x \in \SS} \pi(x)\le L$ and $1/\pi(y)\le n$.
Consequently, the normalized, non-reflected contribution outside $W_y$ satisfies
\[
 \frac1{\pi(y)}
 \sum_{\substack{x\in\SS\\f(x)\notin W_y}}
       \pi(x)P_s(f(x)) \le nL\exp(-\delta_s^2s/4)
 =nL\exp(-L\ln L/4)=n^{-\omega(1)}.
\]
For reflection, $f(x)\le1/2$ and $s<nb<n/4$ imply
\[
 P_{n-s}(f(x))\le\Pr(\Bin(n,1/2)\ge3n/4)\le e^{-n/24},
\]
and multiplication by $nL$ proves the second estimate.

Finally, for $0<p\le1/2$ and $s<n/2$,
\[
 \frac{P_{n-s}(p)}{P_s(p)}
 =\left(\frac p{1-p}\right)^{n-2s}\le1.
\]
The case $p=0$ is immediate, proving \cref{eq:folding}.
\end{proof}

\subsection{General Bounds on the Contributions}

We first derive estimates for the contributions from
each branch, valid for every surviving target state $y=s/n \in \SS$.
Here the direct contribution corresponds to a count
of $s$, whereas the reflected contribution corresponds to a
count of $n-s$, which folding maps to the same minority
fraction $s/n$.
We then apply these estimates separately to non-balanced target states
and to balanced ones, accounting for reflection in each case.


Recall that
\begin{align}
 \LL(y)
 &=
 \frac1{\pi(y)}
 \sum_{x\in\SS\cap(0,a)}\pi(x)Q(x,y)
 =
  \frac1{\pi(y)}
 \sum_{x\in\SS\cap(0,a)}\pi(x)\left( P_{s}(f(x)) + P_{n-s}(f(x))\right). \label{eq:recall_ell}
\end{align}
Fix a surviving target $y=s/n \in \SS$.
For any interval $J\subseteq(0,1/2]$, define the following quantities,
suppressing their dependence on $y$ for ease of notation:
\begin{align*}
 H_\ell(J) &=
 y\sum_{\substack{x\in\SS\cap(0,a)\\ f_\ell(x)\in J}}
 \frac{P_s(f_\ell(x))}{x}, \\
 H_m(J) &=
 y\sum_{\substack{x\in\SS\cap[a,b)\\ f_m(x)\in J}}
 \frac{P_s(f_m(x))}{x}.
\end{align*}
If $\pi(x)/\pi(y)=\Theta(y/x)$ uniformly over the relevant
states, then $H_\ell((0,1/2])$ is comparable to the direct
lower-branch contribution in \cref{eq:recall_ell}.
Similarly, $H_m((0,1/2])$ is comparable to the direct
middle-branch contribution (see~\cref{subsec:middle_contribution}). The reflected contributions
are treated separately. Define also
\[
 H_u =
 y\sum_{x\in\SS\cap(c,1/2)}P_s(f_u(x)).
\]
Put
\[
P_{n-1,s-1}(p)=\Pr(\Bin(n-1,p)=s-1).
\]

\begin{lemma}\label{lem:general_estimates}
For any $y=s/n \in \SS$ with $1\le s<n/2$ and interval
$J\subseteq(0,1/2]$,
\begin{align*}
 H_\ell(J)
 &\le
 s\int_J\frac{P_s(p)}{p(1-p)}\,dp
 +k\sup_{p\in J}P_{n-1,s-1}(p),\\
 H_m(J)
 &\le
 s\int_J\frac{P_s(p)}{p\ln(1/p)}\,dp
 +\frac ya\sup_{p\in J}P_s(p),\\
 H_u
 &\le
 \frac{C_u}{\sqrt{k}}
 +O\left(\frac{\sqrt{s}}n\right).
\end{align*}
Moreover, uniformly over $J$,
\[
 k\sup_{p\in J}P_{n-1,s-1}(p)
 =O\left(\frac{k}{\sqrt{s}}\right),
 \qquad
 \frac ya\sup_{p\in J}P_s(p)
 =O\left(\frac{k\sqrt{s}}n\right).
\]
\end{lemma}
\begin{proof}
The binomial identity
\begin{equation}\label{eq:factor}
 y\,\frac{P_s(f_\ell(x))}{x}
 =
 \underbrace{\frac{f_\ell(x)}x}_{v(x)}
 \underbrace{P_{n-1,s-1}(f_\ell(x))}_{r(x)}
\end{equation}
puts the summand in the form required by \cref{lem:lattice}.
Indeed,
\[
 v(x)=\frac{1-(1-x)^k}{x}
     =\sum_{j=0}^{k-1}(1-x)^j
\]
is non-increasing and bounded above by $k$.
Moreover, $r$ is unimodal by \cref{lem:unimodal},
since $f_\ell$ is increasing.

Nonnegativity allows us to enlarge the sum to the full
lattice in $\ell(J)\cap(0,a)$.
Thus \cref{lem:lattice} gives
\begin{equation}\label{eq:lower-integral-bound}
\begin{aligned}
 H_\ell(J)
 &\le
 n\int_{\ell(J)\cap(0,a)}v(x)r(x)\,dx
 +\sup_{x \in \ell(J) \cap (0,a)} v(x) \sup_{x\in \ell(J) \cap (0,a)} r(x)
 \\
  &\stackrel{(a)}{=}
 ny\int_{\ell(J) \cap (0,a)}
 \frac{P_s(f_{\ell}(x))}{x}
 dx
 +\sup_{x \in \ell(J) \cap (0,a)} v(x)  \sup_{x\in \ell(J) \cap (0,a)} r(x) \\
 &\stackrel{(b)}{\le}
 s\int_{J \cap f_{\ell}((0,a))} \frac{\ell'(p)}{\ell(p)}P_s(p)\,dp
 +k\sup_{p\in J}P_{n-1,s-1}(p) 
 \\
 &\stackrel{(c)}{\le}
 s\int_J\frac{1}{p(1-p)}P_s(p)\,dp
 + k\sup_{p\in J}P_{n-1,s-1}(p).
\end{aligned}
\end{equation}

where in $(a)$ we used \cref{eq:factor}; in $(b)$ we used $ny=s$, the substitution
$p=f_\ell(x)$, that $x=\ell(p)$ implies $dx = \ell'(p) dp$, and that $v(x)$ is bounded above by $k$;
and in $(c)$ we used that \cref{lem:inverse}
gives
$
 \frac{\ell'(p)}{\ell(p)}
 \le\frac1{p(1-p)}
 $.
If $s=1$, then $P_{n-1,0}(p)=(1-p)^{n-1}\le1$.
If $s\ge2$, applying \eqref{eq:peak} with parameters
$(n-1,s-1)$ gives
\[
 \sup_{0\le p\le1}P_{n-1,s-1}(p)
 \le
 \frac{e^{1/12}}
 {\sqrt{2\pi(s-1)(1-(s-1)/(n-1))}}
 =O(s^{-1/2}),
\]
since $s-1\ge s/2$ and $(s-1)/(n-1)<1/2$.
Therefore, uniformly over $J$,
\[
 k\sup_{p\in J}P_{n-1,s-1}(p)
 =O(k/\sqrt{s}).
\]
 
We retain the explicit peak term in
\cref{eq:lower-integral-bound} to obtain the coefficient
$1/2$ in \cref{eq:lower-binomial-sum} below.
This completes the proof of the first statement. 

For the second statement, 
we apply \cref{lem:lattice} with
\[
 v(x)=\frac1x,
 \qquad r(x)=P_s(f_m(x)).
\]
Here $v$ is non-increasing and bounded by $1/a=O(k)$.
Since $f_m$ is decreasing, $r$ is unimodal by
\cref{lem:unimodal}.
Enlarging the nonnegative sum to the full lattice in
$m(J)\cap[a,b)$ gives
\begin{equation}\label{eq:middle-integral-bound}
\begin{aligned}
 H_m(J)
 &\le
 s\int_{m(J)\cap[a,b)}
 \frac{P_s(f_m(x))}{x}\,dx
 +\frac{y}{a}\sup_{p \in J}P_s(p)
 \\
 &\stackrel{(a)}{\le}
 s\int_J\frac{|m'(p)|}{m(p)}P_s(p)\,dp
 +\frac{y}{a}\sup_{p\in J}P_s(p)
 \\
 &\stackrel{(b)}{\le}
 s\int_J\frac{1}{p\ln(1/p)}P_s(p)\,dp
 +\frac ya\sup_{p\in J}P_s(p),
\end{aligned}
\end{equation}
where in $(a)$ we substitute $p=f_m(x)$, $x=m(p)$, so that $dx=|m'(p)|\,dp$ after reversing orientation; and in $(b)$ we used that \cref{lem:inverse} gives
$
 \frac{|m'(p)|}{m(p)}
 \le\frac1{p\ln(1/p)}.
 $
 Furthermore, the second term can be bounded by \cref{eq:peak} and using $a^{-1}=O(k)$,  $y=s/n$ as follows,
 \[
 \frac ya\sup_{p\in J}P_s(p) = O\left( \frac{k \sqrt{s}}{n} \right).
 \]

To prove the third statement, recall that
\[
 H_u=
 y\sum_{x\in\SS\cap(c,1/2)}P_s(f_u(x)).
\]
Since $f_u$ is increasing, $P_s(f_u(x))$ is unimodal
by \cref{lem:unimodal}.
Applying \cref{lem:lattice} with $v(x)=1$ and
$r(x)=P_s(f_u(x))$ gives
\begin{align*}
 H_u
 &\le
 s\int_c^{1/2}P_s(f_u(x))\,dx
 + \frac{s}{n} \sup_{x \in (c,1/2)} P_s(f_u(x))
 \\
 &\stackrel{(a)}{\leq}
 s\int_{1/n}^{1/2}u'(p)P_s(p)\,dp
 +O\left(\frac{\sqrt{s}}n\right)
 \\
 &\stackrel{(b)}{\leq}
 \frac{C_us}{\sqrt{k}}
 \int_0^1\frac{P_s(p)}p\,dp
 +O\left(\frac{\sqrt{s}}n\right)
 \\
 &\stackrel{(c)}{=}
 \frac{C_u}{\sqrt{k}}
 +O\left(\frac{\sqrt{s}}n\right),
\end{align*}
where in $(a)$ we substituted $p=f_u(x)$ and applied the upper bound from
\cref{eq:peak}; in $(b)$ we applied
$u'(p)\le C_u/(\sqrt{k}\,p)$ from \cref{lem:inverse} and enlarged the integration interval by non-negativity; and in $(c)$ we used \cref{eq:integral}.
\end{proof}

\subsection{Lower-Branch Contribution to Non-Balanced States}
\label{sec:lower-estimate}

We wish to upper bound
\[
 \LL(y) =  \frac1{\pi(y)}
 \sum_{x\in\SS\cap(0,a)}\pi(x)Q(x,y).
\]
Fix $y=s/n\in\SS\cap(K/n,b)$ and, recall that we defined in \cref{eq:flow-window},
$
 W=W_y=[(1-\delta_s)y,(1+\delta_s)y]
$, with $\delta_s=\sqrt{L\ln L/s}$.
By \cref{lem:local}, the contributions from states with
$f_\ell(x)\notin W$ and from reflection are together
at most $n^{-\omega(1)}$. Hence, using $\pi(x)=\alpha(x)/(32nx)$ and $\pi(y)=\alpha(y)/(32ny)$, 
\begin{align}
 \LL(y)
 &\le
 \frac1{\pi(y)}
 \sum_{\substack{x\in\SS\cap(0,a)\\ f_\ell(x)\in W}}
 \pi(x)P_s(f_\ell(x))
 +n^{-\omega(1)} =
 \frac{y}{\alpha(y)} \sum_{\substack{x\in\SS\cap(0,a)\\ f_\ell(x)\in W}}
 \alpha(x)
 \frac{P_s(f_\ell(x))}{x}
 +n^{-\omega(1)}. \label{eq:before_a_bound}
\end{align}

For $p\in W$, we have $p/k\le\ell(p)\le p$ by \cref{lem:inverse} and $1/(2n)\le p<2b\le1/4$
(using $\delta_s=o(1)$ and \cref{rem:b_less_than_c}), so
$\ln(1/\ell(p))\in[1,L+\ln k+2]$. 
Define 
\[
 a_W=
 \sup_{p\in W}\alpha(\ell(p))
 =
 \sup_{p\in W}A\left(\ln\frac1{\ell(p)}\right).
\]
Bounding $\alpha(x)$ by $a_W$ in \cref{eq:before_a_bound}
and using the definition of $H_\ell(W)$ gives
\begin{equation}\label{eq:split_bound}
 \LL(y)
 \le \frac{a_W}{\alpha(y)}H_\ell(W)
      +n^{-\omega(1)}.
\end{equation}
We first bound $H_\ell(W)$.
Applying \cref{lem:general_estimates} with $J=W$, we obtain
\[
 H_\ell(W)
 \le
 s\int_W\frac{P_s(p)}{p(1-p)}\,dp
 +k\sup_{p\in W}P_{n-1,s-1}(p).
\]
Since $\delta_s\le1$ and $y<b$, every $p\in W$ satisfies
$p\le(1+\delta_s)y<2b$.
Using $b\le1/4$ by \cref{rem:b_less_than_c}, we obtain
\[
 \frac1{1-p}\le\frac1{1-2b}\le1+4b.
\]
Applying \eqref{eq:peak} with parameters $(n-1,s-1)$
and using $K=\omega(1)$ and $b=o(1)$ gives
$\sup_pP_{n-1,s-1}(p)\le1/(2\sqrt{s})$
uniformly for $K<s<nb$, for sufficiently large $n$.
Together with \eqref{eq:integral}, this gives
\[
 H_\ell(W)
 \le
 s(1+4b)\int_W\frac{P_s(p)}p\,dp
 +\frac{k}{2\sqrt{s}}
 \le
 1+4b+\frac{k}{2\sqrt{s}}.
\]

The cutoff $K$ gives a second bound on the lattice error.
If no surviving lower state has image in $W$, then
$H_\ell(W)=0$.
Otherwise, some surviving lower state $x>K/n$ satisfies
$f_\ell(x)\le(1+\delta_s)y$.
By monotonicity and \cref{eq:growth},
\[
 (1+\delta_s)s
 \ge nf_\ell(K/n)
 \ge kK\left(1-\frac{kK}{2n}\right)
 =(1-o(1))kK.
\]
It follows that
\[
 \frac{k}{2\sqrt{s}}
 \le
 (1+o(1))\frac12\sqrt{\frac{k}{K}}
 =
 \left(\frac12+o(1)\right)L^{21/40}.
\]
Combining the two bounds, and noting that the resulting
inequality also holds when $H_\ell(W)=0$, gives
\begin{equation}\label{eq:lower-binomial-sum}
 H_\ell(W)
 \le
 1+4b+
 \left(\frac12+o(1)\right)
 \min\left\{\frac{k}{\sqrt{s}},\sqrt{\frac{k}{K}}\right\}.
\end{equation}

We now estimate the weight coefficients, that is, the first
factor in \cref{eq:split_bound}. Put $t=\ln(1/y)$.
By \cref{lem:inverse}, for every $p\in W$,
\[
 \ln(k/p)+\ln(1-p)
 \le\ln\frac1{\ell(p)}
 \le\ln(k/p).
\]

For $p\in W$, we have $\ln(y/p)=O(\delta_s)$ and $p=O(b)$.
Since $\ln(1-p)=O(p)$, the preceding two-sided estimate gives
\begin{align*}
 \ln\frac1{\ell(p)}
 =\ln\frac{k}{p}+O(p)
 =t+\ln k+\ln\frac yp+O(p) =t+\ln k+O(\delta_s+b),
\end{align*}
uniformly over $p\in W$.

Since $y/(2k)\le p/k\le\ell(p)\le p\le 2b\le1/4$ and $y>K/n\ge1/n$,
both $\ln(1/\ell(p))$ and $t+\ln k$ lie in
the extended domain $[1,L+\ln k+2]$ of $A$.
Thus the mean value theorem and $|A'|\le1$ by \cref{lem:coefficient} give
\[
 \left|
 A\left(\ln\frac1{\ell(p)}\right)-A(t+\ln k)
 \right|
 \le
 \left|\ln\frac1{\ell(p)}-(t+\ln k)\right|
 =O(\delta_s+b),
\]
uniformly over $p\in W$.
Taking the supremum over $p\in W$ therefore yields
\begin{equation}\label{eq:local-coefficient}
 a_W
 =\sup_{p\in W}A\left(\ln\frac1{\ell(p)}\right)
 =A(t+\ln k)+O(\delta_s+b)
 =\alpha(y/k)+O(\delta_s+b).
\end{equation}

Moreover, uniformly over $p\in W$, the preceding estimate gives
\[
 \ln\frac{y}{\ell(p)}
 =\ln\frac1{\ell(p)}-\ln\frac1y
 =\ln k+O(\delta_s+b)>0
\]
for sufficiently large $n$, since $\delta_s+b=o(1)$ and
$\ln k=\omega(1)$.
Thus $\ell(p)<y$ for every $p\in W$.
Since $\alpha$ is increasing by \cref{lem:coefficient},
we obtain
\begin{equation}\label{eq:local-coefficient0}
 a_W=\sup_{p\in W}\alpha(\ell(p))
 \le
 \alpha(y).
\end{equation}
Hence,
\begin{align*}
 \frac{a_W}{\alpha(y)}H_\ell(W)
 &\stackrel{(a)}{\le}
 (1+4b)\frac{a_W}{\alpha(y)}
 +\frac{a_W}{\alpha(y)}
 \left(\frac12+o(1)\right)
 \min\left\{\frac{k}{\sqrt{s}},\sqrt{\frac{k}{K}}\right\}\\
  &\stackrel{(b)}{\le}
 (1+4b)\frac{a_W}{\alpha(y)}
 +\left(\frac12+o(1)\right)
 \min\left\{\frac{k}{\sqrt{s}},\sqrt{\frac{k}{K}}\right\}\\
  &\stackrel{(c)}{\le}
 \frac{\alpha(y/k)}{\alpha(y)}
 +O(\delta_s+b)
 +\left(\frac12+o(1)\right)
 \min\left\{\frac{k}{\sqrt{s}},\sqrt{\frac{k}{K}}\right\},
\end{align*}
where $(a)$ used \cref{eq:lower-binomial-sum}; $(b)$ used $a_W\le\alpha(y)$ by \cref{eq:local-coefficient0}; $(c)$ used
\cref{eq:local-coefficient} and $\alpha(y)=\Theta(1)$ by \cref{lem:coefficient}, which give
\[
 (1+4b)\frac{a_W}{\alpha(y)}
 =
 \frac{\alpha(y/k)}{\alpha(y)}
 +O(\delta_s+b).
\]
Finally, combining this estimate with \cref{eq:split_bound}
and absorbing the $n^{-\omega(1)}$ into $O(\delta_s+b)$
proves \cref{eq:flowL}.

\subsection{Middle-Branch and Upper-Branch Contributions to Non-Balanced States}\label{subsec:middle_contribution}

Fix $y=s/n\in\SS\cap(K/n,b)$, put $t=\ln(1/y)$, and let $W=W_y$ and $\delta_s$ be as in \cref{eq:flow-window}.
Recall that $\RR(y)$ consists of the middle- and upper-branch
contributions:
\[
 \RR(y)
 =
 \underbrace{\frac1{\pi(y)}
 \sum_{x\in\SS\cap[a,b)}\pi(x)Q(x,y)}_{\text{middle-branch contribution}}
 +
 \underbrace{\frac1{\pi(y)}
 \sum_{x\in\SS\cap(c,1/2)}\pi(x)Q(x,y)}_{\text{upper-branch contribution}}.
\]
We first estimate the middle-branch part of $\RR(y)$.
By \cref{lem:local}, the contributions from states with
$f_m(x)\notin W$ and from reflection are together
at most $n^{-\omega(1)}$.
Since $\pi(x)\le1/(32nx)$ by \cref{lem:weights} on the middle branch and
$\pi(y)=\alpha(y)/(32ny)$, we obtain
\begin{align}
 \frac1{\pi(y)}
 \sum_{x\in\SS\cap[a,b)}\pi(x)Q(x,y)
 &\le
 \frac1{\pi(y)}
 \sum_{\substack{x\in\SS\cap[a,b)\\ f_m(x)\in W}}
 \pi(x)P_s(f_m(x))
 +n^{-\omega(1)}\notag\\
 &\le
 \frac{y}{\alpha(y)}
 \sum_{\substack{x\in\SS\cap[a,b)\\ f_m(x)\in W}}
 \frac{P_s(f_m(x))}{x}
 +n^{-\omega(1)}\notag\\
 &=\frac{H_m(W)}{\alpha(y)}+n^{-\omega(1)}.
 \label{eq:middle-split-bound}
\end{align}

Applying \cref{lem:general_estimates} with $J=W$ gives
\begin{align}\label{eq:h_middle}
 H_m(W)
 \le
 s\int_W\frac{P_s(p)}{p\ln(1/p)}\,dp
 +\frac ya\sup_{p\in W}P_s(p).
\end{align}
For $p\in W$, we have $\ln(1/p)=t+\ln(y/p)$, where
$|\ln(y/p)|\le-\ln(1-\delta_s)\le2\delta_s$; moreover,
$\ln(1/p)\ge t-\ln(1+\delta_s)\ge t-\delta_s\ge t/2$, since $t\ge\ln2$ and $\delta_s=o(1)$. Hence
\[
 \left|\frac1{\ln(1/p)}-\frac1t\right|
 =\frac{|\ln(y/p)|}{t\ln(1/p)}
 \le\frac{4\delta_s}{t^2}
 \qquad(p\in W).
\]
Hence applying $\frac{1}{\ln(1/p)} \leq \frac{1}{t} + \frac{4 \delta_s}{t^2}$ to \cref{eq:h_middle}, and then
using the integral identity from \cref{eq:integral}, and peak bound from \cref{eq:peak}, we obtain
\begin{equation*}
\begin{aligned}
 H_m(W)
 &\le s\left(\frac1t+O\left(\frac{\delta_s}{t^2}\right)\right)
       \int_W\frac{P_s(p)}p\,dp
       +\frac ya\sup_{p\in W}P_s(p) \\
 &\le\frac1t+O\left(\frac{\delta_s}{t^2}+\frac{k\sqrt s}{n}\right).
\end{aligned}
\end{equation*}
Substituting into \cref{eq:middle-split-bound}, and using
$\alpha(y)=\Theta(1)$, and absorbing the $n^{-\omega(1)}$ term into $O(\delta_s/t^2)$, gives
\begin{equation}\label{eq:contrLyM}
 \frac1{\pi(y)}\sum_{x\in\SS\cap[a,b)}\pi(x)Q(x,y)
 \le\frac1{\alpha(y)t}
      +O\left(\frac{\delta_s}{t^2}+\frac{k\sqrt s}{n}\right).
\end{equation}


Next we bound the upper-branch contribution for
any surviving target $y=s/n \in \SS$ with $1\le s<n/2$.
Since $\pi(x)=1/n$ on the upper branch, the definition
of $H_u$ and \cref{lem:general_estimates} give
\begin{equation}\label{eq:upper-direct}
\begin{aligned}
 \frac1{\pi(y)}
 \sum_{x\in\SS\cap(c,1/2)}\pi(x)P_s(f_u(x))
 &=
 \frac{H_u}{s\pi(y)} \le
 \frac{C_u}{s\pi(y)\sqrt{k}}
 +O\left(\frac1{n\pi(y)\sqrt{s}}\right).
\end{aligned}
\end{equation}
This estimate will also be used for balanced targets.

Now fix $y=s/n\in\SS\cap(K/n,b)$ and put $t=\ln(1/y)$.
By \cref{lem:weights}, $s\pi(y)\ge1/1792$, so
\[
 \frac1{s\pi(y)}=O(1),
 \qquad
 \frac1{n\pi(y)\sqrt{s}}
 =\frac{\sqrt{s}}{n}\frac1{s\pi(y)}
 =O\left(\frac{\sqrt{s}}n\right).
\]
Thus \cref{eq:upper-direct} bounds the contribution
by $O(k^{-1/2}+\sqrt{s}/n)$.
The reflected contribution is $n^{-\omega(1)}$
by \cref{lem:local}. Consequently,
\[
 \frac1{\pi(y)}
 \sum_{x\in\SS\cap(c,1/2)}\pi(x)Q(x,y)
 \le
 O\left(k^{-1/2}+\frac{\sqrt{s}}n\right)
 +n^{-\omega(1)}.
\]

Adding this bound to the middle-branch estimate
\cref{eq:contrLyM}, and using $k\ge1$, gives
\[
 \RR(y)
 \le
 \frac1{\alpha(y)t}
 +O\left(
   \frac{\delta_s}{t^2}+\frac{k\sqrt{s}}n+k^{-1/2}
 \right),
\]
where the negligible remainder is absorbed into $O(\delta_s/t^2)$.

This proves \cref{eq:flowR}.

\subsection{Contributions to Balanced States}

Fix $y=s/n\in\SS\cap(c,1/2)$.
Then $\pi(y)=1/n$, $y>c\geq1/4$ by \cref{rem:b_less_than_c}, and $s=\Theta(n)$.
Put $J=(0,1/2]$.
By \cref{eq:folding}, reflection contributes at most as much
as the direct transitions. Using the definitions of
$H_\ell(J)$, $H_m(J)$, and $H_u$, together with the weight
bounds on the three branches, gives
\begin{align}
 \frac{(\pi Q)(y)}{\pi(y)}
 &= n\sum_{x\in\SS}\pi(x)Q(x,y)
 \le 2n\sum_{x\in\SS}\pi(x)P_s(f(x)) \notag\\
 &\le 2\Biggl(
 \sum_{x\in\SS\cap(0,a)}\frac{P_s(f_\ell(x))}{32x}
 +\sum_{x\in\SS\cap[a,b)}\frac{P_s(f_m(x))}{32x}
 +\sum_{x\in\SS\cap(c,1/2)}P_s(f_u(x))
 \Biggr) \notag\\
 &= 2\left(
 \frac{H_\ell(J)+H_m(J)}{32y}
 +\frac{H_u}{y}
 \right).
 \label{eq:balanced-folding}
\end{align}

We first bound the lower- and middle-branch terms.
Applying \cref{lem:general_estimates} and using
$s=ny=\Theta(n)$, we obtain
\[
 \frac{H_\ell(J)+H_m(J)}{32y}
 \le
 \frac n{32}\int_0^{1/2}
 \left(
 \frac1{p(1-p)}+\frac1{p\ln(1/p)}
 \right)P_s(p)\,dp
 +O\left(\frac{k}{\sqrt n}\right).
\]
For $0<p\le1/2$,
\[
 \frac1{p(1-p)}+\frac1{p\ln(1/p)}
 \le\frac{2+1/\ln2}{p}<\frac7{2p}.
\]
Thus, by nonnegativity and \cref{eq:integral},
\[
 \frac{H_\ell(J)+H_m(J)}{32y}
 \le
 \frac{7n}{64}\int_0^1\frac{P_s(p)}p\,dp
 +O\left(\frac{k}{\sqrt n}\right)
 =\frac{7}{64y}+O\left(\frac{k}{\sqrt n}\right)
 \le\frac7{16}+O\left(\frac{k}{\sqrt n}\right),
\]
where we used $y>1/4$.

For the upper-branch term, \cref{lem:general_estimates} gives
\[
 \frac{H_u}{y}
 \le\frac{C_u}{y\sqrt{k}}
 +O\left(\frac{\sqrt{s}}{ny}\right)
 =O(k^{-1/2}+n^{-1/2}).
\]
Substituting into \cref{eq:balanced-folding} yields
\[
 \frac{(\pi Q)(y)}{\pi(y)}
 \le\frac78
 +O\left(k^{-1/2}+\frac{k}{\sqrt n}\right),
\]
proving \cref{eq:upper-flow}.

\section{Stochastic Tracking}\label{sec:tracking}

In this section, we bound the deviations of the auxiliary chain from deterministic trajectories of the map $f$. 
These tracking estimates
will be used to prove consensus from small states in \cref{sec:HtoCOnsensus}, and later to establish the lower bounds and negative results in \cref{sec:lowerBounds}.

\subsection{Logarithmic Distance}

For $x,y>0$, define the logarithmic error by
\[
 \Delta(x,y)=\left|\ln\frac{x}{y}\right|=|\ln x-\ln y|.
\]
This is a metric on $(0,\infty)$ and, in particular, it satisfies the triangle inequality.

\begin{lemma}[Deterministic logarithmic-error bounds]
\label{lem:log_error_bound}
Let $k \geq 8 L$. Then the following two bounds hold, 
\begin{align}
 \Delta(f_\ell(x),f_\ell(y))
 &\le\Delta(x,y),
 &&x,y\in(0,a),\label{eq:lower-error}\\
 \Delta(f_m(x),f_m(y))
 &\le2L\,\Delta(x,y),
 &&x,y\in[a,b).\label{eq:middle-error}
\end{align}
\end{lemma}

\begin{proof}
Assume without loss of generality that $0 < x\le y < a$.
Concavity and $f_\ell(0)=0$ give
\[
 f_\ell(x)
 \ge \frac{x}{y}f_\ell(y)
      +\left(1-\frac{x}{y}\right)f_\ell(0)
 =\frac{x}{y}f_\ell(y).
\]
Together with monotonicity, this implies
\[
 1\le\frac{f_\ell(y)}{f_\ell(x)}\le\frac{y}{x},
\]
so taking logarithms on both sides preserves the inequality,
proving \cref{eq:lower-error}.

For the second bound, 
assume without loss of generality that
$a\le x < y<b$; the case $x=y$ is immediate.
By using the extended mean value theorem (a.k.a. Cauchy's mean value theorem), applied to the functions $F(u)=\ln f_m(u)$ and $G(u)=\ln u$, there exists $z \in [x,y]$ such that
\begin{align*}
    F(x)-F(y) = \frac{F'(z)}{G'(z)} (G(x)-G(y)) = \frac{z f_m'(z)}{f_m(z)} (\ln x-\ln y),
\end{align*}
which yields
\begin{align*}
 \Delta(f_m(x),f_m(y))
 &=\left|\ln f_m(x)-\ln f_m(y)\right|\\
 &\le\sup_{z\in[x,y]}\left|\frac{zf'_m(z)}{f_m(z)}\right|
       |\ln x-\ln y|\\
 &=\sup_{z\in[x,y]}\left|\frac{zf'_m(z)}{f_m(z)}\right|\Delta(x,y).
\end{align*}
Hence, it suffices to upper bound the supremum term by $2L$. Since $f_m(z)=(1-z)^k$ for $z \in [a,b)$,
\[
 \frac{f_m'(z)}{f_m(z)}=-\frac{k}{1-z}.
\]
Since $L/k\le1/8$ and $b = 1-e^{-L/k}$, the inequality $e^t-1\le2t$
for $0\le t\le1$ gives
\[ \left|\frac{zf'_m(z)}{f_m(z)}\right| = \frac{kz}{1-z}
 \le\frac{kb}{1-b}
 =k(e^{L/k}-1)
 \le2k\frac Lk
 = 2L. \qedhere
\]
\end{proof}

\subsection{Tracking One Step}

\begin{lemma}[One-step tracking on the lower and middle branches without sources]
\label{lem:lower-step}
Let $k\ge8L$. Consider the auxiliary minority chain started at
$X'_0=x\in\XX$. Recall that
$
 R_1\sim\Bin(n,f(x)),
 \qquad
 X'_1=\frac{\min\{R_1,n-R_1\}}n.
$
Then for any $0<\varepsilon\le1/4$, the following statements hold.
\begin{enumerate}[(a)]
 \item
 Suppose $x,y\in(0,a)$, and define
 \[
  \EE_\ell=
  \left\{
   X'_1>0,\quad
   \Delta(X'_1,f_\ell(y))\le\Delta(x,y)+4\varepsilon
  \right\},
 \]
 and let $\EE_\ell'$ be the same event with $X'_1$ replaced by
 the unfolded update $R_1/n$. Then
 \[
  \Pr_x\left(\EE_\ell\cap\EE_\ell'\right)
  \ge1-2\exp\left(-\varepsilon^2 n f_\ell(x)/3\right).
 \]

 \item
 Suppose $x,y\in[a,b)$, and define
 \[
  \EE_m=
  \left\{
   X'_1>0,\quad
   \Delta(X'_1,f_m(y))\le2L\Delta(x,y)+4\varepsilon
  \right\},
 \]
 and let $\EE_m'$ be the same event with $X'_1$ replaced by
 $R_1/n$. Then
 \[
  \Pr_x\left(\EE_m\cap\EE_m' \right)
  \ge1-2\exp\left(-\varepsilon^2 n f_m(x)/3\right).
 \]
\end{enumerate}
\end{lemma}

\begin{proof}
Let $\mu=n f(x)=\E_x[R_1]$.
By the upper- and lower-tail Chernoff bounds
(\cref{lem:multiplicative-chernoff}),
\begin{align*}
 \Pr_x\bigl(|R_1-\mu|>\varepsilon\mu\bigr)
 &\le
 \exp\left(-\frac{\varepsilon^2\mu}{2+\varepsilon}\right)
 +\exp\left(-\frac{\varepsilon^2\mu}{2}\right) \le2\exp\left(-\frac{\varepsilon^2 n f(x)}3\right).
\end{align*}
On the complementary event,
\[
 \left|\frac{R_1}n-f(x)\right|
 =\frac{|R_1-\mu|}{n}
 \le\varepsilon f(x).
\]
Since $f(x)\le1/2$, folding cannot increase the absolute distance
to $f(x)$, so
\[
 |X'_1-f(x)|
 \le\left|\frac{R_1}n-f(x)\right|
 \le\varepsilon f(x).
\]
Since $\varepsilon\le1/4$, we have
$X'_1\ge(1-\varepsilon)f(x)\ge f(x)/2>0$, and
\begin{equation}\label{eq:p_inequ}
 \Delta(X'_1,f(x))
 =\left|\ln\frac{X'_1}{f(x)}\right|
 \le2\left|\frac{X'_1}{f(x)}-1\right|
 \le2\varepsilon
 \le4\varepsilon,
\end{equation}
where we used $|\ln(1+u)|\le2|u|$ for $|u|\le1/2$.
The same positivity and logarithmic-error bounds hold for
the unfolded update $R_1/n$ on this event.

On the lower branch, $f(x)=f_\ell(x)$.
The triangle inequality and \cref{eq:p_inequ,eq:lower-error} give
\begin{align*}
 \Delta(X'_1,f_\ell(y))
 &\le\Delta(X'_1,f_\ell(x))
     +\Delta(f_\ell(x),f_\ell(y)) \le4\varepsilon+\Delta(x,y).
\end{align*}
Similarly, on the middle branch, $f(x)=f_m(x)$, so
\cref{eq:p_inequ,eq:middle-error} give
\begin{align*}
 \Delta(X'_1,f_m(y))
 &\le\Delta(X'_1,f_m(x))
     +\Delta(f_m(x),f_m(y))\le4\varepsilon+2L\Delta(x,y).
\end{align*}
The same arguments apply with $X'_1$ replaced by $R_1/n$.
Thus the folded and unfolded conclusions hold simultaneously
on the concentration event, proving both statements.
\end{proof}

\subsection{Tracking Multiple Steps}\label{subsec:completion-proof}

\begin{lemma}[Multi-step tracking along the lower branch without sources]
\label{cor:lower-tracking}
Assume $k \geq 8L$. 
Let $d\ge1$ be an integer. Let $y_0,\ldots,y_d$ satisfy
\[
 y_0 \in \XX \setminus \{0\},\qquad
 y_{t+1}=f_\ell(y_t)\quad(0\le t<d),
\]
and assume that $y_{d-1}\le3a/4$.
Let $0<\varepsilon \le1/10$. 
There is an absolute constant $C_0>0$ such that 
\[
 \Pr_{y_0}\!\left(
 \begin{array}{ll}
 X'_t>0,\quad \Delta(X'_t,y_t)\le\varepsilon
   & \text{for all }0\le t\le d,\\
 X'_t<a
   & \text{for all }0\le t<d,\\
 X'_t=R_t/n<1/2
   & \text{for all }1\le t\le d
 \end{array}
 \right)
 \ge1-4e^{-C_0\varepsilon^2k n y_0 }.
\]
\end{lemma}

\begin{proof}
The deterministic trajectory $(y_t)$ is increasing, since $f_{\ell}(x) \geq kx/2 > x$ by \cref{eq:growth}, so $y_t \geq y_0 > 0$. Since $\varepsilon\le1/10$, we have
\begin{align}
 e^\varepsilon y_t
 \le e^{1/10}y_{d-1}
 \le e^{1/10}\frac34a<a
 \qquad(0\le t<d). \label{eq:tube-below-a}
\end{align}

Fix $0\le t<d$ and condition on any history up to time $t$
whose current state satisfies
$
 X'_t>0$ and $ \Delta(X'_t,y_t)\le\varepsilon.
$
Then $X'_t\le e^\varepsilon y_t<a$.
Write $p_t=f_\ell(X'_t)$. 
Conditional on this history,
\[
 R_{t+1}\sim\Bin(n,p_t),
 \qquad
 X'_{t+1}=\frac{\min\{R_{t+1},n-R_{t+1}\}}n.
\]
Moreover,
\[
 np_t
 \stackrel{(a)}{\ge}\frac{k}{2}nX'_t
 \stackrel{(b)}{\ge}e^{-\varepsilon}\frac{k}{2}ny_t
 \stackrel{(c)}{\ge}e^{-\varepsilon}ny_0(k/2)^{t+1}
 \stackrel{(d)}{\ge}\frac12 ny_0(k/2)^{t+1}.
\]
Here $(a)$ uses \cref{eq:growth}; $(b)$ uses $\Delta(X'_t,y_t) \leq \varepsilon$; $(c)$ applies \cref{eq:growth} repeatedly along
the deterministic trajectory; and $(d)$ uses
$e^{-\varepsilon}\ge e^{-1/10}>1/2$.

Set
\[
 \delta_t=\varepsilon\,2^{-t-3}.
\]
Since $X'_t,y_t\in(0,a)$ and $\delta_t\le1/4$,
\cref{lem:lower-step} applies with $x=X'_t$, $y=y_t$,
and tolerance $ \delta_t$. Call step $t$ \textit{successful} if both the folded and unfolded
conclusions hold:
\[
 X'_{t+1}>0,\qquad
 \Delta(X'_{t+1},y_{t+1})
 \le\Delta(X'_t,y_t)+4\delta_t,
\]
and
\[
 R_{t+1}>0,\qquad
 \Delta(R_{t+1}/n,y_{t+1})
 \le\Delta(X'_t,y_t)+4\delta_t.
\]
These conclusions hold simultaneously by
\cref{lem:lower-step} with a conditional failure probability
of at most
\[
 2\exp\!\left(-\frac{\delta_t^2np_t}{3}\right)
 \le
 2\exp\!\left(-C_0\varepsilon^2k n y_0 (k/8)^t\right),
\]
where one may take $C_0=1/(3 \cdot 64 \cdot 4)=1/768$.

If steps $0,\ldots,t$ are successful, then
\begin{align*}
 \Delta(X'_{t+1},y_{t+1})
 &\le\Delta(X'_0,y_0)+4\sum_{r=0}^{t}\delta_r =\varepsilon(1-2^{-(t+1)})\le\varepsilon,
\end{align*}
where we used $X'_0=y_0$ and hence $\Delta(X'_0,y_0)=0$.
In particular, if $t+1<d$, then $X'_{t+1}>0$ and
$X'_{t+1}\le e^{\varepsilon}y_{t+1}<a$ by \cref{eq:tube-below-a},
so the state at time $t+1$ again satisfies the conditioning
hypothesis above. Thus the conditional estimates remain
applicable until the first unsuccessful step.

The unfolded bound likewise gives
\[
 \Delta(R_{t+1}/n,y_{t+1})
 \le4\sum_{r=0}^{t}\delta_r
 =\varepsilon(1-2^{-(t+1)})\le\varepsilon.
\]
Consequently,
\[
 \frac{R_{t+1}}n
 \le e^\varepsilon y_{t+1}
 =e^\varepsilon f_\ell(y_t)
 \le e^{1/10}f_\ell(3a/4)
 \le e^{1/10}\bigl(1-2^{-3/4}\bigr)
 <\frac12.
\]
Here the second-last inequality follows from
$f_\ell(x)=1-(1-x)^k$ and Bernoulli's inequality, $(1-z)^r\le1-rz$ for
$0 \leq z \leq 1$ and $0 < r\le1$,
\[
 1-\frac34a
 \ge(1-a)^{3/4}
 =2^{-3/(4k)}.
\]
Thus, on the event that all $d$ steps are successful,
no folding occurs throughout these steps.

Finally, put $A=C_0\varepsilon^2kny_0$.
Partitioning according to the first unsuccessful step
and using $k/8\ge2$, we obtain
\[
 \Pr_{y_0}(\text{some step is unsuccessful})
 \le\sum_{t=0}^{d-1}2e^{-A(k/8)^t}
 \le2\sum_{t=0}^{\infty}e^{-A(t+1)}
 =\frac{2e^{-A}}{1-e^{-A}}.
\]
Therefore,
\[
 \Pr_{y_0}(\text{some step is unsuccessful})
 \le\min\left\{1,\frac{2e^{-A}}{1-e^{-A}}\right\}
 \le4e^{-A},
\]
which proves all the stated conclusions simultaneously.
\end{proof}

\section{From \texorpdfstring{$\HH$}{H} to Consensus}
\label{sec:HtoCOnsensus}

In this section, we prove \cref{thm:consensus} which shows that from any state in
$\HH$, consensus is reached within $D+2$ rounds with high probability.
We first establish the required interval placement, then track
small states to the central interval, and finally analyze the
central update.


\subsection{Interval Placement} 
\label{subsec:placement}

Recall $K=k/L^{21/20}$ and $D=L/\ln k$.
Throughout this section, $d$ denotes the integer in the residue
condition \cref{eq:ub_fractional}. Condition
\cref{eq:ub_fractional} only asserts the existence of such a $d$,
but it is unique: $k^d\ge2nL>n$ and
$k^d\le nL^{21/20}/5<nk$.
Taking logarithms gives $D<d<D+1$, hence
\begin{equation}\label{eq:d_D}
 d=\lfloor D\rfloor+1.
\end{equation}
The geometric condition needed for the tracking argument is
\begin{equation}\label{eq:completion-placement}
 \left[\frac{1}{2n},\frac{2K}{n}\right]
 \subseteq\ell^i(I_\ast)
 \qquad\text{for some integer }i\ge0.
\end{equation}
Here $\ell^i$ denotes the $i$th iterate of the inverse lower
branch, with $\ell^0$ the identity.
The interval on the left contains the small-state interval
$[1/n,K/n]$ with room on both sides to accommodate tracking
errors. The following lemma establishes this inclusion
with $i=d-1$.
\begin{lemma}[Implication of the residue condition]\label{lem:placement}
Assume \cref{eq:ub_fractional}.
Then \cref{eq:completion-placement} holds with
$i=d-1=\lfloor D\rfloor \geq 1$, namely
\[
 \left[\frac1{2n},\frac{2K}{n}\right]
 \subseteq\ell^{d-1}(I_\ast).
\]
\end{lemma}
\begin{proof}
Put $i=d-1$. Since $K=k/L^{21/20}$, the residue condition gives
\[
 k^i\le\frac{nL^{21/20}}{5k}=\frac{n}{5K},
 \qquad k^{i+1}\ge2nL.
\]
Hence
\[
 \ell^i(b)=1-e^{-L/k^{i+1}}
 \le\frac{L}{k^{i+1}}\le\frac1{2n}.
\]
Further, Bernoulli's inequality $(1-z)^r\le1-rz$ for $0 < r\le1$ and $0 \leq z \leq 1$ gives
\[
 \ell^i(c)=1-(1-c)^{1/k^i}
 \ge\frac{c}{k^i}\ge\frac{5cK}{n}\ge\frac{2K}{n},
\]
where the last step used $c\ge2/5$, which follows from \cref{eq:estimates_a_b_c}, since $k/L=\omega(1)$.
This proves the inclusion.
The statement on $d$ follows from \cref{eq:d_D}, and $\lfloor  D \rfloor \geq 1$ follows from $k = n^{o(1)}$ and sufficiently large $n$.
\end{proof}


The next lemma establishes a lower bound on the fraction of
values of $k$ that satisfy the residue condition \cref{eq:ub_fractional}.

\begin{lemma}\label{lem:fractional-condition}
Let $\phi=\phi(n)\ge21/10$ satisfy
$\phi\ln L=o(\sqrt L)$.
Then a proportion $\frac{1+o(1)}{20\phi}$ of the odd integers
$k\in[L^\phi,2L^\phi]$ satisfies
\[
 2nL\le k^d\le nL^{21/20}/5,
 \qquad d=\left\lceil\frac{L}{\ln k}\right\rceil.
\]
\end{lemma}

\begin{proof}
Partition the real interval $[n^{1/\lceil L\rceil},n)$ into
\[
 I_m=[n^{1/m},n^{1/(m-1)}),\qquad 2\le m\le\lceil L\rceil.
\]
For sufficiently large $n$, this covers $[L^\phi,2L^\phi]$.
For $k\in I_m$, we have $\lceil L/\ln k\rceil=m$.
If $I_m$ meets the band, then
\[
 \frac{L}{\phi\ln L+\ln2}\le m
 \le1+\frac{L}{\phi\ln L},
 \qquad m=(1+o(1))\frac{L}{\phi\ln L}.
\]
Define
\[
 J_m=[(2nL)^{1/m},(nL^{21/20}/5)^{1/m}].
\]
Its endpoints are ordered because $L^{1/20}>10$ eventually.
Its left endpoint exceeds $n^{1/m}$, and
\[
 \frac{(m-1)\ln(L^{21/20}/5)}L
 \le\frac{(21/20)\ln L-\ln5}{\phi\ln L}<1.
\]
Thus $J_m\subset I_m$, and $J_m$ is precisely the admissible part of $I_m$.

Uniformly over intervals meeting the band,
\[
 \frac{\ln L}{m}=o(1),\qquad
 \frac{L}{m(m-1)}=o(1),
\]
by $\phi\ln L=o(\sqrt L)$. Expanding $e^u-1=(1+o(1))u$ gives
\begin{align*}
 |J_m|
 &=(2nL)^{1/m}\left(e^{\ln(L^{1/20}/10)/m}-1\right)
 =(1+o(1))n^{1/m}\frac{\ln(L^{1/20}/10)}m,\\
 |I_m|
 &=n^{1/m}\left(e^{L/(m(m-1))}-1\right)
 =(1+o(1))n^{1/m}\frac{L}{m(m-1)}.
\end{align*}
Consequently,
\[
 \frac{|J_m|}{|I_m|}
 =(1+o(1))\frac{(m-1)\ln(L^{1/20}/10)}L
 =(1+o(1))\frac1{20\phi}.
\]
Each $I_m$ meeting the band has length $o(L^\phi)$.
At most two are not fully contained in the band; their admissible
parts have total length $o(L^\phi/\phi)$ by the uniform ratio above.
Summing over all other intervals therefore gives admissible length
$(1+o(1))L^\phi/(20\phi)$.
There are $O(L)$ intervals, and each interval of length $s$ contains
$s/2+O(1)$ odd integers. Since $L=o(L^\phi/\phi)$, the number of
admissible odd integers is
\[
 (1+o(1))\frac{L^\phi}{40\phi}+O(L)
 =(1+o(1))\frac{L^\phi}{40\phi}.
\]
Dividing by $L^\phi/2+O(1)$ proves the claim.
\end{proof}

\subsection{Tracking Small States to the Central Interval}
\label{subsec:small-to-central}

Define the \textit{inner interval}
\[
 I_\ast^{\mathrm{in}}
 =\left[\frac32b,\frac23c\right]\subset I_\ast.
\]
We show that the auxiliary chain reaches this interval
from any small state in $d-1$ rounds, with failure probability
$n^{-\omega(1)}$.
The separation from the endpoints of $I_\ast$ provides
room for tracking errors and will also give a stronger
bound for the subsequent move from the central interval.


\begin{lemma}[From small states to $I_\ast^{\mathrm{in}}$]
\label{cor:central}
Assume \cref{eq:ub_fractional}.
For the auxiliary 
chain, uniformly over
initial states $x \in \XX$ with $1/n \leq x \leq K/n$,
\[
 \Pr_{x} \left(
 X'_{d-1}\in I_\ast^{\mathrm{in}}
 ,\
 0<X'_t<a\text{ for all }0\le t< d-1
 \right)
 \ge1-n^{-\omega(1)}.
\]
\end{lemma}
\begin{proof}
For sufficiently large $n$, we have $d\ge2$, since
$d>D=\omega(1)$.
Define
\[
 y_0=x,\qquad y_{t+1}=f(y_t)\quad(0\le t<d-1).
\]
We first verify that these transitions use the lower branch.

Put $\phi(u)=-\ln(1-u)$.
By \cref{lem:placement} and $1/n\le x\le K/n$,
\[
 2\ell^{d-1}(b)\le x\le\frac12\ell^{d-1}(c).
\]
Since $\phi$ is increasing and convex with $\phi(0)=0$,
we have $\phi(u/2)\le\phi(u)/2$.
Together with
$\phi(\ell^{d-1}(u))=\phi(u)/k^{d-1}$, this gives
\begin{align}\label{eq:before_phi_applies}
 2\phi(b)\le k^{d-1}\phi(x)\le\frac12\phi(c).
\end{align}
For every $0\le t<d-1$, we therefore have
\[
 \phi^{-1}(k^t\phi(x))
 \le\phi^{-1}\!\left(\frac{\phi(c)}{2k}\right)
 \le1-2^{-1/(2k)}
 =\frac{a}{1+2^{-1/(2k)}}
 <\frac34a,
\]
where we used $c\le1/2$.
Since $\phi(f_\ell(u))=k\phi(u)$ for $0<u<a$,
induction now gives
\[
 y_t=\phi^{-1}(k^t\phi(x))\quad(0\le t\le d-1),
 \qquad
 y_t<3a/4\quad(0\le t<d-1).
\]
Thus all $d-1$ transitions use the lower branch, and applying $\phi^{-1}(v)=1-e^{-v}$ to \cref{eq:before_phi_applies} gives
\[
 2b-b^2\le y_{d-1}\le1-\sqrt{1-c}.
\]

Set $\varepsilon=1/10$.
Using $b=o(1)$ and $c\le1/2$, we obtain
\[
 e^{-\varepsilon}y_{d-1}
 \ge e^{-1/10}(2-b)b\ge\frac32b,
 \qquad
 e^\varepsilon y_{d-1}
 \le\frac{e^{1/10}c}{1+\sqrt{1-c}}
 \le\frac23c.
\]
Hence
\begin{equation*}
 [e^{-\varepsilon}y_{d-1},e^\varepsilon y_{d-1}]
 \subseteq I_\ast^{\mathrm{in}}.
\end{equation*}

Next apply \cref{cor:lower-tracking} with $d-1$ steps,
initial state $x$, and tolerance $\varepsilon$.
Its trajectory hypotheses hold: $y_0=x\in\XX\setminus\{0\}$,
$y_{d-2}<3a/4$, $\varepsilon\le1/10$, $d-1\ge1$ (by \cref{lem:placement}), and
$k \geq 8L$ by \cref{eq:ub_fractional}. Thus
except with probability at most $4e^{-C_0\varepsilon^2knx}$,
\[
 0<X'_t<a\quad(0\le t<d-1),
 \qquad
 X'_{d-1}\in
 [e^{-\varepsilon}y_{d-1},e^\varepsilon y_{d-1}]
 \subseteq I_\ast^{\mathrm{in}}.
\]
Finally, $nx\ge1$ and $k\ge L^{21/10}$ imply
\[
 4e^{-C_0\varepsilon^2knx}
 \le4e^{-C_0k/100}
 =n^{-\omega(1)},
\]
which proves the claim.
\end{proof}

\subsection{The Central Update and Reaching Consensus}
\label{subsec:completion_consensus}

We now consider the actual chain.
The following lemma controls its next update from the central interval.
\begin{lemma}[One round from the central interval] 
\label{lem:central-small}\label{lem:inner-one-step}
Assume \cref{eq:regime} and consider the actual chain. Uniformly over initial states $x$,
\begin{enumerate}[(a)]
 \item If $x\in I_\ast$, then
 \[
  \Pr_x\!\left(X_1\le\frac{L}{n}\right)
  \ge1-\left(\frac{2e}{L}\right)^L
  =1-n^{-\omega(1)}.
 \]
 \item If $x\in I_\ast^{\mathrm{in}}$, then 
 \[
  \Pr_x\!\left(X_1=0\right)\ge1-2n^{-1/2}.
 \]
 More precisely, with probability at least $1-2n^{-1/2}$,
 all agents adopt the current minority opinion.
\end{enumerate}
\end{lemma}
\begin{proof}
Let $Z$ count the agents adopting the current majority
opinion. Then
\[
 Z\sim\Bin(n,1-p(x)),\qquad
 \E[Z]\le n\bigl((1-x)^k+q(x)\bigr),
 \qquad nX_1\le Z.
\]
For $x\in[b,c]$, we have, since $(1-b)^k=1/n$ and $q(c)=1/n$,
\[
 \E[Z]\le n\bigl((1-b)^k+q(c)\bigr)=2.
\]
Let $\mu=\E[Z]\le2$ and $\delta=L/\mu-1\ge0$, so $(1+\delta)\mu=L$.
\Cref{lem:multiplicative-chernoff} gives
\[
 \Pr(Z>L)
 \le\left(\frac{e^{\delta}}{(1+\delta)^{1+\delta}}\right)^{\mu}
 =\frac{e^{L-\mu}}{(L/\mu)^{L}}
 \le\left(\frac{2e}{L}\right)^{L},
\]
proving the first statement.
Since $L\le K$ for sufficiently large $n$, the next state
belongs to $[0,K/n]$ on this event.

If $x\in I_\ast^{\mathrm{in}}$, then
$x\ge(3/2) b$ and $x\le (2/3) c<1/3$. 
By Bernoulli's inequality,
\[
 (1-x)^k
 \le\left(1-\frac32b\right)^k
 \le(1-b)^{(3/2) k}
 =n^{-3/2}.
\]
Further, since $x\le1/3$, \cref{lem:binomial-chernoff} gives
\[
 q(x)\le\bigl(4x(1-x)\bigr)^{k/2}
 \le(8/9)^{k/2}
 \le e^{-k/18}.
\]
By Markov's inequality,
\[
 \Pr(Z>0)\le\E[Z]
 \le n^{-1/2}+ne^{-k/18}
 \le2n^{-1/2},
\]
having used $k\ge L^{21/10}$. On the event $Z=0$, all agents adopt the current minority
opinion, so consensus is reached.
\end{proof}

We are now ready to complete the proof of \cref{thm:consensus}.

\begin{proof}[Proof of \cref{thm:consensus}]
Let $X_0=x \in \HH=\XX\cap\bigl([0,K/n]\cup I_\ast\bigr)$ be the starting state. Assume $x \neq 0$, otherwise the theorem follows trivially. If $x \in I_{\ast}$, then by \cref{lem:inner-one-step}(a) we have $X_1 \in [0,L/n]$ with probability $1-n^{-\omega(1)}$. On this event, if $X_1 = 0$, consensus has already been reached; otherwise, since \(L\le K\), we have \(X_1\in[1/n,K/n]\), and we apply the argument below starting at time \(1\) instead of time \(0\). Hence we may assume that we start from $X_0=x$ with $x \in [1/n,K/n]$.

Consider the auxiliary chain $X'_t$ initialized also at $X'_0=x$.  At each step $0 \leq t < d-1$ with $X_t=X'_t \not\in I_\ast$, couple the two
transitions so that they disagree with probability at most
$n(3/4)^k$; this is possible by \cref{lem:comparison}.
\cref{cor:central} shows that with probability
$1-n^{-\omega(1)}$, the auxiliary chain satisfies $X'_{d-1}\in I_\ast^{\mathrm{in}}$ and
$0 < X'_t<a$ for all $0\le t<d-1$.
Thus, on this event, the starting states $X'_t$, $0\le t<d-1$,
of the first $d-1$ transitions lie outside $I_\ast$, so the
coupling applies as long as the
chains agree. A union bound over these $d-1$ transitions gives
\begin{align*}
 \lefteqn{\Pr_x(X_{d-1}\in I_\ast^{\mathrm{in}})} \notag \\
 &\ge  \Pr_x\Bigl(X'_{d-1}\in I_\ast^{\mathrm{in}}, \quad X_t = X'_t \mbox{ for all $0 \leq t < d$}, \quad 0 < X'_t < a \mbox{ for all $0 \leq t < d-1$} \Bigr) \notag \\
 &\ge 1-n^{-\omega(1)}-(d-1)n(3/4)^k 
 =1-n^{-\omega(1)}. 
\end{align*}
By \cref{lem:inner-one-step}(b), for every
$y\in I_\ast^{\mathrm{in}}$,
\begin{equation*}
 \Pr_y(X_1=0)\ge1-2n^{-1/2}.
\end{equation*}
Combining the previous  inequalities using the Markov property and a union bound,
and accounting for the possible initial update, we obtain
consensus within $d+1<D+2$ rounds (by \cref{eq:d_D}), with failure probability
at most $2n^{-1/2}+n^{-\omega(1)}\le4n^{-1/2}$.
 \end{proof}

\section{Consensus with Sources}
\label{sec:sources}

In this section, we prove \cref{thm:intro:upper-bound} in the presence
of $\varrho \geq 1$ sources sharing the same opinion.
As outlined in \cref{sec:intro:techniques}, the analysis with
sources follows the same structure as the analysis without
sources. We first bound the hitting time of $\HH$ from any
initial state, and then bound the time to reach consensus
from any state in $\HH$.


\subsection{Setup and One-Step Comparison}\label{subsec:source-setup}



Write $(X_t,\sigma_t)$ for the actual chain and
$(X'_t,\sigma'_t)$ for the auxiliary chain. Each pair records
the minority fraction and an \textit{orientation} bit indicating whether the sources hold the minority
opinion (orientation $1$) or the majority opinion (orientation $0$).
For $\varrho>0$, define the joint state space
\[
 \XX_\varrho=
 \left\{
 (x,\sigma)\in\XX\times\{0,1\}:
  \frac{\varrho\sigma}{n} \leq x \leq \frac{n-\varrho(1-\sigma)}{n}
 \right\}.
\]
We call the pairs in $\XX_\varrho$ feasible states.
Both the actual and auxiliary chains take values in $\XX_\varrho$.

\paragraph{The actual chain.}
Conditional on $(X_t,\sigma_t)=(x,\sigma)$, let $Z$ count
the agents holding the current minority opinion after the update.
Recall the definition of $p(x)$ from \cref{eq:px}.
Then 
\[
 Z\sim \varrho\sigma+\Bin(n-\varrho,p(x)),
 \qquad
 X_{t+1}=\frac{\min\{Z,n-Z\}}n
 ,\qquad
 \sigma_{t+1}
 = \begin{cases}
     \sigma, & Z < n/2 \\
     1-\sigma, & Z > n/2.
 \end{cases}
\]

\paragraph{The auxiliary chain.}
Conditional on $(X'_t,\sigma'_t)=(x,\sigma)$, count the
current minority opinion if $x<a$, and the current majority
otherwise. The number of sources holding this opinion is
\begin{equation}\label{eq:beta_def}
 \beta = \varrho \tilde\sigma
 ,\qquad
 \tilde\sigma=
 \begin{cases}
  \sigma,&x<a,\\
  1-\sigma,&x\ge a.
 \end{cases}
\end{equation}
The update is
\begin{equation}\label{eq:aux-source-update}
 Z\sim\beta+\Bin(n-\varrho,f(x)),
 \qquad
 X'_{t+1}=\frac{\min\{Z,n-Z\}}n
 ,\qquad
 \sigma'_{t+1} = \begin{cases}
     \tilde\sigma, & Z < n/2
     \\
     1-\tilde\sigma, & Z > n/2.
 \end{cases}
\end{equation}

In either chain, if $0<Z<n/2$, the counted opinion is the new
minority; if $n/2<Z<n$, the opposite opinion is the new minority.
The new orientation records whether the sources hold that
minority opinion.

Counts $Z =0$ and $Z=n$ both give consensus, at which the
orientation is $0$ in both chains. 
Write
\[
 \tau_{0} 
 =\inf\{t\ge0:X_t=0\},
 \qquad
 \tau'_{0} 
 =\inf\{t\ge0:X'_t=0\}
\]
for the consensus times of the actual and auxiliary chains,
respectively.

For $\varrho=0$, omitting the orientation variables and taking $\beta=0$
recovers the respective source-free chains.
We compare the two chains only while the minority fraction lies outside $I_\ast$, and obtain the following analogue of \cref{lem:comparison}.

\begin{lemma}[One-step comparison with sources]
\label{lem:source-comparison}
Suppose that $k\ge8L$, and let $1 \leq \varrho \leq n$ sources hold the
same fixed opinion.
For every $(x,\sigma)\in\XX_\varrho$ with $x\notin I_\ast$, given
$
 (X_t,\sigma_t)=(X'_t,\sigma'_t)=(x,\sigma),
$
the total variation distance between the laws of
$(X_{t+1},\sigma_{t+1})$ and $(X'_{t+1},\sigma'_{t+1})$
is at most
$
 n(3/4)^k\le1/n.
$
\end{lemma}
\begin{proof}
Since $k\ge8L$, we have $b<1/8$ and $c\geq 1/4$ by \cref{rem:b_less_than_c}.
In both chains, count the current minority opinion if
$x<a$, and the current majority opinion otherwise.
The actual probability parameter is therefore $p(x)$ when
$x<a$ and $1-p(x)$ otherwise, while the auxiliary parameter
is $f(x)$. Both counts have the same source contribution
$\beta$, as defined in \cref{eq:beta_def}.

The parameter estimates in the proof of \cref{lem:comparison}
bound the difference between these Bernoulli parameters by
$(3/4)^k$. Couple the corresponding $n-\varrho$ non-source updates
using the same independent uniform random variables, keeping
the source contribution identical. A union bound shows that
the two unfolded counts disagree with probability at most
\[
 (n-\varrho)(3/4)^k.
\]

Apply the same deterministic folding and orientation update
to both counts, setting the orientation to $0$ at consensus
in both chains. Whenever the counts agree, the next minority
densities and orientations also agree, including when
folding occurs. Hence the total variation distance between
the joint next-state laws is at most
$
 (n-\varrho)(3/4)^k. 
$
\end{proof}

For our upper bound with sources, we assume \cref{eq:ub_fractional}
together with an upper bound on the number of sources; all conditions
are summarized below:
\begin{equation}\label{eq:source_cond}
\begin{gathered}
 k\ge L^{21/10},\qquad k=n^{o(1)}, \qquad
 2nL\le k^d\le nL^{21/20}/5
 \quad\text{for some $d \in \mathbb{N}$},\\
1\le\varrho\le\frac{\gamma}{16}\sqrt{\frac KL}
 =\frac{\ln k}{144}\sqrt{\frac{k}{L^{81/20}}},
\end{gathered}
\end{equation}
where $\gamma=1/(9D)$ is the contraction rate in
\cref{prop:contraction}. In particular, this bound permits at least one source whenever
$k\ge L^{81/20}$.
Some of the intermediate lemmas below hold under weaker assumptions,
which are stated explicitly.


\subsection{Transferring the Hitting Theorem}
\label{subsec:source-hitting}




The next lemma shows that, apart from exceptionally rare transitions,
the unfolded transition probabilities of the chain with at most
$\frac14\sqrt{K/L}$ sources are not much larger than their
source-free counterparts. We recall that $K=k/L^{21/20}$. In particular, $K/L\ge L^{1/20}=\omega(1)$, as needed in the comparison below.
\begin{lemma}[Changing several Bernoulli trials to fixed values]
\label{lem:source-likelihood}
Assume \cref{eq:regime}, and suppose that $1 \leq \varrho\le \frac14\sqrt{K/L}$. 
For $0<p\le1/2$ and $\beta\in\{0,\varrho\}$, let
\[
 P\sim\Bin(n,p),\qquad Z=\beta+\Bin(n-\varrho,p).
\]
There exists a set
$\mathcal{E}=\mathcal{E}(\beta,p) \subseteq\{0,\ldots,n\}$ satisfying
$
 \Pr(Z\in\mathcal{E})\le n^{-2},
$
such that, for every $r\notin\mathcal{E}$ with
$\min\{r,n-r\}>K$,
\begin{equation}\label{eq:source-likelihood}
 \frac{\Pr(Z=r)}{\Pr(P=r)}
 \le 1+8\varrho\sqrt{\frac{L}{K}}.
\end{equation}
\end{lemma}
\begin{proof}

If $\E[P]<K/2$, set
$\mathcal{E}=\{r\in\{0,\ldots,n\}\colon r>K\}$.
Our assumption on $\varrho$ implies
$\varrho\le K/4$. The random part $Z-\beta$ has mean at most $K/2$, while
$Z>K$ implies $Z-\beta>K-\varrho\ge3K/4$.
The multiplicative Chernoff bound in \cref{lem:multiplicative-chernoff} gives
\[
 \Pr(Z>K)\le \Pr( Z - \beta \ge 3K/4 ) \le e^{-K/24}=n^{-\omega(1)}\le n^{-2}.
\]
For every $r\notin\mathcal{E}$, we have $r\le K$, so
$\min\{r,n-r\}\le K$ and the claimed inequality holds vacuously.

Now suppose $\E[P]\ge K/2$. Put $Y=Z-\beta$ and
$t=\frac52\sqrt{L\E[P]}$.
Since $\E[Y]=(1-\varrho/n)\E [P]$, $\varrho=o(n)$ (since $\varrho \leq K = n^{o(1)}$), and $K/L=\omega(1)$,
we have $t=o(\E [Y])$.
The multiplicative Chernoff bounds in \cref{lem:multiplicative-chernoff} with $\delta=t/\E [Y] < 1$ give
\[
 \Pr\bigl(|Y-\E [Y]|>t\bigr)
 \le 2\exp \left(-\frac{t^2}{3\E [Y]}\right)
 \le 2n^{-25/12}\le n^{-2}.
\]
Consequently, since $|\E[Z]-\E[P]|=|\beta-\varrho p|\le \varrho$,
the event $|Z-\E[P]|>\varrho+t$ implies
$|Z-\E[Z]|=|Y-\E[Y]|>t$. Hence, the exceptional set
\[
 \mathcal{E}=
 \left\{r\in\{0,\ldots,n\}\colon
 |r-\E[P]|>\varrho+t \right\}
\]
satisfies $\Pr(Z\in\mathcal{E})\le n^{-2}$.

Writing $(a)_j=a(a-1)\cdots(a-j+1)$, the exact likelihood ratio is
\[
 \frac{\Pr(Z=r)}{\Pr(P=r)}
 =
 \frac{(r)_\beta (n-r)_{\varrho-\beta}}
      {(n)_\varrho p^\beta(1-p)^{\varrho-\beta}}.
\]
Further,
\[
 \frac r{\E[P]}\le1+\frac{|r-\E [P]|}{\E[P]},
 \qquad
 \frac{n-r}{n-\E[P]}
 \le1+\frac{|r-\E[P]|}{n-\E[P]}
 \le1+\frac{|r-\E[P]|}{\E[P]},
\]
where in the last inequality we used $n-\E[P]\ge\E[P]$, since $p \le 1/2$. Consequently,  we obtain
\begin{align*}
 \frac{\Pr(Z=r)}{\Pr(P=r)}
 &\le \frac{n^\varrho}{(n)_\varrho}
       \left(\frac r{\E [P]}\right)^\beta
       \left(\frac{n-r}{n-\E[ P]}\right)^{\varrho-\beta}\\
 &\stackrel{(a)}{\le} \exp \left(\frac2n\sum_{j=0}^{\varrho-1}j\right)
       \left(1+\frac{|r-\E[P]|}{\E[P]}\right)^\varrho\\
 &\le e^{\varrho^2/n}
       \left(1+\frac{|r-\E[P]|}{\E[P]}\right)^\varrho\\
 &\le \exp \left(\frac{\varrho^2}{n}
             +\frac{\varrho|r-\E[P]|}{\E[P]}\right)\\
 &\stackrel{(b)}{\le} \exp \left(
       \frac{3\varrho^2}{K}
       +\frac5{\sqrt2}\,\varrho\sqrt{\frac LK}
       \right),
\end{align*}
where $(a)$ used that $(1-u)^{-1} \le e^{2u}$ for $0 \le u \le 1/2$ (which can be applied since $\varrho \le n/2$); $(b)$ first used $|r-\E[P]|\le \varrho+\frac52\sqrt{L\E[P]}$, and then $\E[P]\ge K/2$ as well as $K\le n$.
Since $\varrho\le\frac14\sqrt{K/L}$, we have
\[
 \frac{3\varrho^2}{K}+\frac5{\sqrt2}\,\varrho\sqrt{\frac LK}
 \le \left(\frac{3}{4L}+\frac5{\sqrt2}\right)
       \varrho\sqrt{\frac LK}
 \le 4\varrho\sqrt{\frac LK}\le1,
\]
using $5/\sqrt2<4$.
Applying $e^z\le1+2z$ for $0\le z\le1$ proves
\eqref{eq:source-likelihood}.
\end{proof}

The next lemma is the extension of \cref{thm:hitting} when sources are present.
\begin{lemma}[Hitting $\HH$ with sources]
\label{lem:hitting-source}
Assume \cref{eq:regime} and
\[
 1\le\varrho\le\frac{\gamma}{16}\sqrt{\frac KL}.
\]
Consider the actual chain with $\varrho$ sources. There is an absolute constant $C>0$ such that, for every
initial state $(x,\sigma) \in \XX_{\varrho}$,
\[
 \Pr_{x,\sigma}\!\left(\tau_\HH>CDL\right)\le n^{-1}.
\]
\end{lemma}
\begin{proof}
We may assume $x\in\SS$, since otherwise $\tau_\HH=0$.
Fix a round $t$ and condition on $(X'_t,\sigma'_t)=(z,\theta)$ with $z \in \SS$.
The source-free and source updates are obtained by folding
\[
 P\sim\Bin(n,f(z)),
 \qquad
 Z_{t+1} \sim \beta +\Bin(n-\varrho,f(z)),
\]
where $\beta=\beta(z,\theta)$ is given by \cref{eq:beta_def}.
Let $\mathcal{E}_{z,\theta}$ be the exceptional set from
\cref{lem:source-likelihood}, applied with $p=f(z)$ and this $\beta$.
Then
\[
 \Pr\!\left(
 Z_{t+1} \in\mathcal{E}_{z,\theta}
 \,\middle|\,
 (X'_t,\sigma'_t)=(z,\theta)
 \right)\le n^{-2}.
\]
Let $\tau'_\HH=\inf\{s\ge0:X'_s\in\HH\}$ be the hitting time of
$\HH$ for the auxiliary chain with sources, and let
\[
\tau_{\mathcal E}=\inf\{s\ge1:Z_{s}\in\mathcal E_{X'_{s-1},\sigma'_{s-1}}\}
\]
be the first time at which an exceptional transition occurs. We stop the
auxiliary chain at
\[
 \widetilde\tau=\min\{\tau'_\HH,\tau_{\mathcal E}\}.
\]
Before stopping, from state $z\in \SS$, the
transition probabilities to any $y\in \SS$ satisfy
\[
 Q(z,y)=\sum_{r\in\{ny,n-ny\}}\Pr(P=r),
 \qquad
 \widetilde Q_{\theta}(z,y)
 =\sum_{\substack{r\in\{ny,n-ny\}\\r\notin\mathcal{E}_{z,\theta}}}
       \Pr(Z_{t+1}=r).
\]
Here $Q$ is the transition matrix of the source-free auxiliary
chain restricted to $\SS$, with transitions into $\HH$ omitted.
The matrix $\widetilde Q_{\theta}$ gives the corresponding
transition probabilities for the source auxiliary chain,
with transitions into $\HH$ and exceptional outcomes omitted.
Its subscript records the dependence of the distribution
of $Z_{t+1}$ on the current orientation $\theta \in\{0,1\}$,
in addition to the current state $z$.

Every $y\in\SS$ satisfies $y > K/n$. Applying
\cref{lem:source-likelihood} to each non-exceptional count $r$ contributing to $\widetilde Q_\theta(z,y)$ gives
\[
 \widetilde Q_{\theta}(z,y)
 \le\left(1+\eta \right)Q(z,y),
 \qquad y\in \SS,
\]
with $\eta=8\varrho\sqrt{\frac LK}$,
uniformly over $z \in \SS$ and $\theta \in \{0,1\}$.
Summing over the current state and orientation gives
\begin{align*}
 \Pr_{x,\sigma}(X'_{t+1}=y,\widetilde\tau>t+1)
 &=
\sum_{\substack{(z,\theta)\in\XX_\varrho\\z\in\SS}}
 \Pr_{x,\sigma}(X'_t=z,\sigma'_t=\theta,\widetilde\tau>t)
 \widetilde Q_\theta(z,y)\\
 &\le
 (1+\eta)\sum_{z\in\SS}
 \Pr_{x,\sigma}(X'_t=z,\widetilde\tau>t)Q(z,y).
\end{align*}
Induction on $t$ therefore yields, for every $t\ge0$ and $y\in\SS$, 
\[
 \Pr_{x,\sigma}(X'_t=y,\widetilde\tau>t)
 \le(1+\eta)^tQ^t(x,y).
\]
Summing this estimate over $y\in \SS$, 
and then iterating \cref{prop:contraction} (see also
\cref{eq:hitting_time_method}), we obtain
\begin{align*}
 \Pr_{x,\sigma}(\widetilde\tau>t)\le (1+\eta)^t\sum_{y\in \SS}Q^t(x,y) \le (1+\eta)^t(1-\gamma)^t
       \frac{\sum_{y\in \SS}w(y)}{w(x)} \le 2nL(1-\gamma/2)^t,
\end{align*}
where the last inequality uses
$\sum_{y\in \SS}w(y)/w(x)\le2nL$ and $\eta\le\gamma/2$, which follows from our assumption on $\varrho$.
At each step before stopping,
the conditional probability of an exceptional outcome is at
most $n^{-2}$. A union bound therefore gives
\[
 \Pr_{x,\sigma}(\tau'_\HH>t)
 \le 2nL\,e^{-\gamma t/2}+tn^{-2}.
\]
By \cref{lem:source-comparison}, the actual and auxiliary
source chains can be coupled, including their orientations,
until entering $\HH$, with disagreement probability at most
$tn(3/4)^k$ during the first $t$ steps.
Consequently, for the actual chain,
\[
 \Pr_{x,\sigma}(\tau_\HH>t)
 \le 2nL\,e^{-\gamma t/2}+tn^{-2}+tn(3/4)^k.
\]
Since $k\ge L^{21/10}$, the third term is
$t n^{-\omega(1)}$.
Since $\gamma=\Theta(1/D)$, taking
$t=\lceil8L/\gamma\rceil=O(DL)$ makes this probability at most
$n^{-1}$ for sufficiently large $n$.
\end{proof}

\subsection{Tracking for the Chain with Sources}
\label{subsec:source-tracking}

We extend the tracking estimates to the auxiliary chain with
$0\le\varrho<n$ sources, omitting the orientation variables
when $\varrho=0$.
The deterministic trajectories remain unchanged. The sources
introduce an additional error of at most $\varrho$ in the unfolded
count, which we absorb into the one-step error tolerance.

The next lemma is the extension of \cref{lem:lower-step} to the chain with sources.
\begin{lemma}[One-step tracking with sources]
\label{lem:source-step}
Let $k\ge8L$. Consider the auxiliary chain with $\varrho$
sources started at
$(X'_0,\sigma'_0)=(x,\sigma)\in\XX_\varrho$,
with $x\in(0,b)$.
Recall that
\[
 Z_1\sim\beta+\Bin(n-\varrho,f(x)),
 \qquad
 X'_1=\frac{\min\{Z_1,n-Z_1\}}n,
\]
where $\beta \in \{0,\varrho\}$ is defined in \cref{eq:beta_def}.
Let $0<\varepsilon\le1/4$ and assume that
$
 \frac{\varrho}{nf(x)}\le\varepsilon.
$
Then the following statements hold.
\begin{enumerate}[(a)]
 \item
 Suppose $x,y\in(0,a)$, and define 
 \[
  \EE_\ell=
  \left\{
   X'_1>0,\quad
   \Delta(X'_1,f_\ell(y))\le\Delta(x,y)+4\varepsilon
  \right\}.
 \]
 Let $\EE_\ell'$ be the same event with $X'_1$ replaced by
 the unfolded update $Z_1/n$. Then
 \[
  \Pr_{x,\sigma}(\EE_\ell\cap\EE_\ell')
  \ge1-2\exp\left(-\varepsilon^2nf_\ell(x)/3\right).
 \]

 \item
 Suppose $x,y\in[a,b)$, and define
 \[
  \EE_m=
  \left\{
   X'_1>0,\quad
   \Delta(X'_1,f_m(y))\le2L\Delta(x,y)+4\varepsilon
  \right\}.
 \]
 Let $\EE_m'$ be the same event with $X'_1$ replaced by
 $Z_1/n$. Then
 \[
  \Pr_{x,\sigma}(\EE_m\cap\EE_m')
  \ge1-2\exp\left(-\varepsilon^2nf_m(x)/3\right).
 \]
\end{enumerate}
\end{lemma}
\begin{proof}
Couple $Z_1$ with $B\sim\Bin(n,f(x))$ using the same first
$n-\varrho$ Bernoulli trials. The remaining $\varrho$ trials in $B$
and the fixed source contribution $\beta$ differ by at
most $\varrho$, so $|Z_1-B|\le \varrho$ almost surely.
By the multiplicative Chernoff bounds, except with probability
at most $2\exp(-\varepsilon^2nf(x)/3)$,
\[
 \left|\frac{Z_1}n-f(x)\right|
 \le\frac{\varrho}{n}+\left|\frac Bn-f(x)\right|
 \le2\varepsilon f(x).
\]
Since $\varepsilon\le1/4$, the folding and logarithmic
estimates from the proof of \cref{lem:lower-step} give
positivity and
\[
 \Delta(X_1',f(x))\le4\varepsilon,\qquad
 \Delta(Z_1/n,f(x))\le4\varepsilon.
\]
The triangle inequality and \cref{lem:log_error_bound}
give both claims.
\end{proof}

The next result extends \cref{cor:lower-tracking} to the chain with sources. Along the lower branch, the absence of folding also ensures that
the sources' orientation remains unchanged.

\begin{lemma}[Multi-step tracking along the lower branch with sources]
\label{cor:source-lower-tracking}
Assume $8L\le k\le n^{o(1)}$ and
$\varrho\in\{0,\ldots,n-1\}$.
Let $d\ge1$ and $1\le s\le n/2$ be integers.
Let $y_0,\ldots,y_d$ satisfy
\[
 y_0=s/n,\qquad
 y_{t+1}=f_\ell(y_t)\quad(0\le t<d),
\]
and assume that $y_{d-1}\le3a/4$.
Let $0<\varepsilon\le1/10$ and suppose that
\[
 \varrho\le\frac{\varepsilon ks}{32}.
\]

Let $Z_{t+1}$ denote the number of agents holding the
time-$t$ minority opinion after the next update.
There is an absolute constant $C_0>0$ such that,
for every feasible initial configuration with minority
count $s$ and orientation $\sigma$, the auxiliary chain
with sources satisfies
\[
 \Pr_{s/n,\sigma}\!\left(
 \begin{array}{ll}
 X'_t>0,\quad \Delta(X'_t,y_t)\le\varepsilon
   & \text{for all }0\le t\le d,\\
 X'_t<a
   & \text{for all }0\le t<d,\\
 X'_t=Z_t/n < 1/2
   & \text{for all }1\le t\le d
 \end{array}
 \right)
 \ge1-4e^{-C_0\varepsilon^2ks}.
\]
\end{lemma}

On the event in \cref{cor:source-lower-tracking}, the orientation is
preserved: for $1\le t\le d$, we have $X'_{t-1}<a$ and $0<Z_t<n/2$, so
$\sigma'_t=\sigma'_{t-1}$ by \cref{eq:beta_def,eq:aux-source-update}.
Hence $\sigma'_t=\sigma$ for all $0\le t\le d$.

\begin{proof}
Let
\[
 \delta_t=\varepsilon2^{-t-3}\qquad(0\le t<d),
\]
as in the proof of \cref{cor:lower-tracking}.
Condition on a history such that the state at time $t$ satisfies $X'_t>0$ and
$\Delta(X'_t,y_t)\le\varepsilon$.
The same deterministic estimates give
\[
 X'_t<a,\qquad
 nf_\ell(X'_t)\ge\frac12s(k/2)^{t+1}.
\]
Consequently,
\[
 \frac{\varrho}{nf_\ell(X'_t)}
 \le\frac{4 \varrho}{ks}\left(\frac2k\right)^t
 \le\frac{\varepsilon}{8}\left(\frac2k\right)^t
 \le\delta_t.
\]
Thus \cref{lem:source-step} gives the same one-step
tracking bounds and conditional failure probabilities
as those used in the proof of \cref{cor:lower-tracking},
uniformly over the orientation.
The induction, absence-of-folding argument, and conditional
union bound in that proof therefore apply without changes.
\end{proof}

\subsection{Consensus on the Source Opinion}
\label{subsec:source-consensus}

The next lemma is the extension of \cref{thm:consensus} to sources.
\begin{lemma}[Consensus from $\HH$ with sources]
\label{lem:consensus-source}
Assume \cref{eq:source_cond}, and consider the actual chain
with $\varrho$ sources.
There is an absolute constant $C_1>0$ such that, for every
 initial state $(x,\sigma)\in\XX_\varrho$ with $x\in\HH$,
\[
 \Pr_{x,\sigma}\!\left(\tau_0>C_1D\right)\le5n^{-1/2}.
\]
\end{lemma}

\begin{proof}
Let $d$ be as in \cref{eq:ub_fractional}; by \cref{eq:d_D}, $d=\lfloor D\rfloor+1$. The case $x=0$ is immediate.
\proofsection{Reaching a small state.}The source bound gives
\[
 \frac{\varrho}{K}
 \le\frac{\ln k}{144\sqrt{k}\,L^{39/40}}=o(1),
 \qquad \frac{L}{K}\le L^{-1/20}=o(1).
\]
Thus $\varrho+L\le K$. Also $K=n^{o(1)}$, so $\varrho<n/2$.
If $x\le K/n$, we already have a small state.
Otherwise, $x\in I_\ast$.
Couple the next update with a source-free update using the
same random choices for the $n-\varrho$ non-source agents.
The unfolded counts, and hence the folded minority counts,
differ by at most $\varrho$.
Thus \cref{lem:central-small}(a) places the source
chain in
\[
 [0,(\varrho+L)/n]\subseteq[0,K/n]
\]
one round later, except with probability $n^{-\omega(1)}$.
Unless consensus has already occurred, we can therefore start
from a minority count between $1$ and $K$.

\proofsection{Tracking to the inner interval.}
An attempt consists of $d-1$ tracking steps followed by one
central update. Fix a starting minority count $1\le s\le K$
and put $\varepsilon=1/10$.
Repeat the deterministic estimates in the proof of
\cref{cor:central}, but now using \cref{cor:source-lower-tracking}
in place of \cref{cor:lower-tracking}.
The additional hypothesis of \cref{cor:source-lower-tracking} on the number of sources holds because, for $s\ge1$,
\[
 \frac{\varrho}{ks}
 \le\frac{\ln k}{144\sqrt{k}\,L^{81/40}}
 \le\frac{(21/10)\ln L}{144L^{123/40}}
 =o(L^{-2})\le\frac{\varepsilon}{32}.
\]
The second inequality uses that $u\mapsto\ln u/\sqrt u$ decreases
for $u>e^2$, and $k\ge L^{21/10}$.
Thus the auxiliary source chain reaches
$I_\ast^{\mathrm{in}}$ after $d-1$ steps without folding,
except with probability at most $4e^{-C_0\varepsilon^2ks}$.

By \cref{lem:source-comparison}, couple the actual and
auxiliary source chains, including their orientations,
until time $d-1$ or entry into $I_\ast$.
On the successful tracking event, all intermediate minority fractions
lie below $a$, so the comparison applies throughout tracking.
Consequently, the actual source chain reaches $I_\ast^{\mathrm{in}}$
while preserving the initial minority opinion, except with
probability at most
\[
 4e^{-C_0\varepsilon^2ks}+(d-1)n(3/4)^k
 =n^{-\omega(1)}.
\]

\proofsection{The central update.}
Once the source chain enters $I_\ast^{\mathrm{in}}$, couple
its next update with the source-free update using the same
random choices for all non-source agents.
By \cref{lem:central-small}(b), with probability at
least $1-2n^{-1/2}$, all non-source agents adopt the current
minority opinion.
On this event, consensus is reached if the sources currently
hold the minority opinion; otherwise, the next
state is $(\varrho/n,1)$.

Call an attempt \emph{successful} if both its tracking and
central-update events hold.
Two successful attempts suffice: if the first does not reach
consensus, the minority consists of the sources and has size
$\varrho\le K$.
Successful tracking in the second attempt keeps this
opinion in the minority throughout, including at the
final state in $I_\ast^{\mathrm{in}}$. The subsequent successful central update therefore reaches
consensus on the sources' opinion.

All estimates are uniform over starting configurations.
Including the possible initial entry step, a conditional
union bound therefore gives
\[
 \Pr_{x,\sigma}(\tau_0>1+2d)
 \le4n^{-1/2}+n^{-\omega(1)}
 \le5n^{-1/2}
\]
for sufficiently large $n$.
Since $d=O(D)$ by \cref{eq:d_D}, the claim follows.
\end{proof}

\begin{proof}[Proof of \cref{thm:intro:upper-bound} with sources]
By \cref{lem:hitting-source,lem:consensus-source}, the strong Markov property, and a union bound,  
there is an integer $T=O(DL)$ such
that, for all initial states $(x,\sigma)$,
\[
 \Pr_{x,\sigma}(\tau_0>T)
 \le n^{-1}+5n^{-1/2}
 \le6n^{-1/2}. \qedhere
\]
\end{proof}

\section{Lower Bounds} 
\label{sec:lowerBounds}

In \cref{sec:lb_without}, we obtain a nearly matching
lower bound without sources by constructing a deterministic
cycle and tracking it over many repetitions. This establishes \cref{pro:intro:lower-bound-ns}.
In \cref{sec:lb_with}, we show that an unfavorable
residue condition can cause consensus to require
$e^{\Omega(k)}$ rounds in the presence of a single source, proving \cref{prop:intro:negative-results}(a).
Finally, in \cref{sec:lb_very_small}, we use a simple argument to show that sample
sizes below a logarithmic threshold can lead to superpolynomial
consensus times even without sources, giving \cref{prop:intro:negative-results}(b).

\subsection{Lower Bound for Consensus without Sources}\label{sec:lb_without}


In this subsection, we prove \cref{pro:intro:lower-bound-ns}: we
construct a deterministic cycle of $f$ that avoids zero and $I_\ast$,
and show that the chain tracks it for $\Omega(L/\ln L)$ repetitions,
each of length $\Theta(L/\ln k)$.

We retain the assumptions that $n$ and $k$ are odd, but relax the sampling assumptions from \cref{eq:regime} to $k\ge8L=8\ln n$ and $k=n^{o(1)}$. We will not impose any residue condition.


A \textit{deterministic cycle} of length \(r\ge1\) consists of
distinct points \(y_0,\ldots,y_{r-1}\) satisfying
\(f(y_i)=y_{i+1}\) for \(0\le i<r\), where \(y_r=y_0\).

For this subsection, set
\begin{equation}\label{eq:depth}
 d=\left\lceil\frac{L}{\ln k}\right\rceil-1,
 \qquad j=\lfloor d/2\rfloor,
 \qquad \kappa=k^{j+1}.
\end{equation}
Since $\ln k=o(L)$, we have $d=\omega(1)$, and hence $j\ge1$
for sufficiently large $n$.
Moreover, $j+1=L/(2\ln k)+O(1)$, so
\[
 \kappa=k^{j+1}
 =\exp\left(\frac L2+O(\ln k)\right)
 =n^{1/2+o(1)}.
\]

We seek a cycle of length \(j+1\) comprising \(j\) lower-branch
transitions followed by one middle-branch transition.
Using \(f_\ell^j(x)=1-(1-x)^{k^j}\) and
\(f_m(x)=(1-x)^k\), its starting point \(z\in(0,1/2)\)
must satisfy
\begin{equation}\label{eq:fixed}
 z=f_m\bigl(f_\ell^j(z)\bigr)=f_{m} \left(  1-(1-z)^{k^j}   \right)=(1-z)^\kappa.
\end{equation}

\begin{lemma}[Properties of the Fixed Point]\label{lem:fixed_property}
For $n$ sufficiently large,
the equation in \cref{eq:fixed} has a unique solution $z \in (0,1/2)$, which satisfies 
\begin{equation}\label{eq:zsize}
 z \in \left[ \frac{\ln \kappa}{\kappa} - \frac{\ln \ln \kappa}{\kappa},  \frac{\ln \kappa}{\kappa} \right], \qquad
z=n^{-1/2+o(1)}.
\end{equation}
If $z_n \in \XX$ is a nearest point to $z$, then we have
\begin{equation}\label{eq:rounding}
 \left|\ln\frac{z_n}{z}\right|\le\frac{1}{nz}.
\end{equation}
\end{lemma}
\begin{proof}
    The function $u \mapsto (1-u)^\kappa - u$ is strictly decreasing, positive at $0$, and negative at $1/2$ for each $\kappa > 1$. Therefore, it has a unique zero $z \in (0,1/2)$.
Next, we will show that $z \in \left(\frac{\ln \kappa}{\kappa}- \frac{\ln \ln \kappa}{\kappa}, \frac{\ln \kappa}{\kappa}\right)$.

To prove that $z<\frac{\ln\kappa}{\kappa}$, it suffices to show that
$(1-u)^\kappa<u$ at $u=\frac{\ln\kappa}{\kappa}$.
Indeed, we have that, 
\[
 (1-u)^\kappa \le e^{-\kappa u}
 =\frac{1}{\kappa}
 <\frac{\ln\kappa}{\kappa}=u.
\]
To prove that $z>\frac{\ln\kappa}{\kappa}
-\frac{\ln\ln\kappa}{\kappa}$, it suffices to show that
$(1-u)^\kappa>u$ for
$u=\frac{\ln\kappa}{\kappa}-\frac{\ln\ln\kappa}{\kappa}$.
Using $\ln(1-y) \geq -y-y^2$ for $0 \leq y<1/2$,
\[
 (1-u)^\kappa
 \geq e^{-\kappa u-\kappa u^2}
 =\frac{\ln\kappa}{\kappa}
   e^{-\frac{(\ln\kappa-\ln\ln\kappa)^2}{\kappa}}
 \stackrel{(a)}{\geq} \frac{\ln\kappa}{\kappa}
   -\frac{\ln\kappa(\ln\kappa-\ln\ln\kappa)^2}{\kappa^2}
 >\frac{\ln\kappa}{\kappa}-\frac{\ln\ln\kappa}{\kappa} =u,
\]
where in $(a)$ we used $e^{-y} \geq 1-y$.
These bounds imply $z=(1+o(1))(\ln \kappa)/\kappa$.
Since $\kappa=n^{1/2+o(1)}$, this gives
$z=n^{-1/2+o(1)}$ and $nz=n^{1/2+o(1)}$.

Finally $z_n\ge z-1/(2n)>0$ implies
\[
 \left|\frac{z_n}{z}-1\right|\le\frac{1}{2nz} < \frac12.
\]
Using $|\ln(1+u)|\le2|u|$ for $|u|\le1/2$, we obtain
\begin{equation*}
 \left|\ln\frac{z_n}{z}\right|
 \le 2\left|\frac{z_n}{z}-1\right|
 \le\frac{1}{nz}. \qedhere
\end{equation*}
\end{proof}

The following lemma explicitly constructs a deterministic cycle of \(f\) and verifies that each point lies in the required branch.

\begin{lemma}[Deterministic cycle]\label{lem:det-cycle}
Let $z\in(0,1/2)$ be the unique solution of $z=(1-z)^\kappa$.
Then $f$ has a cycle $y_0=z,y_1,\ldots,y_j=w$ of length $j+1$
satisfying
\[
 f(y_i)=f_\ell(y_i)=y_{i+1}\quad(0\le i<j),
 \qquad
 f(w)=f_m(w)=z.
\]
Moreover,
\[
 y_0,\ldots,y_{j-1}\in[z,a/4]\subset(1/n,a),
 \qquad w\in(2a,3b/4).
\]
\end{lemma}
\begin{proof}[Proof of \cref{lem:det-cycle}]
Define a candidate sequence explicitly by
\[
 y_i=1-(1-z)^{k^i}\quad(0\le i\le j),
 \qquad w=y_j.
\]
This definition gives monotonicity,
\[
\frac{1}{n} < z=y_0<y_1<\cdots<y_j=w,
\]
and the lower bound of $\frac{1}{n}$ follows from \cref{lem:fixed_property}.
Taking the $k^2$-th and $k$-th roots of
$(1-z)^{k^{j+1}}=z$, respectively, gives
\[
 y_{j-1}=1-(1-z)^{k^{j-1}}=1-z^{1/k^2},
 \qquad
 w=y_j=1-(1-z)^{k^j}=1-z^{1/k}.
\]
For future use, we note that by \cref{eq:zsize},
\[
 \ln\left( \frac{1}{z} \right) = \left( \frac{1}{2} + o(1) \right) \cdot L.
\]

\proofsection{Lower Branch.} 
Using $1-e^{-u} \le u$, we have
\begin{equation}\label{eq:w_bound_one}
 y_{j-1}
 =1-\exp\!\left(-\frac{\ln(1/z)}{k^2}\right)
 \le\frac{\ln(1/z)}{k^2}
 =(1+o(1))\frac{L}{2k^2}
 \stackrel{(a)}{\le} (1+o(1)) \frac{1}{16k} \stackrel{(b)}{\le} \frac{a}{4},
 \end{equation}
 where in $(a)$ we used $k \geq 8L$ and in $(b)$ we used $a \geq \frac{1}{3k}$.
Hence $y_{j-1} \le a/4$, and monotonicity gives
$y_0,\ldots,y_{j-1}\in(1/n,a/4]$.

\proofsection{Middle Branch.} For the lower bound, we have
\[
\begin{aligned}
 w
 =1-\exp\!\left(-\frac{\ln(1/z)}k\right) \stackrel{(a)}{\ge} \frac{\ln(1/z)}k
       \left(1-\frac{\ln(1/z)}{2k}\right)
 \stackrel{(b)}{\ge}\left(\frac{15}{32}+o(1)\right)\frac Lk,
\end{aligned}
\]
where in $(a)$ we used $1-e^{-u} \geq u - \frac{u^2}{2}$;
in $(b)$ we used $\ln(1/z)=(1/2+o(1)) L$ and 
$\frac{\ln(1/z)}{2k} \le \frac{(1/2+o(1))L}{2k} \le \frac{1}{16}+o(1)$.
Since $a=O(1/k)$, it follows that $w > 2a$.

 For the upper bound, we have
\[
 b=1-e^{-L/k}
 \ge\frac Lk\left(1-\frac{L}{2k}\right)
 \ge\frac{3L}{4k},
\]
and using $1-e^{-u}\leq u$ gives,
\[
 w = 1 - \exp\left( -\frac{\ln(1/z)}{k} \right) 
 \le\frac{\ln(1/z)}k
 =\left(\frac12+o(1)\right)\frac Lk
 <\frac34b.
\]
Thus $2a<w<3b/4<b$, so $w$ lies in the middle branch.

The branch conditions now allow us to conclude that
\[
 f(y_i)=f_\ell(y_i)
 =1-(1-y_i)^k
 =y_{i+1},
 \qquad 0\le i<j,
\]
and
\[
 f(w)=f_m(w)
 =(1-w)^k
 =(1-z)^{k^{j+1}}
 =z.
\]
Since the points $y_0,\ldots,y_j$ are distinct, they form
a cycle of $f$ of length $j+1$.
\end{proof}


We are now ready to prove the lower bound. Set
\[
 \varepsilon=n^{-1/8},\qquad \delta=L^{-2},\qquad
 r_\star=\left\lfloor\frac{L}{64\ln L}\right\rfloor,\qquad
 T=r_\star(j+1),
\]
and put $y_{j+1}=y_0=z$. We track the chain through $r_\star$ repetitions of the deterministic
cycle, comprising $T$ rounds in total.

\begin{lemma}[Tracking the cycle]\label{cor:cycle-tracking}
For the auxiliary chain without sources started from $X'_0=z_n$, 
\[
 \Pr_{z_n}\!\left(
 X'_t>0,\quad
 \Delta\bigl(X'_t,y_{\,t\bmod(j+1)}\bigr)\le\delta
 \text{ for all }0\le t\le T
 \right)
 \ge1-n^{-\omega(1)}.
\]
\end{lemma}
\begin{proof} 
\proofsection{Applying the one-step estimates.}
Fix $i\in\{0,\ldots,j\}$ and $x\in\XX\setminus\{0\}$ satisfying
$\Delta(x,y_i)\le\delta$; also set $y_{j+1}=y_0=z$.

If $i<j$, the placement estimates in \cref{lem:det-cycle}
and $\delta=o(1)$ give
\[
 0<x\le e^\delta y_i
 \le e^\delta y_{j-1}
 \le e^\delta\frac a4<a.
\]
Thus $x$ and $y_i$ lie in the lower branch.

If $i=j$, then $y_i=w$ and the placement estimates in \cref{lem:det-cycle} give
\[
 0 < a<e^{-\delta}w
 \le x
 \le e^\delta w
 < b. 
\]
Thus $x$ and $y_j=w$ lie in the middle branch.
\cref{lem:log_error_bound} gives
\[
 \Delta(f(x),y_{i+1})
 \le
 \begin{cases}
\Delta(x,y_i),&i<j,\\
2L\,\Delta(x,w),&i=j.
 \end{cases}
\]
Since $\Delta(x,y_i)\le\delta$ and $z\le y_{i+1}\le w$,
\[
 e^{-2L\delta}z\le f(x)\le e^{2L\delta}w.
\]
Using $\delta=L^{-2}$ and $w<3b/4$, we obtain
\[
 \frac z2\le f(x)\le e^{2/L}w<b.
\]

Let $F(x)$ denote the next state of the auxiliary minority
chain started from $x$.
Applying \cref{lem:lower-step} gives
\begin{equation}\label{eq:step_error}
 F(x)>0, \qquad
 \Delta(F(x),y_{i+1})
 \le
 \begin{cases}
 \Delta(x,y_i)+4\varepsilon,&i<j,\\
 2L\,\Delta(x,y_j)+4\varepsilon,&i=j,
 \end{cases}
\end{equation}
except with conditional probability at most
\[
 2\exp\!\left(-\frac{\varepsilon^2nf(x)}3\right)
 \le2\exp\!\left(-\frac{\varepsilon^2nz}{6}\right)
 =n^{-\omega(1)},
\]
having used $f(x)\ge z/2$ and
$\varepsilon^2nz=n^{1/4+o(1)}$.
The bound holds uniformly over $0\le i\le j$ and all states $x$
satisfying $\Delta(x,y_i)\le\delta$.

\proofsection{Iterating around the cycle.}
Call a transition \textit{successful} if it satisfies
\cref{eq:step_error}. For $0\le r\le r_\star$, whenever $X'_{r(j+1)}>0$, put
\[
 \Delta_r=\Delta(X'_{r(j+1)},z).
\]
Along successful transitions, provided that all preceding
states remain in the prescribed neighborhood, the lower-branch
steps give
\[
 \Delta(X'_{r(j+1)+s},y_s)
 \le\Delta_r+4s\varepsilon,
 \qquad 0\le s\le j.
\]
Applying the final middle-branch step yields
\begin{equation}\label{eq:recurrence}
 \Delta_{r+1}
 \le2L(\Delta_r+4j\varepsilon)+4\varepsilon
 \le2L\bigl(\Delta_r+4(j+1)\varepsilon\bigr).
\end{equation}
The recursively defined upper bounds also dominate the
errors at all intermediate steps within each cycle. 
For any integer $0\le m\le T$, if the first $m$ transitions are
successful and their starting states satisfy the tracking conditions,
iterating \cref{eq:recurrence} gives
\begin{equation}\label{eq:allerrors}
 \max_{0\le t\le m}
 \Delta\bigl(X'_t,y_{\,t\bmod(j+1)}\bigr)
 \le(2L)^{r_\star}\bigl(\Delta_0+8(j+1)\varepsilon\bigr)
 =n^{-7/64+o(1)}
 =o(\delta),
\end{equation}
since \cref{eq:rounding} gives
$\Delta_0\le1/(nz)=n^{-1/2+o(1)}$, while
$(2L)^{r_{\star}}=n^{1/64+o(1)}$ and $j+1=O(L)$.

Apply these estimates up to the first time the chain reaches zero or satisfies $\Delta(X'_t,y_{\,t\bmod(j+1)})>\delta$. Such an exit requires a failed transition: successful transitions
preserve positivity, while \cref{eq:allerrors}, applied up to
that time, rules out an error exceeding $\delta$.
A conditional union bound over the $T=O(L^2)$ transitions therefore
bounds the exit probability by
\[
 2T\exp\!\left(-\frac{\varepsilon^2nz}{6}\right)
 =n^{-\omega(1)}. \qedhere
\] 
\end{proof}

\begin{proof}[Proof of \cref{pro:intro:lower-bound-ns}]
On the event in \cref{cor:cycle-tracking},
\[
 0<X'_t\le e^\delta w<b
 \qquad(0\le t\le T).
\]
In particular, the auxiliary chain avoids consensus
throughout this interval.

By \cref{lem:comparison},
couple the actual and auxiliary chains, both started from $z_n$,
up to time $T$, their first disagreement, or the first time
either chain leaves $(0,b)$, whichever occurs first.
The probability of a disagreement at or before this
stopping time is at most
\[
 Tn(3/4)^k
 =\exp\!\left(L-k\ln(4/3)+\ln T\right)
 = o(1/n),
\]
using $k\ge 8L$ and
$T=O(L^2)$.
Combining this estimate with the auxiliary tracking bound gives
\[
\begin{aligned}
 \Pr_{z_n}\!\left(
 0<X_t<b\text{ for all }0\le t\le T
 \right)
 &\ge
 1-2T n^{-\omega(1)}
   -Tn(3/4)^k\\
 &\ge1-n^{-(8\ln(4/3)-1)+o(1)} \ge1-o(n^{-1}).
\end{aligned}
\]
Further,
\begin{align*}
    T & = r_\star (j+1) 
      \geq \left( \frac{L}{128 \ln L} \right) \cdot \left( \frac{L}{2 \ln k} - O(1) \right) \geq \frac{L^2}{512 \ln k \ln L},
\end{align*}
where we used
$j+1=d/2+O(1)=L/(2\ln k)+O(1)$ and $\ln k=o(L)$. This completes the proof of the lower bound.
\end{proof}

\subsection{Slow Consensus for One Source}\label{sec:lb_with}

In this subsection, we prove \cref{prop:intro:negative-results}(a):
under an unfavorable residue condition, a single source needs
$e^{\Omega(k)}$ rounds to reach consensus w.h.p.

As in the previous subsection, assume $k$ is odd and
$
 k\ge8L
$
and $k=n^{o(1)}$.
Consider the chain with one source, initially the only
agent holding its opinion. Let $N_t$ denote the number of
agents holding the source opinion at time $t$, so $N_0=1$.
In terms of the state $(X_t,\sigma_t)$, we have $N_t=nX_t$
when $\sigma_t=1$, and $N_t=n(1-X_t)$ otherwise. The consensus time satisfies
\[
 \tau_{0}=\inf\{t\ge0:N_t=n\}.
\]
We write $\Pr_1(\cdot)$ for probabilities when the chain
starts from the configuration $N_0=1$.
We recall the following residue condition from \cref{prop:intro:negative-results}:
\begin{equation}\label{eq:source-slow-placement}
 \ln5\le\frac{k^{d}}n\le\ln7
 \qquad\text{for some integer }d\ge2.
\end{equation}
Here $d\ge2$ is automatic for large $n$, since $k=n^{o(1)}$ forces $d=\omega(1)$.
For an illustration on the significance of this residue condition,
\cref{fig:consensus-large-n-small-k} presents some experimental results on the consensus time for values of $k$ within and outside the residue condition in \cref{eq:source-slow-placement}. Furthermore, \cref{fig:placement}
illustrates the typical behavior of this process starting from $N_0=1$ under this ``unfavorable'' residue condition,
and contrasts this to the typical behavior under the ``favorable'' residue condition in \cref{eq:ub_fractional}.

\begin{lemma}\label{lem:some-k}
Assume $k\ge8L$ and $\ln k=o(\sqrt L)$. Then there exists an odd integer
$\tilde{k}\in[k,2k]$ such that 
\[
 \ln5\le\frac{\tilde{k}^{d}}n\le\ln7, \quad \text{for some $d \in \mathbb{N}$}.
\]
In particular, $\tilde k$ satisfies all conditions in \cref{eq:lb_condition}.
\end{lemma}

\begin{proof}
Put $j=\lfloor L/\ln k\rfloor$ and $x=(n\ln6)^{1/j}$.
Then $j\ge2$ and
\[
 0<\ln\frac{x}{k}
 =\frac{L+\ln\ln6-j\ln k}{j}
 \le\frac{\ln k+\ln\ln6}{j}
 =O\!\left(\frac{(\ln k)^2}{L}\right)=o(1),
\]
and so $x \in[k, (1+o(1)) k]$.
Let $\tilde{k}$ be the least odd integer at least $x$.
Since $x\le\tilde{k}<x+2$, we have $\tilde{k}\in[k,2k]$
for sufficiently large $n$. Moreover,
\[
 \frac{\tilde{k}^{j}}n
 =\frac{x^j}{n} \cdot \left(1 + \frac{\tilde{k}-x}{x} \right)^j
 =\ln6\,\exp\!\left(O\!\left(\frac jk\right)\right)
 =\ln6\,(1+o(1)),
\]
because $j/k\le L/(k\ln k)\le1/(8\ln k)=o(1)$.
Thus the desired inequalities hold with $d=j\ge2$.
Finally, $\tilde k\ge k\ge8L$ and $\ln\tilde k\le\ln k+\ln2=o(\sqrt L)$.
\end{proof}


Initially, only the source holds the source opinion, which
is therefore the minority opinion. We show that, with high
probability, this opinion remains the minority throughout
$d-1$ lower-branch steps. The next, middle-branch step makes
the opposite opinion the minority. In the final update,
all non-source agents adopt that opposite opinion, leaving
the source alone and making the source opinion the minority
again.

\begin{lemma}[Return to the initial configuration]
\label{lem:source-reset-block}
Under \cref{eq:source-slow-placement}, starting from $N_0=1$,
\[
 \Pr_1\!\left(N_{d+1}=1\right)
 \ge 1-e^{-C_3 k}
\]
for a constant $C_3>0$ and all sufficiently large $n$.
\end{lemma}

\begin{proof}
Throughout, take $n$ sufficiently large.

\proofsection{Reference trajectory.}
Put
\[
 \theta=\frac{k^{d}}n,\qquad
 y_t=1-(1-1/n)^{k^t}\quad(0\le t\le d-1),
 \qquad w=y_{d-1}.
\]
The placement condition gives $\ln5\le\theta\le\ln7$ and
\[
 d=\frac{L+\ln\theta}{\ln k},\qquad
 y_{d-2}=(1+o(1))\frac{\theta}{k^2},
 \qquad
 w=(1+o(1))\frac{\theta}{k}.
\]
Fix $\delta=1/100$.
By \cref{eq:estimates_a_b_c},
\[
 a=(1+o(1))\frac{\ln2}{k},
 \qquad
 b = 1-e^{-L/k} \geq \frac{L}{2k},
\]
where we have used $1-e^{-u} \geq u/2$ for $0 \leq u \leq 1$, and $L/k \leq 1/8$.
Since $\theta=O(1)$ and the reference trajectory is increasing,
\[
 e^\delta y_t\le e^\delta y_{d-2}=o(a)
 \qquad(t<d-1).
\]
Moreover,
\[
 \frac{e^{-\delta}w}{a}
 =(1+o(1))\frac{e^{-\delta}\theta}{\ln2}
 \ge(1+o(1))\frac{e^{-\delta}\ln5}{\ln2}>1,
 \qquad
 \frac{e^\delta w}{b}
 \le(1+o(1))\frac{2e^\delta\ln7}{L}=o(1).
\]
Consequently,
\[
 e^\delta y_t<a\quad(t<d-1),
 \qquad
 [e^{-\delta}w,e^\delta w]\subseteq(a,b).
\]
In particular, $y_0=1/n$ and
$y_{t+1}=f_\ell(y_t)$ for $0\le t<d-1$.

Define the fixed reset interval
\[
 J_{\mathrm{reset}}=\left[\frac18,\frac14\right].
\]
By \cref{rem:b_less_than_c}, $b\le1/8$ and $c\ge1/4$, so
\[
 \left(\frac18,\frac14\right)\subseteq I_\ast.
\]

\proofsection{Lower-branch tracking.}
Let $A$ be the opinion of the source and $B$ the other opinion.
Let $N'_t$ count the $A$-agents in the auxiliary source chain,
started at $N'_0=1$.
Since $y_{d-2}\le3a/4$ and $1\le\delta k/32$,
\cref{cor:source-lower-tracking} applies with $\varrho=s=1$, $d-1$ in place of $d$, and error tolerance $\delta$.
Define the tracking event
\[
 \mathcal{E}_{\ell}
 :=
 \left\{
 e^{-\delta}y_t\le \frac{N'_t}{n}\le e^\delta y_t
 \text{ for all }0\le t\le d-1
 \right\}.
\]
On the joint tracking and no-folding event supplied by
\cref{cor:source-lower-tracking}, the source opinion remains
the minority throughout these $d-1$ steps. Hence
$N'_t/n=X'_t$ for $0\le t\le d-1$, and therefore
\[
 \Pr(\mathcal E_\ell)\ge1-4e^{-C_0\delta^2k}.
\]
On $\mathcal{E}_{\ell}$, the reference-trajectory bounds imply
\[
 0<\frac{N'_t}{n}<b\le\frac18
 \qquad(0\le t\le d-1),
\]
so $A$ remains the minority and consensus is avoided
through time $d-1$. In particular, on $\mathcal{E}_{\ell}$,
\[
 N'_{d-1}/n\in[e^{-\delta}w,e^\delta w]\subseteq(a,b).
\]

\proofsection{The middle step.}
Uniformly for $\Delta(x,w)\le\delta$, we have $x=O(1/k)$ and
\[
 -\ln f_m(x)
 =-k\ln(1-x)
 =kx+o(1)
 =\theta\frac{x}{w}+o(1).
\]
Since $\theta\le\ln7$ and $\delta=1/100$, it follows that
\[
 |\ln f_m(x)+\theta|
= \left| \theta \cdot \Bigl(1-\frac{x}{w}\Bigr) +o(1) \right|
 \stackrel{(a)}{\le} (\ln7)(e^\delta-1)+o(1)
 \le3\delta,
\]
where in $(a)$ we used that $\Delta(x,w) \leq \delta$ implies $|1-\frac{x}{w}| \leq \max\{1-e^{-\delta},e^{\delta}-1\} = e^{\delta}-1$.

Condition on any history through time $d-1$ for which
$\mathcal{E}_{\ell}$ occurs, and put $x=N'_{d-1}/n$.
Apply the middle-branch statement of \cref{lem:source-step},
with both reference and current state equal to $x$,
$\varrho=1$, $\beta=0$, and $\varepsilon=\delta/8$.
Here the unfolded count is the number of $B$-agents.
The condition
\[
 \frac{1}{nf_m(x)}\le\varepsilon
\]
holds because $f_m(x)$ is bounded away from zero uniformly
over the possible values of $x$.

Writing $U=(n-N'_{d})/n$, the unfolded conclusion gives,
except with conditional probability at most
$2\exp(-\varepsilon^2nf_m(x)/3)\le2e^{-C_2n}$ for a constant $C_2>0$
depending only on $\delta$ (since $f_m(x)\ge e^{-\theta-3\delta}\ge e^{-3\delta}/7$),
\[
 \Delta(U,e^{-\theta})
 \le\Delta(U,f_m(x))+
 \Delta(f_m(x),e^{-\theta})
 =\Delta(U,f_m(x))+
 |\ln f_m(x)+\theta|
 \le4\varepsilon+3\delta
 =\frac72\delta.
\]
Define the middle-step event
\[
 \mathcal{E}_m
 :=
 \left\{
 e^{-\theta-7\delta/2}\le U\le e^{-\theta+7\delta/2}
 \right\}.
\]
Since the preceding bound is uniform over histories in
$\mathcal{E}_{\ell}$,
\[
\Pr(\mathcal{E}_m^c\mid\mathcal{E}_{\ell})
 \le 2e^{-C_2n}.
\]
On $\mathcal{E}_m$,
\[
 U\in
 \left[\frac{e^{-7\delta/2}}7,
       \frac{e^{7\delta/2}}5\right]
 \subseteq
 \left(\frac18,\frac14\right)
 \subseteq J_{\mathrm{reset}}.
\]
In particular, $B$ is now the minority opinion, with density
in $J_{\mathrm{reset}}$.

\proofsection{Transfer and reset.}
By \cref{lem:source-comparison}, couple the actual and auxiliary
source chains step by step for $t=0,\ldots,d-1$, while they agree
and their common $A$-density at time $t$ lies in $(0,b)$.
This includes the transition whose output first leaves $(0,b)$.
The probability of a disagreement is at most
\[
 d n(3/4)^k.
\]
On $\mathcal{E}_{\ell}$, the auxiliary $A$-density lies in $(0,b)$
at every input time $t=0,\ldots,d-1$.
On $\mathcal{E}_{\ell} \cap\mathcal{E}_m$ and the event of no coupling
disagreement, the actual chain has minority opinion $B$
with density $u\in(1/8,1/4)\subseteq J_{\mathrm{reset}}$.
The source retains opinion $A$ and therefore belongs to
the majority at time $d$.
The binomial Chernoff bound \cref{lem:binomial-chernoff} gives
\[
 q(u)
 \le\bigl(4u(1-u) \bigr)^{k/2} \leq
 \bigl(\sqrt{3}/2 \bigr)^k \leq \left(7/8\right)^k.
\]
Consequently, the probability that a non-source agent fails
to adopt $B$ is at most
\[
 1-p(u)
 \le(1-u)^k+q(u)
 \le\left(7/8\right)^k+
      \left(7/8\right)^k
 =2\left(7/8\right)^k.
\]
By a union bound, all non-source agents adopt $B$, leaving
$N_{d+1}=1$, except with conditional probability at most
$2n(7/8)^k$.

The total failure probability is therefore at most
\[
 4e^{-C_0\delta^2k}
 +2e^{-C_2n}
 +d \,n(3/4)^k
 +2n(7/8)^k.
\]
Since $\delta$ is fixed, $d=O(L/\ln k)$,
$k=o(n)$, and
$L=\ln n\le k/8$, while
\[
 \ln(8/7)>\frac18,
 \qquad
 \ln(4/3)>\frac18,
\]
this sum is at most $e^{-C_3k}$ for some constant $C_3>0$.
Every successful block avoids consensus and returns to the
configuration in which the source is the only $A$-agent.
\end{proof}

We can now prove \cref{prop:intro:negative-results}(a), i.e., the lower bound in the case of a single source.
\begin{proof}[Proof of \cref{prop:intro:negative-results}(a)]
We use only $k\ge8L$, $k=n^{o(1)}$, and \cref{eq:source-slow-placement};
the condition $\ln k=o(\sqrt L)$ enters only through \cref{lem:some-k},
which shows that every interval $[k,2k]$ with $k\ge8L$ and $\ln k = o(\sqrt{L})$ contains such a value.
Put $T=d+1$ and $\zeta=e^{-C_3k}$, where $C_3 > 0$ is the constant from \cref{lem:source-reset-block}.
Since $N=n$ is absorbing, returning to $N=1$ at the end
of a block implies that consensus was not reached
during that block.
By \cref{lem:source-reset-block} and the Markov property,
\[
 \Pr_1(\tau_0 >rT)\ge(1-\zeta)^r
 \qquad(r\ge1),
\]
since each successful block returns to the same configuration.
The same block argument gives
\[
 \Pr_1\!\left(\tau_0 \le e^{C_3k/2}\right)
 \le
 \left\lceil\frac{e^{C_3k/2}}T\right\rceil\zeta
 \le2e^{-C_3k/2}.
\]

\end{proof}


\subsection{Slow Consensus for Very Small Samples}\label{sec:lb_very_small}

In this subsection, we prove \cref{prop:intro:negative-results}(b):
for $17\le k\le(1-\varepsilon)\log_{5/4}n$, some source-free
initial configurations need $\exp(\Omega(n^\varepsilon/k))$ rounds
to reach consensus w.h.p.

Here we drop the standing assumption $k\ge8L$ and consider
the actual source-free chain.
Recall that, in the source-free chain, for $k\ge8L$ the interval
$I_\ast=[b,c]$ contains a constant fraction of all states
(see \cref{eq:estimates_a_b_c}), from each of which consensus is reached
with constant probability in one step.
We now contrast this with sample sizes
$17\le k\le(1-\varepsilon)\log_{5/4}n$, for a fixed
$\varepsilon\in(0,1)$.
In this regime, $b>c$ for sufficiently large $n$,\footnote{This follows
from elementary estimates similar to those used in this work; since the
claim is not used later, we omit the proof.}
so the central interval $I_\ast$ is empty.


\begin{lemma}[Slow consensus for small sample sizes]
\label{lem:small-k-lower-bound}
Let $k$ be an odd integer satisfying
\[
17\le k\le(1-\varepsilon)\log_{5/4}n,
\]
where $\varepsilon\in(0,1)$ is a constant.
For the actual source-free minority chain, there are initial configurations such that the consensus time is at least
$\exp(\Omega(n^\varepsilon/k))$ with probability
$1-\exp(-\Omega(n^\varepsilon/k))$.
Further, if $k=\omega(1)$, then this lower bound holds for a
$1-o(1)$ fraction of the initial states in $\XX$.
\end{lemma}
Here, $\log_{5/4}n=(\ln n)/\ln(5/4)\approx4.48\ln n$.
\begin{proof}
Let $k\ge17$ be odd, and put
\[
 \alpha_k=\frac{(4/5)^k}{2(k+1)}.
\]
We have
\[
 0<\alpha_k
 \le\frac1{2(k+1)}
 \le\frac1{36}
 <\frac12-e^{-1}<\frac12.
\]
To identify a hard-to-escape set of states, we first establish that
\begin{equation}\label{eq:small-k-parameter-bound}
 \min\{p(x),1-p(x)\}\ge\alpha_k
 \qquad(\alpha_k/4\le x\le1/2).
\end{equation}

\proofsection{Lower Bounding $1-p(x)$.}
Recall that
\[
 1-p(x)=(1-x)^k+q(x)-x^k.
\]
If $0\le x\le1/5$, then using $q(x)\ge x^k$ (which holds for any $0 \leq x \leq 1/2$) gives
\[
 1-p(x)\ge(1-x)^k\ge(4/5)^k\ge\alpha_k.
\]
If $1/5\le x\le1/2$, put $h=(k+1)/2$.
The probability of exactly $h$ minority samples is increasing
in $x$ on this interval, since $h/k>1/2$.
Moreover, $h<k$, so
\begin{align*}
 1-p(x)
 &\ge q(x)-x^k\\
 &\ge\binom{k}{h}x^h(1-x)^{k-h}\\
 &\ge\binom{k}{h}(1/5)^h(4/5)^{k-h}\\
 &=\frac12\binom{k}{h}(2/5)^k\\
 &\ge\frac{(4/5)^k}{2(k+1)}
 =\alpha_k,
\end{align*}
where the last inequality uses $\binom{k}{h}\ge2^k/(k+1)$,
since this is a largest binomial coefficient.

\proofsection{Lower Bounding $p(x)$.}
For $\alpha_k/4\le x\le1/k$, the event of sampling exactly
one minority agent gives
\[
 p(x)\ge kx(1-x)^{k-1}.
\]
Since
\[
 (1-x)^{k-1}\ge(1-1/k)^{k-1}\ge e^{-1}>\frac14,
\]
we obtain
\[
 p(x)\ge\frac{kx}{4}
 \ge\frac{k\alpha_k}{16}
 \ge\alpha_k.
\]
For $1/k\le x\le1/2$, symmetry and stochastic monotonicity
of the binomial distribution give
\[
 \Pr\!\left(\Bin(k,x)\le\frac{k-1}{2}\right)\ge\frac12.
\]
Also, $(1-x)^k\le e^{-kx}\le e^{-1}$, and therefore
\[
 p(x)
 \ge\Pr\!\left(\Bin(k,x)\le\frac{k-1}{2}\right)-(1-x)^k
 \ge\frac12-e^{-1}
 \ge\alpha_k.
\]
This proves \cref{eq:small-k-parameter-bound}.

\proofsection{Staying away from consensus.}
Conditional on $X_t=x\ge\alpha_k/4$, write
\[
 Z\sim\Bin(n,p(x)),\qquad
 X_{t+1}=\frac{\min\{Z,n-Z\}}n.
\]
Both $Z$ and $n-Z$ have conditional mean at least $n\alpha_k$.
For either variable $Y \in \{Z,n-Z\}$, writing $\mu$ for its conditional mean,
the multiplicative Chernoff bound in \cref{lem:multiplicative-chernoff} gives
\[
 \Pr(Y<n\alpha_k/4)
 \le\Pr(Y<\mu/4)
 \le e^{-9\mu/32}
 \le e^{-n\alpha_k/4}.
\]
Consequently, uniformly over $x\in\XX$ with $x\ge\alpha_k/4$,
\[
 \Pr_x(X_1<\alpha_k/4)
 \le2e^{-n\alpha_k/4}.
\]
Fix an initial state $x\in\XX$ with $x\ge\alpha_k/4$, and let
$
 \tau=\inf\{s\ge0:X_s<\alpha_k/4\}.
$
A conditional union bound up to the first exit yields
\[
 \Pr_x(\tau \le t)
 \le2t\exp(-n\alpha_k/4)
 \qquad(t\in\mathbb Z_{\ge0}).
\]
Since consensus requires leaving $[\alpha_k/4,1/2]\cap\XX$,
we have $\tau \le\tau_0$, and hence the same bound holds for
$\Pr_x(\tau_0\le t)$. Finally, if $k\le(1-\varepsilon)\log_{5/4}n$, then
\[
 \frac{n\alpha_k}{4}
 =\frac{n(4/5)^k}{8(k+1)}
 \ge\frac{n^\varepsilon}{8(k+1)}.
\]
Taking
$
 t=\left\lfloor
 \exp\!\left(\frac{n^\varepsilon}{16(k+1)}\right)
 \right\rfloor
$
therefore gives
\[
 \Pr_x(\tau \le t)
 \le2\exp\!\left(-\frac{n^\varepsilon}{16(k+1)}\right).
\]
If $k=\omega(1)$, then $\alpha_k=o(1)$, so the above bound holds for a
$1-o(1)$ fraction of all states.
\end{proof}

\begin{proof}[Proof of \cref{prop:intro:negative-results}](b)
This follows directly from
\cref{lem:small-k-lower-bound}, since $k=O(\ln n)$ gives
$\exp(-\Omega(n^\varepsilon/k))=n^{-\omega(1)}$.
\end{proof}


\section*{AI Methodology Statement}
\addcontentsline{toc}{section}{AI Methodology Statement}

We used OpenAI ChatGPT (GTP6-Astra and GPT6.1-Sol) for mathematical and editorial assistance, as follows:
\begin{itemize}
    \item 
    Sections 4–5: refining and simplifying the weight construction, checking weighted transition estimates, and enlarging the admissible range of sample sizes.
    \item
    Sections 6–8 and Section 9: checking and presentation of tracking, coupling and deterministic-cycle arguments.

    \item Throughout the manuscript: assisting with exposition, organization, LaTeX, and figure preparation.
\end{itemize}
The authors take full responsibility for the mathematical claims, proofs and final presentation.




\bibliographystyle{plainurl}
\bibliography{bibliography}

@misc{petraSTOC2027,
  title        = {Fast Minority Dynamics with {$\Theta(\log^2 n)$}-Size Samples},
  author       = {Berenbrink, Petra and Giriyan, Dhanush Ramadas and G{\"o}tte, Thorsten and Richa, Andr{\'e}a W.},
  year         = {2027},
  howpublished = {Submission to the 59th ACM Symposium on Theory of Computing (STOC 2027)},
  note         = {Submission \#1281},
  url          = {https://github.com/sigact-stoc/stoc2027/releases/download/papers-2/1281.pdf}
}

@article{Chazelle12,
  author       = {Bernard Chazelle},
  title        = {Natural algorithms and influence systems},
  journal      = {Commun. {ACM}},
  volume       = {55},
  number       = {12},
  pages        = {101--110},
  year         = {2012},
  xurl          = {https://doi.org/10.1145/2380656.2380679},
  doi          = {10.1145/2380656.2380679},
  bibsource    = {dblp computer science bibliography, https://dblp.org}
}

@inproceedings{GhaffariL18,
  author       = {Mohsen Ghaffari and
                  Johannes Lengler},
  xeditor       = {Calvin Newport and
                  Idit Keidar},
  title        = {Nearly-Tight Analysis for 2-Choice and 3-Majority Consensus Dynamics},
  booktitle    = {Proc.\ {ACM} Symposium on Principles of Distributed
                  Computing, {PODC}},
  pages        = {305--313},
  xpublisher    = {{ACM}},
  year         = {2018},
  xurl          = {https://dl.acm.org/citation.cfm?id=3212738},
  bibsource    = {dblp computer science bibliography, https://dblp.org}
}

@inproceedings{FuggerNR24,
  author       = {Matthias F{\"{u}}gger and
                  Thomas Nowak and
                  Joel Rybicki},
  xeditor       = {Ran Gelles and
                  Dennis Olivetti and
                  Petr Kuznetsov},
  title        = {Majority Consensus Thresholds in Competitive {Lotka-Volterra} Populations},
  booktitle    = {Proc.\ {ACM} Symposium on Principles of Distributed
                  Computing, {PODC}},
  pages        = {76--86},
  xpublisher    = {{ACM}},
  year         = {2024},
  xurl          = {https://doi.org/10.1145/3662158.3662823},
  doi          = {10.1145/3662158.3662823},
  bibsource    = {dblp computer science bibliography, https://dblp.org}
}

@article{BerenbrinkEFKKR21,
  author       = {Petra Berenbrink and
                  Robert Els{\"{a}}sser and
                  Tom Friedetzky and
                  Dominik Kaaser and
                  Peter Kling and
                  Tomasz Radzik},
  title        = {Time-space trade-offs in population protocols for the majority problem},
  journal      = {Distributed Comput.},
  volume       = {34},
  number       = {2},
  pages        = {91--111},
  year         = {2021},
  xurl          = {https://doi.org/10.1007/s00446-020-00385-0},
  doi          = {10.1007/S00446-020-00385-0},
  bibsource    = {dblp computer science bibliography, https://dblp.org}
}

@inproceedings{AlistarhAG18,
  author       = {Dan Alistarh and
                  James Aspnes and
                  Rati Gelashvili},
  xeditor       = {Artur Czumaj},
  title        = {Space-Optimal Majority in Population Protocols},
  booktitle    = {Proc.\ {ACM-SIAM} Symposium on Discrete
                  Algorithms, {SODA}},
  pages        = {2221--2239},
  xpublisher    = {{SIAM}},
  year         = {2018},
  xurl          = {https://doi.org/10.1137/1.9781611975031.144},
  doi          = {10.1137/1.9781611975031.144},
  bibsource    = {dblp computer science bibliography, https://dblp.org}
}

@article{BerenbrinkBH24,
  author       = {Petra Berenbrink and
                  Felix Biermeier and
                  Christopher Hahn},
  title        = {Undecided State Dynamics with Stubborn Agents},
  journal      = {CoRR},
  volume       = {abs/2406.07335},
  year         = {2024},
  xurl          = {https://doi.org/10.48550/arXiv.2406.07335},
  doi          = {10.48550/ARXIV.2406.07335},
  eprinttype   = {arXiv},
  xeprint       = {2406.07335},
  bibsource    = {dblp computer science bibliography, https://dblp.org}
}

@article{BP26,
      title={Limit Laws for Consensus Protocols on the Complete Graph}, 
      author={Julian Becker and Konstantinos Panagiotou},
      journal      = {CoRR},
      volume       = {abs/2605.19131},
      year={2026},
      eprinttype   = {arXiv},
      xeprint={2605.19131},
      doi={10.48550/arXiv.2605.19131}, 
}

@inproceedings{AmirAL20,
  author       = {Talley Amir and
                  James Aspnes and
                  John Lazarsfeld},
  xeditor       = {Quentin Bramas and
                  Rotem Oshman and
                  Paolo Romano},
  title        = {Approximate Majority with Catalytic Inputs},
  booktitle    = {Proc.\ International Conference on Principles of Distributed Systems,
                  {OPODIS}},
  xseries       = {LIPIcs},
  xvolume       = {184},
  pages        = {19:1--19:16},
  xpublisher    = {Schloss Dagstuhl - Leibniz-Zentrum f{\"{u}}r Informatik},
  year         = {2020},
  xurl          = {https://doi.org/10.4230/LIPIcs.OPODIS.2020.19},
  doi          = {10.4230/LIPICS.OPODIS.2020.19},
  bibsource    = {dblp computer science bibliography, https://dblp.org}
}

@inproceedings{Alistarh0U21,
  author       = {Dan Alistarh and
                  Martin T{\"{o}}pfer and
                  Przemyslaw Uznanski},
  xeditor       = {Avery Miller and
                  Keren Censor{-}Hillel and
                  Janne H. Korhonen},
  title        = {Comparison Dynamics in Population Protocols},
  booktitle    = {Proc.\ {ACM} Symposium on Principles of Distributed Computing,
  PODC},
  pages        = {55--65},
  xpublisher    = {{ACM}},
  year         = {2021},
  xurl          = {https://doi.org/10.1145/3465084.3467915},
  doi          = {10.1145/3465084.3467915},
  bibsource    = {dblp computer science bibliography, https://dblp.org}
}

@article{Yildiz13,
author = {Yildiz, Ercan and Ozdaglar, Asuman and Acemoglu, Daron and Saberi, Amin and Scaglione, Anna},
title = {Binary Opinion Dynamics with Stubborn Agents},
year = {2013},
issue_date = {December 2013},
xpublisher = {Association for Computing Machinery},
xaddress = {New York, NY, USA},
volume = {1},
number = {4},
issn = {2167-8375},
xurl = {https://doi.org/10.1145/2538508},
doi = {10.1145/2538508},
journal = {ACM Trans. Econ. Comput.},
xmonth = dec,
articleno = {19},
numpages = {30}
}

@article{Razin2013,
  author  = {Razin, Nitzan and Eckmann, Jean-Pierre and Feinerman, Ofer},
  title   = {Desert ants achieve reliable recruitment across noisy interactions},
  journal = {Journal of The Royal Society Interface},
  year    = {2013},
  volume  = {10},
  number  = {82},
  pages   = {20130079},
  doi     = {10.1098/rsif.2013.0079}
}

@article{Franks2002InformationFlow,
  author  = {Franks, Nigel R. and Pratt, Stephen C. and Mallon, Eamonn B. and Britton, Nicholas F. and Sumpter, David J. T.},
  title   = {Information flow, opinion polling and collective intelligence in house--hunting social insects},
  journal = {Philosophical Transactions of the Royal Society of London. Series B: Biological Sciences},
  year    = {2002},
  volume  = {357},
  number  = {1427},
  pages   = {1567--1583},
  doi     = {10.1098/rstb.2002.1066}
}

@article{VICSEK201271,
title = {Collective motion},
journal = {Physics Reports},
volume = {517},
number = {3},
pages = {71-140},
year = {2012},
xnote = {Collective motion},
issn = {0370-1573},
doi = {https://doi.org/10.1016/j.physrep.2012.03.004},
xurl = {https://www.sciencedirect.com/science/article/pii/S0370157312000968},
author = {Tamás Vicsek and Anna Zafeiris},
}

@article{BEJSP04,
author = {David Aldous},
title = {{Interacting particle systems as stochastic social dynamics}},
volume = {19},
journal = {Bernoulli},
number = {4},
xpublisher = {Bernoulli Society for Mathematical Statistics and Probability},
pages = {1122 -- 1149},
xkeywords = {Epidemic, Interacting particle system, Markov chain, Social network, voter model},
year = {2013},
doi = {10.3150/12-BEJSP04},
xURL = {https://doi.org/10.3150/12-BEJSP04}
}

@inproceedings{CooperMRSS26,
  author       = {Colin Cooper and
                  Frederik Mallmann{-}Trenn and
                  Tomasz Radzik and
                  Nobutaka Shimizu and
                  Takeharu Shiraga},
  xeditor       = {Dennis Olivetti and
                  Eric Ruppert and
                  Sean Ovens},
  title        = {Undecided State Dynamics with Many Opinions},
  booktitle    = {Proc.\ {ACM} Symposium on Principles of Distributed Computing,
                  {PODC}},
  pages        = {77--87},
  xpublisher    = {{ACM}},
  year         = {2026},
  xurl          = {https://doi.org/10.1145/3796701.3815920},
  doi          = {10.1145/3796701.3815920},
  bibsource    = {dblp computer science bibliography, https://dblp.org}
}

@article{AngluinAE08,
  author       = {Dana Angluin and
                  James Aspnes and
                  David Eisenstat},
  title        = {A simple population protocol for fast robust approximate majority},
  journal      = {Distributed Comput.},
  volume       = {21},
  number       = {2},
  pages        = {87--102},
  year         = {2008},
  xurl          = {https://doi.org/10.1007/s00446-008-0059-z},
  doi          = {10.1007/S00446-008-0059-Z},
  bibsource    = {dblp computer science bibliography, https://dblp.org}
}

@article{BoczkowskiKN19,
  author       = {Lucas Boczkowski and
                  Amos Korman and
                  Emanuele Natale},
  title        = {Minimizing message size in stochastic communication patterns: Fast
                  self-stabilizing protocols with 3 bits},
  journal      = {Distributed Comput.},
  volume       = {32},
  number       = {3},
  pages        = {173--191},
  year         = {2019},
  xurl          = {https://doi.org/10.1007/s00446-018-0330-x},
  doi          = {10.1007/S00446-018-0330-X},
  bibsource    = {dblp computer science bibliography, https://dblp.org}
}

@article{wielandt1950,
  author  = {Wielandt, Helmut},
  title   = {Unzerlegbare, nicht negative {Matrizen}},
  journal = {Mathematische Zeitschrift},
  volume  = {52},
  pages   = {642--648},
  year    = {1950},
  doi     = {10.1007/BF02230720}
}

@inproceedings{BastideGS21,
  author       = {Paul Bastide and
                  George Giakkoupis and
                  Hayk Saribekyan},
  xeditor       = {D{\'{a}}niel Marx},
  title        = {Self-Stabilizing Clock Synchronization with 1-bit Messages},
  booktitle    = {Proc.\ {ACM-SIAM} Symposium on Discrete Algorithms,
                  {SODA}},
  pages        = {2154--2173},
  xpublisher    = {{SIAM}},
  year         = {2021},
  xurl          = {https://doi.org/10.1137/1.9781611976465.129},
  doi          = {10.1137/1.9781611976465.129},
  bibsource    = {dblp computer science bibliography, https://dblp.org}
}

@article{HassinP01,
  author       = {Yehuda Hassin and
                  David Peleg},
  title        = {Distributed Probabilistic Polling and Applications to Proportionate
                  Agreement},
  journal      = {Inf. Comput.},
  volume       = {171},
  number       = {2},
  pages        = {248--268},
  year         = {2001},
  xurl          = {https://doi.org/10.1006/inco.2001.3088},
  doi          = {10.1006/INCO.2001.3088},
  bibsource    = {dblp computer science bibliography, https://dblp.org}
}

@article{CzyzowiczGKKSU22,
  author       = {Jurek Czyzowicz and
                  Leszek Gąsieniec and
                  Adrian Kosowski and
                  Evangelos Kranakis and
                  Paul G. Spirakis and
                  Przemysław Uznański},
  title        = {On convergence and threshold properties of discrete {Lotka-Volterra}
                  population protocols},
  journal      = {J. Comput. Syst. Sci.},
  volume       = {130},
  pages        = {1--25},
  year         = {2022},
  urlx          = {https://doi.org/10.1016/j.jcss.2022.06.002},
  doi          = {10.1016/J.JCSS.2022.06.002},
  bibsource    = {dblp computer science bibliography, https://dblp.org}
}

@article{Vacus24,
  author       = {Robin Vacus},
  title        = {Minimal Requirements for Bit-Dissemination with Passive Communication},
  journal      = {The Distributed Computing Column by Seth Gilbert. Bull.\ {EATCS}},
  volume       = {144},
  year         = {2024},
  url          = {http://eatcs.org/beatcs/index.php/beatcs/article/view/819},
}

@inproceedings{ShimizuS25,
  author       = {Nobutaka Shimizu and
                  Takeharu Shiraga},
  xeditor       = {Alkida Balliu and
                  Fabian Kuhn},
  title        = {3-Majority and 2-Choices with Many Opinions},
  booktitle    = {Proc.\ {ACM} Symposium on Principles of Distributed Computing,
                  {PODC}},
  pages        = {207--217},
  xpublisher    = {{ACM}},
  year         = {2025},
  xurl          = {https://doi.org/10.1145/3732772.3733511},
  doi          = {10.1145/3732772.3733511},
  bibsource    = {dblp computer science bibliography, https://dblp.org}
}

@inproceedings{DoerrGMSS11,
  author       = {Benjamin Doerr and
                  Leslie Ann Goldberg and
                  Lorenz Minder and
                  Thomas Sauerwald and
                  Christian Scheideler},
  xeditor       = {Rajmohan Rajaraman and
                  Friedhelm Meyer auf der Heide},
  title        = {Stabilizing consensus with the power of two choices},
  booktitle    = {Proc.\  {ACM} Symposium on Parallelism
                  in Algorithms and Architectures, SPAA},
  pages        = {149--158},
  xpublisher    = {{ACM}},
  year         = {2011},
  xurl          = {https://doi.org/10.1145/1989493.1989516},
  doi          = {10.1145/1989493.1989516},
  bibsource    = {dblp computer science bibliography, https://dblp.org}
}

@article{BecchettiCN20,
  author       = {Luca Becchetti and
                  Andrea Clementi and
                  Emanuele Natale},
  title        = {Consensus Dynamics: An Overview},
  journal      = {{SIGACT} News},
  volume       = {51},
  number       = {1},
  pages        = {58--104},
  year         = {2020},
  url          = {https://doi.org/10.1145/3388392.3388403},
  doi          = {10.1145/3388392.3388403},
  bibsource    = {dblp computer science bibliography, https://dblp.org}
}

@inproceedings{DudekK18,
  author       = {Bartlomiej Dudek and
                  Adrian Kosowski},
  xeditor       = {Ilias Diakonikolas and
                  David Kempe and
                  Monika Henzinger},
  title        = {Universal protocols for information dissemination using emergent signals},
  booktitle    = {Proc.\ {ACM} {SIGACT} Symposium on Theory
                  of Computing, {STOC}},
  pages        = {87--99},
  xpublisher    = {{ACM}},
  year         = {2018},
  xurl          = {https://doi.org/10.1145/3188745.3188818},
  doi          = {10.1145/3188745.3188818},
  bibsource    = {dblp computer science bibliography, https://dblp.org}
}

@inproceedings{BecchettiCPTVZ24,
  author       = {Luca Becchetti and
                  Andrea Clementi and
                  Francesco Pasquale and
                  Luca Trevisan and
                  Robin Vacus and
                  Isabella Ziccardi},
  xeditor       = {David P. Woodruff},
  title        = {The Minority Dynamics and the Power of Synchronicity},
  booktitle    = {Proc.\ {ACM-SIAM} Symposium on Discrete Algorithms, {SODA}},
  pages        = {4155--4176},
  xpublisher    = {{SIAM}},
  year         = {2024},
  xurl          = {https://doi.org/10.1137/1.9781611977912.144},
  doi          = {10.1137/1.9781611977912.144},
  bibsource    = {dblp computer science bibliography, https://dblp.org}
}

@article{KormanV24,
  author       = {Amos Korman and
                  Robin Vacus},
  title        = {Early adapting to trends: self-stabilizing information spread using
                  passive communication},
  journal      = {Distributed Comput.},
  volume       = {37},
  number       = {4},
  pages        = {335--362},
  year         = {2024},
  doi          = {10.1007/S00446-024-00462-8},
  bibsource    = {dblp computer science bibliography, https://dblp.org}
}

@inproceedings{BecchettiCKPTV23,
  author       = {Luca Becchetti and
                  Andrea Clementi and
                  Amos Korman and
                  Francesco Pasquale and
                  Luca Trevisan and
                  Robin Vacus},
  title        = {On the Role of Memory in Robust Opinion Dynamics},
  booktitle    = {Proc.\ International Joint Conference on
                  Artificial Intelligence, {IJCAI}},
  pages        = {29--37},
  publisherx    = {ijcai.org},
  year         = {2023},
  urlx          = {https://doi.org/10.24963/ijcai.2023/4},
  doi          = {10.24963/IJCAI.2023/4},
  bibsource    = {dblp computer science bibliography, https://dblp.org}
}

@inproceedings{DArchivioV24,
  author       = {Niccol{\`{o}} D'Archivio and
                  Robin Vacus},
  xeditor       = {Dan Alistarh},
  title        = {On the Limits of Information Spread by Memory-Less Agents},
  booktitle    = {Proc.\ International Symposium on Distributed Computing, {DISC}},
  xseries       = {LIPIcs},
  xvolume       = {319},
  pages        = {18:1--18:21},
  xpublisher    = {Schloss Dagstuhl - Leibniz-Zentrum f{\"{u}}r Informatik},
  year         = {2024},
  urlx          = {https://doi.org/10.4230/LIPIcs.DISC.2024.18},
  doi          = {10.4230/LIPICS.DISC.2024.18},
  bibsource    = {dblp computer science bibliography, https://dblp.org}
}

@article{BecchettiCNPST17,
  author       = {Luca Becchetti and
                  Andrea Clementi and
                  Emanuele Natale and
                  Francesco Pasquale and
                  Riccardo Silvestri and
                  Luca Trevisan},
  title        = {Simple dynamics for plurality consensus},
  journal      = {Distributed Comput.},
  volume       = {30},
  number       = {4},
  pages        = {293--306},
  year         = {2017},
  urlx          = {https://doi.org/10.1007/s00446-016-0289-4},
  doi          = {10.1007/S00446-016-0289-4},
  bibsource    = {dblp computer science bibliography, https://dblp.org}
}

@article{MukhopadhyayMR20,
  author  = {Mukhopadhyay, Arpan and Mazumdar, Ravi R. and Roy, Rahul},
  title   = {Voter and Majority Dynamics with Biased and Stubborn Agents},
  journal = {Journal of Statistical Physics},
  volume  = {181},
  pages   = {1239--1265},
  year    = {2020},
  doi     = {10.1007/s10955-020-02625-w},
  url     = {https://doi.org/10.1007/s10955-020-02625-w}
}

@article{MobiliaPR07,
  author  = {Mobilia, M. and Petersen, A. and Redner, S.},
  title   = {On the role of zealotry in the voter model},
  journal = {Journal of Statistical Mechanics: Theory and Experiment},
  volume  = {2007},
  number  = {08},
  pages   = {P08029},
  year    = {2007},
  doi     = {10.1088/1742-5468/2007/08/P08029},
  url     = {https://doi.org/10.1088/1742-5468/2007/08/P08029}
}

@inproceedings{DotyEGSSU21,
  author    = {Doty, David and Eftekhari, Mahsa and G{\k{a}}sieniec, Leszek and
               Severson, Eric E. and Stachowiak, Grzegorz and
               Uzna{\'n}ski, Przemys{\l}aw},
  title     = {A Time and Space Optimal Stable Population Protocol Solving Exact Majority},
  booktitle = {Proc.\ IEEE Annual Symposium on Foundations of Computer Science, {FOCS}},
  pages     = {1044--1055},
  year      = {2021},
  xpublisher = {IEEE},
  doi       = {10.1109/FOCS52979.2021.00104},
  xurl       = {https://doi.org/10.1109/FOCS52979.2021.00104}
}

\newpage
\appendix

\section{Glossary of Notation}

\renewcommand{\arraystretch}{1.18}
\begin{xltabular}{\textwidth}{@{}>{\raggedright\arraybackslash}p{0.20\textwidth}X@{}}
\toprule
\textbf{Notation} & \textbf{Meaning} \\
\midrule
$n$ & Number of agents; assumed odd. \\
$k$ & Number of agents sampled, with replacement, by each updating agent in each round; assumed odd. \\
$\varrho$ & Number of sources, all holding the same fixed opinion. \\
$L$ & Logarithmic population size, $L=\ln n$. \\
$K$ & Small-state count threshold (``cutoff''), $K=k/L^{21/20}$. \\
$D$ & Basic time scale for lower-branch traversal, $D=L/\ln k$. \\
\addlinespace[2pt]
$X_t,\ X'_t$ & Minority fractions after round $t$ in the actual and auxiliary chains, respectively. \\
$\mathbf{\Omega}$ & State space of minority fractions: $\{0,1/n,\ldots,(n-1)/(2n)\}$; $0$ denotes consensus. \\
$\sigma_t,\ \sigma'_t$ & Orientation bits for the actual and auxiliary chains: $1$ if the sources hold the minority opinion, and $0$ otherwise. \\
$p(x),\ q(x)$ & Given minority fraction $x$, $p(x)$ is the probability that an updating agent adopts the current minority opinion; $q(x)=\Pr(\operatorname{Bin}(k,x)\ge(k+1)/2)$ is the probability that this opinion forms a strict majority of the sample. \\
\addlinespace[2pt]
$a,\ b,\ c$ & Branch thresholds: $a=1-2^{-1/k}$, $b=1-e^{-L/k}$, and $q(c)=1/n$. \\
$I_\ast,\ I_\ast^{\mathrm{in}}$ & Central interval $I_\ast=[b,c]$ and inner central interval $I_\ast^{\mathrm{in}}=[3b/2,2c/3]$. \\
$f;\ f_\ell,f_m,f_u$ & Deterministic approximation to the next minority fraction, used to define the auxiliary chain. Its lower, middle, and upper branches are $f_\ell(x)=1-(1-x)^k$, $f_m(x)=(1-x)^k$, and $f_u(x)=q(x)$; $f=0$ on $I_\ast$. \\
$\ell,\ m,\ u$ & Inverse maps of the lower, middle, and upper branches: $\ell(y)=1-(1-y)^{1/k}$, $m(y)=1-y^{1/k}$, and $u=q^{-1}$ on the upper-branch range. \\
$\mathcal H,\ \mathcal S$ & Target set $\mathcal H=\mathbf{\Omega}\cap([0,K/n]\cup I_\ast)$ and surviving states $\mathcal S=\mathbf{\Omega}\setminus\mathcal H$. \\
$\tau_{\mathcal H},\ \tau_0$ & First hitting time of $\mathcal H$ and consensus time, respectively; primes denote the corresponding auxiliary-chain times. \\
\addlinespace[2pt]
$Q$ & Substochastic transition matrix of the source-free auxiliary chain restricted to $\mathcal S$; transitions into $\mathcal H$ are omitted. \\
$\alpha(x),\ A(t)$ & Smooth weight coefficients: $\alpha(x)=A(\ln(1/x))$, where $A(t)=1-9\ln t/(5\ln k)-t/(8L)$. \\
$\pi(x)$ & Reference weight on surviving states: $\alpha(x)/(32nx)$ for $x<b$, and $1/n$ for $x>c$. \\
$w(x)$ & Final weight used in the contraction argument: $w(x)=\pi(x)/(1+\sqrt{k/(nx)})$. \\
$\gamma$ & Contraction margin, $\gamma=1/(9D)$, satisfying $wQ\le(1-\gamma)w$ coordinatewise. \\
$\Delta(x,y)$ & Logarithmic distance between positive states: $\Delta(x,y)=|\ln(x/y)|$. \\
\bottomrule
\end{xltabular}

\section{Probabilistic Tools}

\begin{lemma}[Binomial Chernoff bound]\label{lem:binomial-chernoff}
Let $Y\sim\operatorname{Bin}(k,x)$, where $k\ge1$ is an integer
and $0\le x\le1/2$. Then
\[
 \Pr\!\left(Y\ge\frac{k}{2}\right)
 \le \bigl(4x(1-x)\bigr)^{k/2}.
\]
Consequently, for $x = 1/2 - \varepsilon>0$,
\[
 \Pr\!\left(Y\ge\frac{k}{2}\right)
 \le e^{-2\varepsilon^2 k}.
\]
\end{lemma}

\begin{lemma}[Multiplicative Chernoff bounds]\label{lem:multiplicative-chernoff}
Let $Y_1,\ldots,Y_k$ be independent random variables taking
values in $[0,1]$. Set $Y=\sum_{i=1}^k Y_i$ and
$\mu=\mathbb{E}[Y]$. Then
\[
 \Pr\!\left(Y\ge(1+\delta)\mu\right)
 \le \left( \frac{e^{\delta}}{(1+\delta)^{1+\delta}}\right)^{\mu} \le \exp\!\left(-\frac{\delta^2\mu}{2+\delta}\right),
 \qquad \delta\ge0,
\]
and
\[
 \Pr\!\left(Y\le(1-\delta)\mu\right)
 \le \exp\!\left(-\frac{\delta^2\mu}{2}\right),
 \qquad 0\le\delta\le1.
\]
\end{lemma}

\begin{remark}\label{rem:chernoff-mean-bound}
The upper-tail bounds in \cref{lem:multiplicative-chernoff} remain valid with $\mu$ replaced on both sides by any $\mu_H\ge\mu$, and the lower-tail bound remains valid with $\mu$ replaced on both sides by any $0\le\mu_L\le\mu$. 
\end{remark}

\begin{lemma}\label{lem:unimodal}
For any fixed integers $n$ and $0 \leq s \leq n$, function $p \mapsto \Pr( \Bin(n,p) = s)$ is unimodal.
\end{lemma}
\begin{proof}
For $s=0$ and $s=n$, the function is decreasing and
increasing, respectively, and hence unimodal. Hence assume $1 \leq s \leq n-1$.
It suffices to prove that $h(p)=p^s(1-p)^{n-s}$ is unimodal. Indeed, the derivative is $h'(p)=p^{s-1}(1-p)^{n-s-1} \cdot (s-np)$, implying that $h(p)$ increases between $p \in [0,s/n]$ and decreases between $p \in [s/n,1]$.
\end{proof}

\section{Additional Figures}

\begin{figure}[htbp]
\input{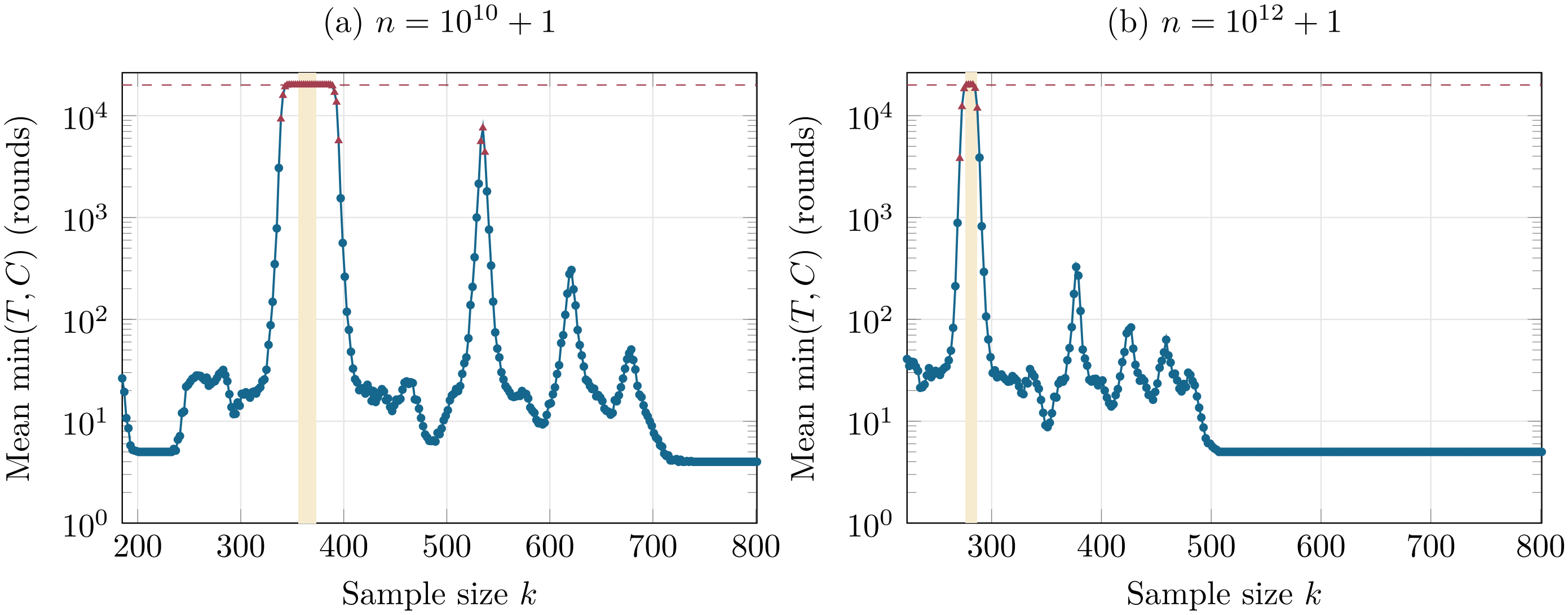}
\caption{
Empirical mean of the truncated consensus time $\min(T,C)$
for one source, initially the sole holder of its opinion. Here $T$ is the consensus time and $C$ is a cutoff. Runs that have not reached consensus by the cutoff $C$ are recorded
as $C$. Red triangles indicate values of $k$ for which at least one
run has not reached consensus by the cutoff. Colored bands satisfy the ``unfavorable'' residue condition $n\ln5\le k^{d}\le n\ln7$ (see \cref{eq:source-slow-placement}). 
Plot (a): $n=10^{10}+1$, 128 trials per $k$, cutoff $C=20{,}000$, $8\ln n=184.21$. 
Plot (b): $n=10^{12}+1$, 128 trials per $k$, cutoff $C=20{,}000$, $8\ln n=221.05$.
}
\label{fig:consensus-large-n-small-k}
\end{figure}

\begin{figure}[ht]
\input{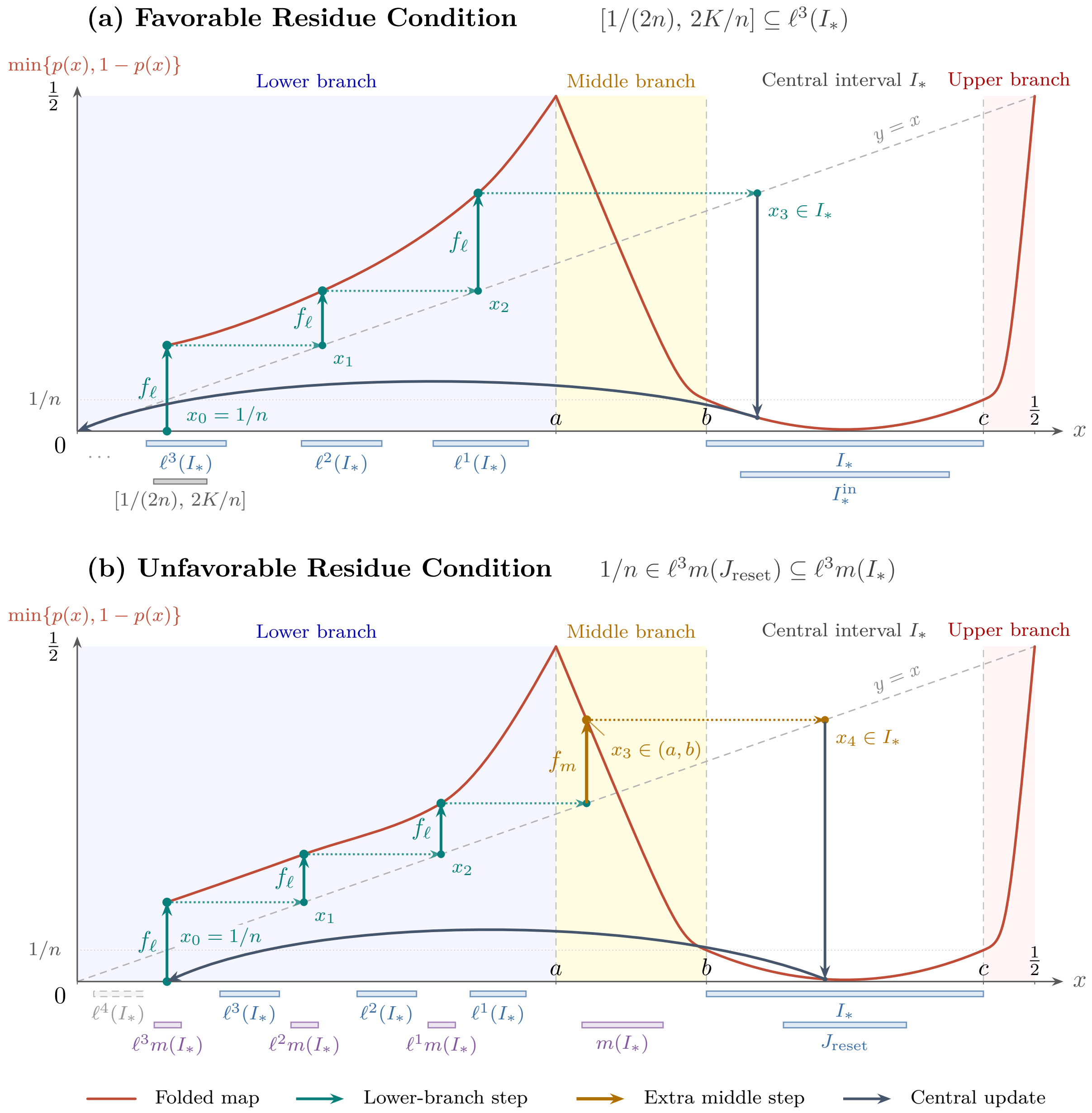}
        \caption{The residue condition determines the placement of the preimages
of the central interval $I_\ast$.
For example, $\ell^3m(I_\ast)$ consists of
points whose deterministic trajectories reach $I_\ast$ after
three lower-branch steps followed by one middle-branch step.
Under the favorable condition~\cref{eq:ub_fractional}, the
deterministic trajectory starting from a minority fraction
of $1/n$ reaches $I_\ast$ through lower-branch steps alone.
Under the unfavorable condition~\cref{eq:source-slow-placement},
one additional middle-branch step is needed, switching the
minority opinion.
With a single source holding the initial minority opinion,
the subsequent central update moves almost all agents to the source's opinion in the favorable case, whereas it returns the chain to $1/n$ in the
unfavorable case, with high probability.
Red curves are schematic. Solid arrows show map updates;
dotted arrows return to the diagonal.
}
    \label{fig:placement}
\end{figure}

\end{document}